\documentclass[a4paper]{elsarticle}
\usepackage{newtxtext}
\usepackage{microtype}
\usepackage{etoolbox}
\AtBeginDocument{%
  \apptocmd{\normalsize}{%
    \setlength{\abovedisplayskip}{8pt plus 2pt minus 4pt}%
    \setlength{\belowdisplayskip}{8pt plus 2pt minus 4pt}%
    \setlength{\abovedisplayshortskip}{0pt plus 2pt}%
    \setlength{\belowdisplayshortskip}{5pt plus 2pt minus 3pt}%
  }{}{}%
  \normalsize
}

\usepackage{amsmath, mathtools}
\usepackage{amsthm}   
\usepackage{newtxmath}
\usepackage{bm}
\usepackage{graphicx}
\usepackage{subcaption}
\usepackage{geometry}
\usepackage{setspace}
\usepackage{multicol}
\usepackage{booktabs}
\usepackage{arydshln}

\usepackage[hidelinks]{hyperref}
\usepackage{lineno}
\modulolinenumbers[5]

\usepackage{extarrows}
\usepackage{lipsum}      
\usepackage{cases}
\usepackage{mathrsfs}
\usepackage{anyfontsize} 
\usepackage{float}
\usepackage{needspace}
\usepackage{tikz}
\usetikzlibrary{decorations.markings}
\usepackage{xcolor}
\usepackage{epstopdf}
\usepackage{bbding}  
\usepackage{cleveref}

\journal{the journal}

\newcommand{\lm}[1]{#1}

\newtheorem{theorem}{Theorem}
\newtheorem{lemma}{Lemma}
\numberwithin{lemma}{section}

\newtheorem{prop}{Proposition}
\numberwithin{prop}{section}

\numberwithin{corollary}{section}
\newtheorem{definition}{Definition}
\numberwithin{definition}{section}
\numberwithin{equation}{section}

\numberwithin{remark}{section}
\crefname{prop}{Proposition}{Propositions} 
\newenvironment{delayedproof}[1]
{\par\noindent\textbf{Proof of Theorem~\ref{#1}.}\quad}
{\par}

\newcounter{mycounter}
\makeatletter
\newcommand{\xlongless}[2][]{\ext@arrow 0099{\longlessfill@}{#1}{#2}}
\newcommand{\xlonggreater}[2][]{\ext@arrow 0099{\longgreaterfill@}{#1}{#2}}
\newcommand{\xlongleq}[2][]{\ext@arrow 0099{\longleqfill@}{#1}{#2}}
\newcommand{\xlonggeq}[2][]{\ext@arrow 0099{\longgeqfill@}{#1}{#2}}
\newcommand{\longlessfill@}{\arrowfill@{\leftarrow}\relbar\relbar}
\newcommand{\longgreaterfill@}{\arrowfill@\relbar\relbar{\rightarrow}}
\newcommand{\longleqfill@}{\arrowfill@{\leftarrow}\relbar\relbar}
\newcommand{\longgeqfill@}{\arrowfill@\relbar\relbar{\rightarrow}}
\makeatother

\biboptions{sort&compress}
   
\begin{document}
	\hypersetup{pdftitle={Floquet spectra and subharmonic stability of elliptic function solutions for the derivative nonlinear Schrodinger equation},pdfauthor={Liming Ling, Wang Tang, Guo-Fu Yu}}
	\title{{Floquet spectra and subharmonic stability of elliptic function solutions for the derivative nonlinear Schr\"odinger equation}}
	\author[1]{Liming Ling}
	\ead{linglm@scut.edu.cn}
	\author[1]{Wang Tang\corref{cor1}}
	\ead{terrencet@scut.edu.cn}
	\author[2]{Guo-Fu Yu}
\ead{gfyu@sjtu.edu.cn}
	\cortext[cor1]{Corresponding author}
	\address[1]{School of Mathematics, South China University of Technology, Guangzhou 510641, China}
\address[2]{School of Mathematical Sciences, Shanghai Jiao Tong University, 
			Shanghai 200240, China}
	\begin{abstract}
We study the spectral and $P$-subharmonic stability of three types
of elliptic function solutions of the derivative nonlinear
Schrödinger (DNLS) equation.
Starting from the genus-one spectral curve of the Kaup--Newell
hierarchy, we construct the solutions and the corresponding fundamental solution matrix to the Lax pair
in terms of theta functions, establish the conjugate reduction
and regularity, and obtain Weierstrass representations.
Squared eigenfunctions give a basis at regular eigenvalues, and
the Floquet multipliers extend to exceptional eigenvalues by continuity.
These multipliers determine the full stability spectrum and the
$P$-subharmonic spectra.
By analyzing the level sets of the spatial and temporal
exponents and the Floquet phases, we derive necessary and
sufficient stability criteria for every positive integer $P$.
Type A solutions are spectrally stable.
Type B solutions are always co-periodic stable and may
remain stable for larger periods, depending on the parameters,
but are unstable for sufficiently large $P$.
Type C solutions are unstable for every $P$ in one parameter
regime, while in the other, stability holds precisely when
$P$ satisfies an explicit bound determined by the Floquet phase.

	\end{abstract}

	\maketitle	
	\section{Introduction}

In this work, we consider the 
derivative nonlinear Schr\"odinger (DNLS) equation

	\begin{equation}\label{Eq-DNLS}
		\mathrm{i}u_t+u_{xx}+2\mathrm{i}(|u|^2u)_x=0,\quad
		u\equiv u(x,t)\in\mathbb{C},\quad (x,t)\in\mathbb{R}^{2}.
	\end{equation}
	This equation arises in the modeling of magnetized plasmas and Alfv\'en wave dynamics
	\cite{Rogister1971,Mio1976}, as well as in
	nonlinear optics \cite{Kodama1985}. As a fundamental member of the Kaup--Newell (KN) hierarchy, the DNLS equation was
	proved to be integrable by Kaup and Newell through the inverse scattering transform
	\cite{KaupNewell1978}. The Lax pair associated with \eqref{Eq-DNLS}, also introduced in
	\cite{KaupNewell1978}, is given by
	\begin{equation}\label{Eq-Lax pair}
		\mathbf{\Phi}_x(x,t;\lambda)=\mathbf{U}(\lambda,\mathbf{Q})\mathbf{\Phi}(x,t;\lambda),
		\quad
		\mathbf{\Phi}_t(x,t;\lambda)=\mathbf{V}(\lambda,\mathbf{Q})\mathbf{\Phi}(x,t;\lambda),
	\end{equation}
	where $\lambda \in \mathbb{C} \cup \{\infty\}$ is the spectral parameter, and the
	matrices in \eqref{Eq-Lax pair} are defined by
	\begin{equation}\label{Eq-Q}
		\begin{alignedat}{2}
			&\mathbf{U}(\lambda,\mathbf{Q})
			=-2\mathrm{i}\bm{\sigma}_3\lambda^2+2\mathbf{Q}\lambda,\\
			&\mathbf{V}(\lambda,\mathbf{Q})
			=\left(4\lambda^2+2\mathbf{Q}^2\right)
			\mathbf{U}(\lambda,\mathbf{Q})
			+2\mathrm{i}\bm{\sigma}_3\mathbf{Q}_x\lambda,\\
			&\mathbf{Q}
			=
			\begin{pmatrix}
				0 & \mathrm{i}u\\
				\mathrm{i}u^* & 0
			\end{pmatrix},\quad \bm{\sigma}_3=\begin{pmatrix}
			1 & 0\\
			0 & -1
			\end{pmatrix},
		\end{alignedat}
	\end{equation}
while the superscript $^*$ denotes complex conjugation.
	The compatibility condition
	$\mathbf{\Phi}_{xt}=\mathbf{\Phi}_{tx}$ for the Lax pair \eqref{Eq-Lax pair}
	is equivalent to the zero-curvature equation
	\begin{equation}\label{Eq-stationary-zero-curvature-equation}
		\mathbf{U}_t(\lambda,\mathbf{Q})
		-\mathbf{V}_x(\lambda,\mathbf{Q})
		+[\mathbf{U}(\lambda,\mathbf{Q}),\mathbf{V}(\lambda,\mathbf{Q})]
		=\mathbf 0,
	\end{equation}
	where $[\mathbf A,\mathbf B]:=\mathbf A\mathbf B-\mathbf B\mathbf A$.
	Substituting the Lax matrices \eqref{Eq-Q} into the zero-curvature
	condition recovers the DNLS equation.

\subsection{Brief review of algebro-geometric solutions}

Algebro-geometric methods have been widely used to construct
periodic and quasi-periodic solutions to integrable equations.
These methods are closely related to the spectral theory
developed by Lax \cite{Lax1968}. For the Korteweg--de Vries
(KdV) equation, Novikov, Lax, and McKean and van Moerbeke
studied periodic finite-gap potentials and their associated
algebraic curves
\cite{Novikov1974,Lax1975,McKeanVanMoerbeke1975}.
Its and Matveev constructed solutions in terms of theta
functions \cite{ItsMatveev1975}, while Dubrovin, Matveev,
and Novikov further developed the algebro-geometric
approach \cite{DubrovinMatveevNovikov1976}.
Krichever introduced the Baker--Akhiezer function, which
provides a general method for constructing solutions and
their associated eigenfunctions from algebraic curves
\cite{KricheverFAA1977}.
In this approach, the evolution of the solutions can be
described by linear motion on the Jacobi variety
\cite{Dubrovin1981,Belokolos1994,GesztesyHolden2003}.

Similar methods have been developed for other integrable
equations. The Ablowitz--Kaup--Newell--Segur (AKNS)
spectral problem provides a common framework for
several integrable equations \cite{AKNS1974}.
For the nonlinear Schr\"odinger (NLS) equation,
Previato constructed quasi-periodic solutions associated
with hyperelliptic curves and studied their soliton
limits \cite{Previato1985}.
Gesztesy and Weikard studied elliptic algebro-geometric
potentials of the AKNS hierarchy using Picard's theorem
and Floquet theory \cite{GesztesyWeikard1998}.
An important question in these constructions is how to
obtain solutions satisfying the required reality conditions. Ercolani and Forest studied
real isospectral manifolds of periodic waves
\cite{ErcolaniForest1985}, while Grinevich and Novikov
investigated the corresponding real spectral data and
their topological properties \cite{GrinevichNovikov2003}.

Algebro-geometric methods have also been applied to
integrable equations with matrix spectral problems.
Geng, Zhai, and Dai constructed theta function solutions
of the coupled modified Korteweg--de Vries (mKdV) hierarchy using
a trigonal curve \cite{GengZhaiDai2014}, while Geng,
Li, Xue, and Guan obtained quasi-periodic solutions
of the Kaup--Newell (KN) hierarchy \cite{Geng2015}.
For the derivative nonlinear Schr\"odinger (DNLS)
equation, Kamchatnov derived explicit elliptic function
solutions \cite{Kamchatnov1990}.
In the present work, we connect these elliptic function solutions
with the genus-one algebro-geometric construction.
For the three types of spectral data considered here,
we specify the initial divisor and normalization and
verify the conjugate reduction and regularity of the
theta function solutions. We then identify the shifts
in their Weierstrass representations with the Abel
images of the points at infinity.
The construction uses the methods
in \cite{BealsCoifman1984,Terng1997,Bobenko2011},
together with the classical identities for theta and
elliptic functions in
\cite{Fay1973,ByrdFriedman1954,ArmitageEberlein2006}.

\subsection{Brief review of spectral stability}

The spectral stability of periodic waves is studied
by linearizing the equation around a given solution
and examining the spectrum of the linearized operator.
Early studies include the work of Rowlands on
periodic NLS waves \cite{Rowlands1974}.
Flaschka, Forest, and McLaughlin studied the modulation
of multiphase KdV waves using differentials on the
associated spectral curves
\cite{FlaschkaForestMcLaughlin1980}.
For linear equations with periodic coefficients,
Floquet theory provides a general method for studying
bounded solutions through their Floquet multipliers
\cite{Floquet1883,Yang2010}.
In particular, bounded Floquet modes have multipliers
of unit modulus, while a mode with $P$ times the
coefficient period satisfies $m^P=1$.

For integrable equations, squared eigenfunctions
provide a connection between the Lax pair and the
linearized equation. Kaup and Sachs established
related completeness results for the Zakharov--Shabat
and KdV spectral problems, respectively
\cite{Kaup1976,Sachs1983}.
For periodic KdV waves, Bottman and Deconinck
used squared eigenfunctions to prove the spectral
stability of cnoidal waves \cite{Bottman2009}.
For NLS, Gallay and H\u{a}r\u{a}gu\c{s} studied
small periodic waves and obtained spectral stability
results in the defocusing case and sideband instability
results in the focusing case \cite{GallayHaragus2007}.
Bottman, Deconinck, and Nivala later proved the
spectral stability of all defocusing elliptic function
solutions \cite{Bottman2011}.

For focusing NLS, Deconinck and Segal determined
the stability spectra of elliptic function solutions
\cite{DeconinckSegal2017}, and Deconinck and Upsal
established necessary and sufficient conditions for
$P$-subharmonic stability \cite{DeconinckUpsal2020}.
For defocusing mKdV, Deconinck and Nivala proved the spectral
stability of elliptic function solutions
\cite{DeconinckNivala2011}.
In the focusing case, Ling and Sun derived necessary
and sufficient $P$-subharmonic stability conditions
for cn- and dn-type solutions using a modified
squared eigenfunction method \cite{LingSun2023c}.
They later studied the spectral and subharmonic
stability of general travelling waves
\cite{LingSun2025TwoPhase}.
Upsal and Deconinck investigated the relation between
the Lax spectrum and the linearized stability spectrum
for integrable equations with $2\times2$ Lax pairs
\cite{UpsalDeconinck2020a}.

For DNLS, Hakkaev, Stanislavova, and Stefanov
studied the co-periodic stability of a three-parameter
family of nonvanishing bell-shaped periodic waves
using a self-adjoint matrix Hill operator and
instability-index theory \cite{Hakkaev2021}.
They obtained a stability criterion and identified
a region of spectrally stable waves.
Chen, Pelinovsky, and Upsal classified periodic
standing waves according to the branch-value
configurations of the KN spectral curve and studied
their modulational instability using squared
eigenfunctions and numerical Lax spectra
\cite{ChenPelinovskyUpsal2021}.

	\subsection{Main results}

We consider the elliptic function solutions reconstructed in
Section~\ref{Section-solution}. In the moving coordinate
$\xi=x+2s_1t$, they take the form
\begin{equation}
	u(\xi,t)=e^{-16\mathrm i\gamma t}e^{\omega\xi}U(\xi),
	\quad
	U(\xi+2\omega_1)=U(\xi),
\end{equation}
where $s_1,\gamma\in\mathbb R$, $\omega\in\mathrm i\mathbb R$, and $\omega_1>0$ is the real half-period.
These elliptic function solutions are associated with the spectral polynomial
\begin{equation}\label{Eq-P-polynomial}
	\mathscr P(\lambda)
	=
	-\prod_{i=1}^4
	\bigl(\lambda-\lambda^{(i)}\bigr)
	\bigl(\lambda+\lambda^{(i)}\bigr)
	=
	-\lambda^8+s_1\lambda^6-s_2\lambda^4+s_3\lambda^2-s_4,
\end{equation}
where $\pm\lambda^{(i)}$ are the distinct zeros of $\mathscr P$, and $s_2,s_3,s_4$ are real constants. We consider the following three nondegenerate configurations, with $a,b,c,d>0$:
	\begin{itemize}
		\item[-] \textbf{Type A}: four distinct pairs of nonzero purely imaginary zeros, labeled so that $a>b>c>d>0$,
		\begin{equation}\label{Eq-A-branch}
			\lambda^{(1)}=\mathrm{i}a,\quad
			\lambda^{(2)}=\mathrm{i}b,\quad
			\lambda^{(3)}=\mathrm{i}c,\quad
			\lambda^{(4)}=\mathrm{i}d.
		\end{equation}
		\item[-] \textbf{Type B}: two nonreal quartets of zeros,
		\begin{equation}
			\label{Eq-B-lambda}
			\lambda^{(1)} = -\lambda^{(2)*} = a - \mathrm{i}b,\quad
			\lambda^{(3)} = -\lambda^{(4)*} = -c - \mathrm{i}d.
		\end{equation}
		\item[-] \textbf{Type C}: one nonreal quartet together with two purely imaginary pairs of zeros, with $c>d$,
		\begin{equation}
			\label{Eq-C-lambda}
			\lambda^{(1)}=-\lambda^{(2)*}= a+\mathrm{i}b,\quad
		\lambda^{(3)}=\mathrm{i}c,\quad
		\lambda^{(4)}=\mathrm{i}d.
		\end{equation}
	\end{itemize}

Set $\Lambda=\lambda^2$ and $\Lambda^{(j)}=(\lambda^{(j)})^2$, $j=1,2,3,4$.
Then
$
Y^2=\tilde{\mathscr P}(\Lambda):=
-\prod_{j=1}^4
(\Lambda-(\lambda^{(j)})^2)
$
defines the genus-one curve $\mathcal E$, with two points at infinity
characterized by $Y\sim\pm\mathrm i\Lambda^2$. 
We use the uniformizing parameter $z$ to write $(\Lambda,Y)=(\Lambda(z),Y(z))$ on $\mathcal E$, with the explicit formulas given in \eqref{Eq-parameterization-lambda-y}.

Let $\mathscr A$ be the operator in the linearized eigenvalue problem \eqref{Eq-linearized-system}, with spectral value $\Omega(z)=-16Y(z)$.
The unitary gauge $D(\xi)=\operatorname{diag}(e^{\omega\xi},e^{-\omega\xi})$
preserves $H^2$ and takes $\mathscr A$ to $\mathscr A_{\rm per}=D^{-1}\mathscr A D$, which has smooth
$2\omega_1$-periodic coefficients and acts on $L^2(\mathbb R;\mathbb C^2)$
with domain $H^2(\mathbb R;\mathbb C^2)$.
For $\theta\in[0,2\pi)$, let $\mathscr A_\theta$ act on
$L^2([0,2\omega_1];\mathbb C^2)$ with the same differential expression as $\mathscr A_{\rm per}$ and domain
\begin{equation}
	\operatorname{Dom}(\mathscr A_\theta)
	=
	\left\{
	\mathbf f\in H^2([0,2\omega_1];\mathbb C^2):
	\mathbf f(2\omega_1)=e^{\mathrm i\theta}\mathbf f(0),\quad
	\mathbf f_\xi(2\omega_1)=e^{\mathrm i\theta}\mathbf f_\xi(0)
	\right\}.
\end{equation}

Write the gauged eigenvalue equation as the first-order system \eqref{Eq-first-order-system}. Its fundamental matrix $\mathbf F(\xi;\Omega)$, normalized by $\mathbf F(0;\Omega)=\mathbb I_4$, defines the monodromy matrix $\mathcal M(\Omega):=\mathbf F(2\omega_1;\Omega)$.
The eigenvalues of $\mathcal M(\Omega)$ are the Floquet multipliers.
Floquet theory \cite[Sec.~3.4.2]{Sandstede2002} characterizes the stability spectrum by unit-modulus multipliers:
\begin{equation}\label{Eq-spectrum-first-order-system}
	\begin{aligned}
		\Sigma
		:=
		\left\{
		\Omega\in\mathbb C
		\,\middle|\,
		\mathcal M(\Omega)
		\text{ has a Floquet multiplier }m
		\text{ with }|m|=1
		\right\}.
	\end{aligned}
\end{equation}
The same theory gives $\Sigma=\mathrm{spec}(\mathscr A_{\rm per})
=\bigcup_{\theta\in[0,2\pi)}\mathrm{spec}(\mathscr A_\theta)$,
where $\mathrm{spec}(\mathscr A)$ denotes the spectrum of an operator $\mathscr A$.
For fixed $\theta$, $\Omega\in\mathrm{spec}(\mathscr A_\theta)$
if and only if $\mathcal M(\Omega)$ has the Floquet multiplier
$e^{\mathrm i\theta}$. Then we arrive at the following definition. 
\begin{definition}\label{def-spectrally-stable}
	The elliptic function solution $u$ is called spectrally stable if
	$\Sigma\subseteq\mathrm{i}\mathbb R$.
\end{definition}

 The Floquet multiplier can be evaluated as
\begin{equation}\label{Eq-Floquet-multiplier}
	m(z)
	=
	\exp\!(2\omega_1(2I(z)-\omega)),
\end{equation}
where
\begin{equation}\label{Eq-I-definition}
	I(z)
	:=
	-\eta(z-\kappa)
	+\frac12
	\big(
	\zeta(\kappa+z)
	+\zeta(\rho+z)
	-\zeta(\rho+\kappa)
	-\zeta(2\kappa)
	\big).
\end{equation}
Here $\zeta$ is the Weierstrass zeta function and $\eta:=\zeta(\omega_1)/\omega_1$.
In the uniformizing coordinate $z$ on $\mathcal E$, the two points at infinity
$\mathsf P_{\infty_+}$ and $\mathsf P_{\infty_-}$ are represented by
$z=-\kappa$ and $z=-\rho$, respectively.
Since $\omega$ is purely imaginary, $|m(z)|=1$ if and only if $\operatorname{Re}(I(z))=0$.
Accordingly, on the selected domain $\mathcal S$ in \eqref{Eq-S}, we define
\begin{equation}\label{Eq-set-Q-definition}
	\mathcal Q
	:=
	\{z\in\mathcal S:\ \operatorname{Re}(I(z))=0\}.
\end{equation}
We write $\overline{\mathcal Q}$ for its closure in $\mathbb C$, which
may contain the poles of $I(z)$ and boundary points omitted from $\mathcal S$.
A perturbation $\mathbf p$ is called $P$-subharmonic when $D^{-1}\mathbf p$ is $2P\omega_1$-periodic, equivalently
$\mathbf p(\xi+2P\omega_1)=\operatorname{diag}(e^{2P\omega_1\omega},e^{-2P\omega_1\omega})\mathbf p(\xi)$.
For $P\in\mathbb N^+$, the corresponding $P$-subharmonic spectrum is
\begin{equation}\label{Eq-P-subharmonic-spectrum}
	\begin{aligned}
		\Sigma_P
	:=
		\left\{
		\Omega\in\mathbb C
		\,\middle|\,
		\mathcal M(\Omega)
		\text{ has a Floquet multiplier }m
		\text{ with }m^P=1
		\right\}.
	\end{aligned}
\end{equation}
Equivalently, it holds that $
\Sigma_P
=
\bigcup_{j=0}^{P-1}
\mathrm{spec}\!\left(\mathscr A_{2\pi j/P}\right).
$
\begin{definition}\label{def-P-subharmonic stable}
	The elliptic function solution $u$ is
	called $P$-subharmonic stable if
	$\Sigma_P\subseteq\mathrm{i}\mathbb R$.
	When $P=1$, it is called co-periodic stable.
\end{definition}

Combining squared eigenfunctions with Floquet theory gives the following spectral parameterization.
\begin{theorem}\label{Thm-exact-Floquet}
\leavevmode\normalcolor%
The stability spectrum and the $P$-subharmonic spectrum are given by
\begin{equation}\label{Eq-overview-spectra}
	\begin{aligned}
		\Sigma=\{\pm\Omega(z):z\in\mathcal Q\},\quad
		\Sigma_P=\{\pm\Omega(z):z\in\mathcal Q,\ m^P(z)=1\}.
	\end{aligned}
\end{equation}
\end{theorem}

For the Type~A solutions, the geometry of $\mathcal Q$ gives the following result.

\begin{theorem}\label{Thm-TypeA-spectrally-stable}
	The Type~A solutions are spectrally stable.
\end{theorem}
For $j=1,2,3,4$, let $z(\Lambda^{(j)})$ denote the representative of the branch point
$(\Lambda^{(j)},0)$ in $\mathcal S$ and set
$\mathfrak Z:=\{z(\Lambda^{(j)}):j=1,2,3,4\}$.
We normalize the Floquet phase by
\begin{equation}\label{Eq-Floquet-phase-I}
 F(z)=-4\mathrm i\omega_1
 \begin{cases}
 I(z)-I(z(\Lambda^{(4)})), & \text{Types A and B},\\
 I(z)-\omega/2, & \text{Type C}.
 \end{cases}
\end{equation}
Introduce the notations
\begin{equation}\label{Eq-spectral-parameters}
\begin{aligned}
q:=\frac{\Lambda^{(1)}+\Lambda^{(2)}-\Lambda^{(3)}-\Lambda^{(4)}}{2},
\quad \varepsilon:=\operatorname{sgn}(-q(cd-ab)).
\end{aligned}
\end{equation}
For Type~B solutions, it suffices to consider $q\leq 0$ and
$\varepsilon\in\{0,1\}$ without loss of generality and we count the nontrivial intersections of
$\operatorname{Re}(I(\Lambda))=0$ and $\operatorname{Re}(\Omega(\Lambda))=0$
by analyzing the zeros and signs of real polynomials. Together with the
Floquet phases at these intersections and at the endpoints of the {\it additional
components} of $\mathcal Q$, these counts determine $P$-subharmonic stability.

To state the resulting criterion, write $\wp=\wp(\kappa-\rho)$ and
$\wp'=\wp'(\kappa-\rho)$, and set $\tau=\wp/2-\eta$.
Define the real polynomial
\begin{equation}\label{Eq-S-polynomial}
S(\Lambda_i)
	:=\omega_1\Big(
	12\Lambda_i^4+\frac32(\eta-2\wp)\Lambda_i^2
	+\frac9{64}e_1(e_1-2\eta)\Big),
\end{equation}
where $\Lambda_i$ denotes the imaginary part of $\Lambda$.
When $\tau\leq0$ and $\varepsilon=1$, a nontrivial intersection exists
if and only if $S(2ab)>0$ and
\begin{equation}\label{Eq-condition-2}
			\tau>
			\frac{\wp'^{\,2}}{8(\wp+\eta)^2},
		\end{equation}
are satisfied simultaneously.

To specify the endpoint phases when $\tau\leq0$, let $w_1,w_2$ be the
zeros of $I'(z)$ on $\mathrm i\mathbb R\cap\mathcal S$, ordered by
$\operatorname{Im}(w_1)\leq\operatorname{Im}(w_2)$ and coinciding when $\tau=0$.
These intersection conditions and the endpoint phases $F(w_1)$ and $F(w_2)$
give the following necessary and sufficient stability criterion.

\begin{theorem}\label{thm:B}
	For Type~B solutions with $q\leq0$ and $\varepsilon\in\{0,1\}$,
	$P$-subharmonic stability is characterized as follows.
	\begin{itemize}
		\item[] \textbf{Case~1.}
		If $\tau>0$, the solutions are co-periodic stable. They are
		$2$-subharmonic stable if and only if $q<0$ and
		$\varepsilon=0$, and are $P$-subharmonic unstable for every
		$P\geq3$.
		
		\item[] \textbf{Case~2.}
		If $\tau\leq0$ and either $\varepsilon=0$, or
		$\varepsilon=1$ while the conditions
		$S(2ab)>0$ and \eqref{Eq-condition-2} do not hold
		simultaneously, then the solutions are $P$-subharmonic stable
		if and only if
		\begin{equation}\label{Eq-P}
			P
			\leq
			\min\left\{
			\frac{2\pi}{-F(w_1)},
			\frac{2\pi}{F(w_2)+2\pi}
			\right\}.
		\end{equation}
		\item[] \textbf{Case~3.}
		If $\tau\leq0$, $\varepsilon=1$, and the conditions
		$S(2ab)>0$ and \eqref{Eq-condition-2} hold
		simultaneously, then the solutions are co-periodic stable but not
		$P$-subharmonic stable for every $P\geq2$.
	\end{itemize}
\end{theorem}

For Type~C solutions, the stability criterion depends on the sign
of the parameter
\begin{equation*}
 I_-=\frac{e_1}{2}-\eta
 +2(c^2-d^2)(c^2-d^2-2|q|).
\end{equation*}
Here $I_-$ is the smaller of the two values of $I'$ at the branch-point representatives $z(\Lambda^{(3)})$ and $z(\Lambda^{(4)})$. For $I_-\leq0$, let $w_C$
be the unique zero of $I'(z)$ on $\mathrm{i}\mathbb{R}\cap\mathcal{S}$. Unlike Type~B solutions, the level sets $\mathrm{Re}(I(\Lambda))=0$ and $\mathrm{Re}(\Omega(\Lambda))=0$ have no nontrivial intersections for the Type C solutions, which leads to the following theorem.

\begin{theorem}\label{thm:C}
	The $P$-subharmonic stability of the Type~C solutions is
	characterized as follows.
	\begin{itemize}
		\item[] \textbf{Case~1.} If $I_->0$, the Type~C solutions are
		$P$-subharmonic unstable for every $P\geq1$.
		
		\item[] \textbf{Case~2.} If $I_-\leq0$, the Type~C solutions are
		$P$-subharmonic stable if and only if
		\begin{equation}\label{Eq-P-C}
			P
			\leq
			\frac{2\pi}{|F(w_C)+2\pi|}.
		\end{equation}
	\end{itemize}
\end{theorem}

\begin{figure}[!htbp]
		\centering
		\begin{subfigure}[t]{0.48\linewidth}
			\centering
			\includegraphics[width=\linewidth]{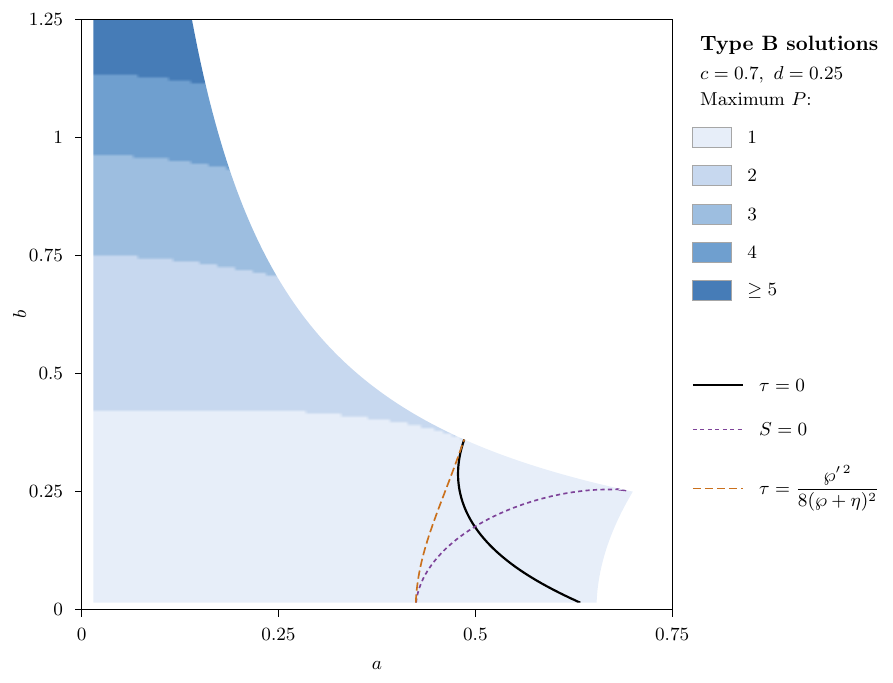}
			\caption{Type~B solutions.}
		\end{subfigure}
		\hfill
		\begin{subfigure}[t]{0.48\linewidth}
			\centering
			\includegraphics[width=\linewidth]{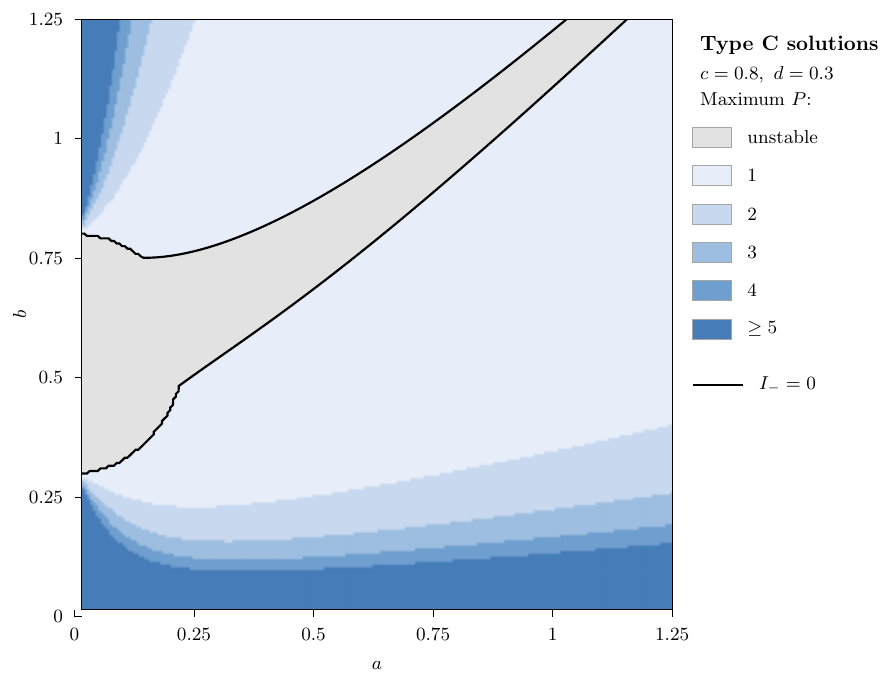}
			\caption{Type~C solutions.}
		\end{subfigure}
		\caption{ Parameter slices for $P$-subharmonic stability in the $(a,b)$-plane for
(A) Type~B solutions with $(c,d)=(0.7,0.25)$ and
(B) Type~C solutions with $(c,d)=(0.8,0.3)$, according to
Theorems~\ref{thm:B} and \ref{thm:C}.
Colors show the maximum stable integer $P$, with values $P\geq5$
grouped together. Gray indicates instability for every $P\geq1$.
In (A), the plot is restricted to $q\leq0$ and $ab\leq cd$.
}
		\label{Fig-subharmonic-phase-diagrams}
	\end{figure}

	Figure~\ref{Fig-subharmonic-phase-diagrams} illustrates representative
	parameter slices for the two stability criteria.

The main contributions of this work are summarized as follows.
\begin{itemize}
	\item[(i)] We connect the algebro-geometric construction with effective
	integration, giving an algebro-geometric interpretation of Kamchatnov's
	elliptic function solutions \cite{Kamchatnov1990}. From the same genus-one
	spectral data, we derive the theta and Weierstrass representations of
	the solutions and their Lax eigenfunctions, recovering and simplifying
	the corresponding construction in our earlier work \cite{LingTang2026}.
	We specify the initial divisor and normalization that ensure the DNLS
	conjugate reduction and regularity of the reconstructed theta potentials.
	
	\item[(ii)]We combine the theory of squared eigenfunctions and recursion
	operators with Floquet theory to establish that the squared
	eigenfunctions span the solution space of the linearized equation at regular eigenvalues. By continuation, the formulas for the Floquet multipliers
	also hold at exceptional eigenvalues. These formulas determine the full stability
	spectrum and the $P$-subharmonic spectrum for every $P\in\mathbb N^+$.
	
	\item[(iii)] We give a complete analytic
	classification of $P$-subharmonic spectral stability for DNLS elliptic
	function solutions of Types~A--C, with necessary and sufficient criteria
	for every $P\in\mathbb N^+$. Earlier studies address co-periodic
	stability for restricted wave families \cite{Hakkaev2021} or combine
	analytic results with numerical Lax spectra \cite{ChenPelinovskyUpsal2021}.
	We prove spectral stability for Type~A. For Type~B and Type~C solutions, we obtain
	the $P$-subharmonic criteria by classifying the zero level sets of the
	real parts of the spatial and temporal exponents, determining their
	intersections, and estimating the Floquet phases.
\end{itemize}

Table~\ref{Tab-main-notation} summarizes the main notation.
\begin{table}[H]
\centering
\caption{Main notation.}
\label{Tab-main-notation}
\small
\setlength{\tabcolsep}{5pt}
\renewcommand{\arraystretch}{1.04}
\begin{tabular}{@{}p{0.28\linewidth}p{\dimexpr0.72\linewidth-2\tabcolsep\relax}@{}}
\toprule
\textbf{Symbols} & \textbf{Meaning}\\
\midrule
$u,U,\nu,2\omega_1$ & DNLS solution, periodic factor, squared modulus, and the spatial period of $U$.\\
$\lambda,\Lambda,Y,\mathcal E$ & Spectral parameter and coordinates $(\Lambda,Y)$ on the genus-one spectral curve $\mathcal E$, with $\Lambda=\lambda^2$.\\
$\mathscr P,\tilde{\mathscr P}$; $\lambda^{(j)},\Lambda^{(j)}$ & Spectral polynomials and their branch values.\\
$z,\kappa,\rho,\mathfrak Z$ & Uniformizing parameter, Abel parameters of the points at infinity, and set of branch-point representatives in $\mathcal S$.\\
$\eta,\wp,\wp'$ & $\eta=\zeta(\omega_1)/\omega_1$, with $\wp$ and $\wp'$ evaluated at $\kappa-\rho$ when written without arguments.\\
$I,\Omega$ & Spatial exponent $I$ and temporal exponent $\Omega=-16Y$.\\
$F,m$ & Floquet phase and multiplier, related by $m=e^{\mathrm iF}$.\\
$P,\Sigma,\Sigma_P$ & Period multiple, full stability spectrum, and $P$-subharmonic spectrum.\\
$\mathcal S,\mathcal Q,\mathcal Q_P$ & Selected $z$-domain, zero level set of $\operatorname{Re}(I)$ in $\mathcal S$, and its subset with $m^P=1$.\\
$\mathcal W,\mathcal I$ & Upper-half-plane zero level set of $\operatorname{Re}(\Omega)$ and its intersections with $\Lambda(\mathcal Q)$ away from branch values.\\
$q,\varepsilon$ & Difference of the centers of the two branch-value pairs, and the sign distinguishing the Type~B cases.\\
$\tau,S,I_-$ & Type~B sign parameter $\tau$ and test polynomial $S$, and the Type~C sign parameter $I_-$.\\
\bottomrule
\end{tabular}
\end{table}

\subsection{Outline of this paper}

The organization of this paper is as follows.
In Section~\ref{Section-solution}, we construct the elliptic
function solutions and their Lax eigenfunctions in terms of
theta functions, prove the conjugate reduction and regularity,
and obtain the corresponding Weierstrass representations.
In Section~\ref{Section-linearized}, we use squared eigenfunctions
to solve the linearized eigenvalue problem and determine its Floquet
multipliers at all finite spectral values.
In Section~\ref{sec:spectral-level-sets}, we study the zero level
sets of the real parts of the spatial and temporal exponents.
In Section~\ref{sec:P-subharmonic stability}, we analyze
their intersections and the Floquet phases to obtain
the spectral and $P$-subharmonic stability criteria.
The Appendix collects the elliptic function identities
and inequalities used in the proofs.

	\section{The KN hierarchy and the elliptic function solutions}\label{Section-solution}
In this section, we construct the elliptic function solutions of the DNLS equation together with the fundamental solution matrix to the associated Lax pair from the stationary KN hierarchy. The explicit representations of these solutions is essential for the analysis on the Floquet modes, zero level sets and consequently the stability results.
Subsection~\ref{subsec:stationary-data} derives the solution to the stationary zero curvature equation and the spectral polynomial associated with the elliptic functions.
Subsection~\ref{subsec:curve-data} constructs the theta-function representations and proves the conjugate reduction and regularity.
Subsection~\ref{subsec:direct-u-reconstruction} further represents the derived solutions in terms of Weierstrass sigma functions.

Throughout, we write $w=w_r+\mathrm i w_i$ for $w\in\mathbb C$.

\subsection{The solution to the stationary zero-curvature equation }\label{subsec:stationary-data}

In this subsection,
We derive the solution matrix $\mathbf{M}$ to the stationary zero-curvature equation from the Laurent coefficients of the generating matrix $\mathbf\Psi$, whose determinant supplies the spectral curve for the construction of the algebro-geometric solutions.
The KN spectral problem generates an infinite hierarchy of
	integrable equations \cite{KaupNewell1978}. The DNLS equation is the first nontrivial positive flow, which possesses
	infinitely many conservation laws
	\begin{equation*}
		\mathcal{H}_0 = \int_{-\omega_1}^{\omega_1} |u|^2\,\mathrm{d}x,\quad
		\mathcal{H}_1 = \int_{-\omega_1}^{\omega_1}
		\Bigl(\frac{\mathrm{i}}{2}(u^*u_x-uu_x^*)-|u|^4\Bigr)\,\mathrm{d}x,\quad\ldots,
	\end{equation*}
	The corresponding Hamiltonian flows can be written as
	\begin{equation*}
		\mathbf{u}_{t_i}=
		\begin{pmatrix}
			0 & \partial_x \\
			\partial_x & 0
		\end{pmatrix}
		\mathcal{H}_i'(\mathbf{u}),\quad i=0,1,\ldots,
	\end{equation*}
	where the prime denotes the variational derivative with respect to
	$\mathbf u=(u,u^*)^\mathsf T$. Direct variation gives
	$u_{t_0}=u_x$ and $u_{t_1}=\mathrm i u_{xx}-2(|u|^2u)_x$,
	so the first nontrivial positive flow is \eqref{Eq-DNLS}.

	Let $\mathbf t=(x,t_1,\ldots)$ denote the hierarchy times, with $t_{i}$, $i\geq1$, corresponding to the positive flows. Write the wave function in the form \begin{equation}\label{eq:wavefunc} \mathbf\Phi(x,\mathbf{t};\lambda) = \mathbf m(x,\mathbf{t};\lambda) \exp\Big( -2\mathrm i\lambda^2\bm\sigma_3 \Big(x+\sum_{i=1}^{\infty}(2\lambda)^{2i}t_i\Big) \Big),
	\end{equation} 
	where $\mathbf m(x,\mathbf t;\lambda)=\mathbf m_0(x,\mathbf t)+\mathcal O(\lambda^{-1})$
as $\lambda\to\infty$, with $\mathbf m_0$ invertible and diagonal.
Substitute \eqref{eq:wavefunc} into $\mathbf\Phi_x=\mathbf U\mathbf\Phi$ gives $(\mathbf m_0)_x=-\mathrm i|u|^2\bm\sigma_3\mathbf m_0$.
 Define the matrix \begin{equation}\label{eq:Psi-intro} \mathbf \Psi(x,\mathbf t;\lambda) := \mathbf m(x,\mathbf t;\lambda)\bm\sigma_3\mathbf m^{-1}(x,\mathbf t;\lambda). \end{equation} It is evidently that $\mathbf\Psi=\mathbf\Phi\bm\sigma_3\mathbf\Phi^{-1}$. The spatial part of \eqref{Eq-Lax pair}, $\bm\sigma_3^2=\mathbb I_2$, and the diagonal leading term $\mathbf m_0$ give \begin{equation}\label{Eq-Psi-seetings} 
		\mathbf \Psi_x=[ \mathbf U,\mathbf \Psi],\quad \mathbf \Psi^2=\mathbb{I}_2,\quad \mathbf \Psi=\bm{\sigma}_3+\mathcal{O}(\lambda^{-1}). \end{equation} The matrix $\mathbf\Psi$ serves as the generating matrix for the positive KN hierarchy. Introduce the coefficients $\mathbf\Psi_i:=\mathbf\Psi_i(x,\mathbf t)$ through its Laurent expansion at $\lambda=\infty$, \begin{equation}\label{Eq-Psi-expansion-0} \mathbf\Psi=\sum_{i=0}^\infty\mathbf\Psi_i\lambda^{-i}. \end{equation} 
	In the first equation in \eqref{Eq-Psi-seetings}, equating Laurent coefficients gives
	\begin{equation}\label{Eq-recursive-1}
	\mathrm{i}\mathbf\Psi_{j,x}
	=2([\mathbf\Psi_0,\mathbf\Psi_{j+2}]+[\mathbf\Psi_1,\mathbf\Psi_{j+1}]),\quad j\geq 0,
	\end{equation}
	Similarly, the second equation in \eqref{Eq-Psi-seetings} gives 
	\begin{equation}\label{Eq-recursive-2}
		\sum_{i=0}^{j}\mathbf \Psi_i \mathbf \Psi_{j-i}=\mathbf{0},\quad j\geq 1.
	\end{equation}
Starting from $\mathbf\Psi_0=\bm\sigma_3$ and $\mathbf\Psi_1=\mathrm i\mathbf Q$, equations \eqref{Eq-recursive-1} and \eqref{Eq-recursive-2} determine the off-diagonal and diagonal parts of each subsequent coefficient, respectively.
	Moreover, the corresponding Lax matrices are obtained by taking \begin{equation}\label{Eq-U-V-lambda} 
		\mathbf V_n(\lambda,\mathbf Q)
		=
		\lambda(-\mathrm{i}(2\lambda)^{2n+1}\mathbf{\Psi})_+.
	\end{equation} where $(\cdot)_+$ denotes the regular part in $\lambda$, consisting of the nonnegative powers. Differentiate $\mathbf\Psi=\mathbf\Phi\bm\sigma_3\mathbf\Phi^{-1}$ with respect to $t_n$. It then follows from $\mathbf\Phi_{t_n}=\mathbf V_n\mathbf\Phi$ that \begin{equation}\label{eq:zerocurv0} \mathbf \Psi_{t_n}(x,\mathbf t;\lambda) = [\mathbf V_n(\lambda,\mathbf Q),\mathbf \Psi(x,\mathbf t;\lambda)]. \end{equation}  The compatibility of $\mathbf\Phi_x=\mathbf U\mathbf\Phi$ and $\mathbf\Phi_{t_n}=\mathbf V_n\mathbf\Phi$ generates the positive KN hierarchy.

	For a genus-$g$ quotient spectral curve, we seek a polynomial matrix
	$\mathbf{M}(\lambda)$ satisfying the stationary zero-curvature
	equations $\mathbf{M}_x=[\mathbf{U},\mathbf{M}]$ and $\mathbf{M}_{t_n}=[\mathbf{V}_n,\mathbf{M}]$. It is obtained by taking the regular
	part of a finite linear combination 
	\begin{equation}\label{Eq-M}
		\mathbf M(\lambda):=
		\left(\sum_{i=0}^{g+1}\alpha_i\mathbf\Psi(x,\mathbf t;\lambda)\lambda^{2i}\right)_+
		=
		\sum_{i=0}^{2(g+1)}
		\sum_{j=[\frac{i+1}{2}]}^{g+1}
		\alpha_j\mathbf\Psi_{2j-i}\lambda^i,
	\end{equation}
where $\alpha_0,\ldots,\alpha_{g+1}$ are constants independent of
$x$ and $t$, 
and $[\cdot]$ denotes the integer part. 
	
 \begin{prop}\label{prop:intro-M}
		The polynomial matrix $\mathbf M(\lambda)$ defined by \eqref{Eq-M}
		under the constraint
		\begin{equation}\label{eq:constraint-intro}
			\sum_{j=0}^{g+1}\alpha_j\mathbf\Psi_{2j+1}=\mathbf{0},
		\end{equation}
		 solves $\mathbf{M}_x=[\mathbf U,\mathbf M]$ and $\mathbf M_t=[\mathbf V,\mathbf M]$.
	\end{prop}

\begin{proof}
Set $\mathbf A=\sum_{j=0}^{g+1}\alpha_j\lambda^{2j}\mathbf\Psi$ and write its negative part as
$\mathbf A_-=\sum_{\ell\geq1}\mathbf B_\ell\lambda^{-\ell}$, where
$\mathbf B_\ell=\sum_j\alpha_j\mathbf\Psi_{2j+\ell}$.
The constraint is $\mathbf B_1=0$.
Taking regular parts of $\mathbf A_x=[\mathbf U,\mathbf A]$ and $\mathbf A_t=[\mathbf V,\mathbf A]$ reduces the claim to
$[\mathbf U,\mathbf A_-]_+=[\mathbf V,\mathbf A_-]_+=0$.

By the symmetry $\mathbf U(\lambda)=\bm\sigma_3\mathbf U(-\lambda)\bm\sigma_3$,
the series $\bm\sigma_3\mathbf\Psi(-\lambda)\bm\sigma_3$ also satisfies \eqref{Eq-Psi-seetings}.
The recurrence \eqref{Eq-recursive-1} and the normalization $\mathbf\Psi^2=\mathbb I_2$
uniquely determine the Laurent coefficients $\mathbf{\Psi}_i$.
Thus the even coefficients $\mathbf\Psi_{2j},\mathbf B_{2j}$ are diagonal and the odd coefficients are off-diagonal.
Since $\mathbf U=-2\mathrm i(\mathbf\Psi_0\lambda^2+\mathbf\Psi_1\lambda)$, this gives $[\mathbf U,\mathbf A_-]_+=0$.
Similarly, $\mathbf V=-8\mathrm i\sum_{j=0}^3\mathbf\Psi_j\lambda^{4-j}$ gives
\begin{equation}\label{Eq-V-commutator}
[\mathbf V,\mathbf A_-]_+
=-8\mathrm i\bigl(([\mathbf\Psi_0,\mathbf B_3]+[\mathbf\Psi_1,\mathbf B_2])\lambda
+[\mathbf\Psi_1,\mathbf B_3]\bigr).
\end{equation}
Differentiating $\mathbf B_1=0$ and using \eqref{Eq-recursive-1} yields
\begin{equation}\label{Eq-proof-B-relation}
[\mathbf\Psi_0,\mathbf B_3]+[\mathbf\Psi_1,\mathbf B_2]=0.
\end{equation}
Because $\mathbf B_2$ is diagonal and traceless, $\mathbf B_2=c\mathbf\Psi_0$.
Hence $[\mathbf\Psi_0,\mathbf B_3-c\mathbf\Psi_1]=0$.
The second argument is off-diagonal, so $\mathbf B_3=c\mathbf\Psi_1$ and $[\mathbf\Psi_1,\mathbf B_3]=0$, completing the proof.
\end{proof}

For elliptic function solutions, we set $g=1$ and impose
\eqref{eq:constraint-intro} with $\alpha_2=-1$ and $\alpha_1=s_1/2$,
where $s_1$ and $\alpha_0$ are real constants.
By \eqref{Eq-Q}, $\mathbf U^\dagger(\lambda^*;\mathbf Q)=-\mathbf U(\lambda;\mathbf Q)$, so $\mathbf\Psi^\dagger(\lambda^*)$ satisfies \eqref{Eq-Psi-seetings}.
The Laurent expansions of $\mathbf\Psi^\dagger(\lambda^*)$ and $\mathbf\Psi(\lambda)$
satisfy the same recursions \eqref{Eq-recursive-1} and \eqref{Eq-recursive-2}.
Their first two coefficients are $\bm\sigma_3$ and $\mathrm i\mathbf Q$ in both cases,
since $\mathbf Q^\dagger=-\mathbf Q$.
The recursions therefore give $\mathbf\Psi_j^\dagger=\mathbf\Psi_j$ for all $j\geq0$.
The even coefficients are traceless and diagonal, hence the constant term of $\mathbf M$ is
\begin{equation*}
	\alpha_0\mathbf\Psi_0+\frac{s_1}{2}\mathbf\Psi_2-\mathbf\Psi_4
	=\gamma\bm\sigma_3,\quad \gamma\in\mathbb R.
\end{equation*}
At $\lambda=0$, $\mathbf U=\mathbf V=\mathbf0$, so Proposition~\ref{prop:intro-M} gives $\gamma_x=\gamma_t=0$.
Identifying the positive powers in $\mathbf M$ with the Lax matrices in \eqref{Eq-U-V-lambda} with $n=0,1$ gives
\begin{equation}\label{Eq-M-1}
	\begin{aligned}
		\mathbf M(\lambda)
		=
		-\frac{\mathrm i}{8}\mathbf V(\lambda,\mathbf Q)
		+\frac{\mathrm i s_1}{4}\mathbf U(\lambda,\mathbf Q)
		+\gamma\bm\sigma_3.
	\end{aligned}
\end{equation}
Define the polynomial
\begin{equation}\label{Eq-P-lambda}
	\mathscr P(\lambda):=\det(\mathbf M(\lambda)).
\end{equation}
The stationary zero-curvature equations imply that $\mathscr P$
is independent of $x$ and $t$.
The symmetries of $\mathbf M$ make $\mathscr P$ even and give
$
	\mathscr P(\lambda^*)=\mathscr P^*(\lambda).
$
Direct substitution gives the polynomial \eqref{Eq-P-polynomial}.

\subsection{The genus-one algebro-geometric solutions}\label{subsec:curve-data}
In this subsection, we replace $u^*$ by $v$ in the Lax matrices
$\mathbf U$ and $\mathbf V$, treating $u$ and $v$ as independent fields.
We impose the stationary zero-curvature equations
$\mathbf M_x=[\mathbf U,\mathbf M]$ and $\mathbf M_t=[\mathbf V,\mathbf M]$
and retain the Type~A--C spectral data in \eqref{Eq-A-branch}--\eqref{Eq-C-lambda}.
After constructing the theta-function representations, we verify the conjugate
reduction $v=u^*$ and regularity. We begin with the moving coordinates suggested by
\eqref{Eq-M-1},
\begin{equation}\label{Eq-coordinate-transformation}
	(x,t)\xLeftrightarrow[\ t=t\ ]{\ \xi=x+2s_1t\ }(\xi,t).
\end{equation}

\subsubsection{The spectral curve and Abel map}
We pass to the elliptic quotient of the spectral curve and choose the Abel coordinates for the theta construction. Consider the gauge matrix
\begin{equation}\label{Eq-quotient-stationary-matrix-AG}
	\mathbf G(\lambda):=
	\begin{pmatrix}
		1&0\\
		0&\lambda
	\end{pmatrix}.
\end{equation}
Applying this gauge to $\mathbf M$ in \eqref{Eq-M-1}, with
$\mathbf U$ and $\mathbf V$ from \eqref{Eq-Q}, gives
\begin{equation}\label{Eq-quotient-stationary-matrix-entries-AG}
	\mathbf G(\lambda)\mathbf M(\xi,t;\lambda)\mathbf G(\lambda)^{-1}
	=\begin{pmatrix}
		-\lambda^4+\dfrac{s_1+\nu}{2}\lambda^2+\gamma
		&u(\lambda^2-\mu)\\[2mm]
		v\lambda^2(\lambda^2-\chi)
		&\lambda^4-\dfrac{s_1+\nu}{2}\lambda^2-\gamma
	\end{pmatrix},
\end{equation}
where
\begin{equation}\label{Eq-nu-mu}
 \nu:=uv,\quad
 \mu:=-\frac{\mathrm i}{4}\frac{u_\xi}{u}+\frac{s_1+\nu}{2},\quad
 \chi:=\frac{\mathrm i}{4}\frac{v_\xi}{v}+\frac{s_1+\nu}{2}.
\end{equation}
Applying this gauge transformation to \eqref{Eq-Lax pair}
in the moving coordinates gives
\begin{equation}\label{Eq-Lax-pair-2}
	\tilde{\mathbf\Phi}_\xi
	=(\mathbf G\mathbf U\mathbf G^{-1})\tilde{\mathbf\Phi},
	\quad
	\tilde{\mathbf\Phi}_t
	=8\mathrm i\bigl(\mathbf G\mathbf M\mathbf G^{-1}
	-\gamma\bm\sigma_3\bigr)\tilde{\mathbf\Phi},
\end{equation}
where $\tilde{\mathbf\Phi}:=\mathbf G\mathbf\Phi$
and the second equation follows from \eqref{Eq-M-1}.
The compatibility condition of \eqref{Eq-Lax-pair-2}
gives the coupled KN system, which reduces to \eqref{Eq-DNLS}
in the moving coordinates $(\xi,t)$ when $v=u^*$.

Denote the eigenvalues of the polynomial matrix $\mathbf M(\lambda)$
by $\pm\mathrm i y$. Their product is the determinant, so $y^2=\mathscr P(\lambda)$.
Since the entries in \eqref{Eq-quotient-stationary-matrix-entries-AG}
depend on $\lambda$ only through $\lambda^2$, the same is true of
$\mathscr P(\lambda)$. We therefore introduce the genus-one quotient
curve $\mathcal E$, obtained by adding the two points at infinity
to the affine curve
\begin{equation}\label{Eq-elliptic-quotient-polynomial}
	\bigl\{(\Lambda,Y)\mid
	Y^2=\tilde{\mathscr P}(\Lambda)
	:=-\Lambda^4+s_1\Lambda^3-s_2\Lambda^2+s_3\Lambda-s_4\bigr\},
	\quad \Lambda=\lambda^2,\quad Y=y.
\end{equation}
For a finite point $\mathsf P=(\Lambda,Y)$ on $\mathcal E$, the projection
$\mathrm{Proj}_{\Lambda}:\mathcal E\to\mathbb{CP}^1$ sends $\mathsf P$ to $\Lambda$.
Over a finite $\Lambda$ with $\tilde{\mathscr P}(\Lambda)\neq0$, there are two points
on $\mathcal E$, exchanged by $\iota(\Lambda,Y)=(\Lambda,-Y)$.
The four simple zeros $\Lambda^{(i)}:=(\lambda^{(i)})^2$, $i=1,2,3,4$,
are the branch values, and $\mathsf P^{(i)}:=(\Lambda^{(i)},0)$ are the
corresponding branch points.

The coefficients of $\tilde{\mathscr P}$ are real, so complex conjugation
$\mathcal C(\mathsf P)=\mathsf P^*:=(\Lambda^*,Y^*)$ defines an
antiholomorphic involution on $\mathcal E$ and exchanges the two points
at infinity. For an oriented path $\gamma$, we denote its conjugate by
$\gamma^*(t)=\mathcal C(\gamma(t))$, with the same parameter direction.

\begin{figure}[!htbp]
	\centering
	\tikzset{
		branch/.style={circle,fill=red!75!black,inner sep=1.35pt},
		cut/.style={red!75!black,line width=1.05pt},
		cycle/.style={black,line width=0.75pt},
		oriented/.style={postaction={decorate},decoration={markings,
				mark=at position 0.52 with {\arrow{>}}}},
		other/.style={cycle,dash pattern=on 2pt off 1.4pt},
		axis/.style={->,black!55,line width=0.4pt}}
	\begin{subfigure}[t]{0.32\linewidth}
		\centering
		\begin{tikzpicture}[x=0.77cm,y=0.77cm,font=\footnotesize]
			\path[use as bounding box] (-3.15,-2.05) rectangle (3.45,2.35);
			\draw[axis] (-3.05,0) -- (2.25,0) node[above] {$\Lambda_r$};
			\draw[axis] (1.05,-1.85) -- (1.05,2.05) node[right] {$\Lambda_i$};
			\draw[cut] (-2.75,0) -- (-1.70,0);
			\draw[cut] (-0.55,0) -- (0.40,0);
			\draw[cycle] (-2.10,0) ellipse (0.96 and 1.15);
			\draw[cycle,->] (-2.10,1.15) arc[start angle=90,end angle=35,
			x radius=0.96,y radius=1.15];
			\node at (-2.95,1.25) {$\mathfrak a$};
			\draw[cycle,oriented] (-2.20,0)
			.. controls (-2.10,1.80) and (-0.20,1.80) .. (0.05,0);
			\draw[other,oriented] (0.05,0)
			.. controls (-0.20,-0.80) and (-2.10,-0.80) .. (-2.20,0);
			\node at (-0.93,1.58) {$\mathfrak b$};
			\node[branch,label={[xshift=4pt]above:$\Lambda^{(1)}$}] at (-2.75,0) {};
			\node[branch,label={above:$\Lambda^{(2)}$}] at (-1.70,0) {};
			\node[branch,label={above:$\Lambda^{(3)}$}] at (-0.55,0) {};
			\node[branch,label={above:$\Lambda^{(4)}$}] at (0.40,0) {};
			\draw[thin] (2.93,0) circle (0.13);
			\fill (2.93,0) circle (0.025);
			\node[below,inner sep=4pt] at (2.93,-0.13) {$\mathsf P_{\infty_+}$};
		\end{tikzpicture}
		\caption{Type~A.}
	\end{subfigure}
	\hfill
	\begin{subfigure}[t]{0.32\linewidth}
		\centering
		\begin{tikzpicture}[x=0.77cm,y=0.77cm,font=\footnotesize]
			\path[use as bounding box] (-3.15,-2.05) rectangle (3.45,2.35);
			\draw[axis] (-3.05,0) -- (2.25,0) node[above] {$\Lambda_r$};
			\draw[axis] (0,-1.85) -- (0,2.05) node[right] {$\Lambda_i$};
			\draw[cut] (-1.25,-0.95) -- (-1.25,0.95);
			\draw[cut] (1.15,-1.12) -- (1.15,1.12);
			\draw[cycle] (-1.25,0) ellipse (1.15 and 1.45);
			\draw[cycle,->] (-1.25,1.45) arc[start angle=90,end angle=35,
			x radius=1.15,y radius=1.45];
			\node at (-2.48,1.10) {$\mathfrak a$};
			\draw[cycle,oriented] (-1.25,0.75)
			.. controls (-0.65,0.25) and (0.60,0.40) .. (1.15,0.90);
			\draw[other,oriented] (1.15,0.90)
			.. controls (1.85,1.55) and (0.90,1.85) .. (0,1.77)
			.. controls (-0.90,1.80) and (-2.15,1.42) .. (-1.25,0.75);
			\node at (0.55,1.40) {$\mathfrak b$};
			\node[branch] at (-1.25,-0.95) {};
			\node[branch] at (-1.25,0.95) {};
			\node[anchor=west,inner sep=1pt] at (-1.18,-0.95) {$\Lambda^{(1)}$};
			\node[anchor=west,inner sep=1pt] at (-1.18,0.95) {$\Lambda^{(2)}$};
			\node[branch,label={right:$\Lambda^{(3)}$}] at (1.15,1.12) {};
			\node[branch,label={right:$\Lambda^{(4)}$}] at (1.15,-1.12) {};
			\draw[thin] (2.93,0) circle (0.13);
			\fill (2.93,0) circle (0.025);
			\node[below,inner sep=4pt] at (2.93,-0.13) {$\mathsf P_{\infty_+}$};
		\end{tikzpicture}
		\caption{Type~B solutions.}
	\end{subfigure}
	\hfill
	\begin{subfigure}[t]{0.32\linewidth}
		\centering
		\begin{tikzpicture}[x=0.77cm,y=0.77cm,font=\footnotesize]
			\path[use as bounding box] (-3.15,-2.05) rectangle (3.45,2.35);
			\draw[axis] (-3.05,0) -- (2.25,0) node[above] {$\Lambda_r$};
			\draw[axis] (0,-1.85) -- (0,2.05) node[right] {$\Lambda_i$};
			\draw[cut] (-2.20,0) -- (-0.90,0);
			\draw[cut] (1.05,-0.95) -- (1.05,0.95);
			\draw[cycle] (-1.55,0) ellipse (1.15 and 0.95);
			\draw[cycle,->] (-1.55,0.95) arc[start angle=90,end angle=65,
			x radius=1.15,y radius=0.95];
			\node at (-2.70,1.03) {$\mathfrak a$};
			\draw[cycle,oriented] (-2.00,0)
			.. controls (-1.20,-1.0) and (0.40,-0.80) .. (1.05,-0.75);
			\draw[other,oriented] (1.05,-0.75)
			.. controls (1.80,-0.60) and (1.90,-1.40) .. (0.30,-1.62)
			.. controls (-0.90,-1.85) and (-2.70,-1.45) .. (-2.65,-0.20)
			.. controls (-2.60,0.48) and (-2.22,0.50) .. (-2.00,0);
			\node at (0.42,-0.48) {$\mathfrak b$};
			\node[branch,label={right:$\Lambda^{(1)}$}] at (1.05,0.95) {};
			\node[branch,label={below left:$\Lambda^{(2)}$}] at (1.05,-0.95) {};
			\node[branch,label={[xshift=2pt]below:$\Lambda^{(3)}$}] at (-2.20,0) {};
			\node[branch,label={above:$\Lambda^{(4)}$}] at (-0.90,0) {};
			\draw[thin] (2.93,0) circle (0.13);
			\fill (2.93,0) circle (0.025);
			\node[below,inner sep=4pt] at (2.93,-0.13) {$\mathsf P_{\infty_+}$};
		\end{tikzpicture}
		\caption{Type~C solutions.}
	\end{subfigure}
	\caption{A canonical homology basis $(\mathfrak a,\mathfrak b)$ on $\mathcal E$,
projected onto the $\Lambda$-plane. Red segments mark branch cuts.
Solid and dashed portions of the cycles lie on the sheets containing
$\mathsf P_{\infty_+}$ and $\mathsf P_{\infty_-}$, respectively.
The orientations give $[\mathfrak a]\circ[\mathfrak b]=1$.}
	\label{Fig-genus-one-homology-basis}
\end{figure}
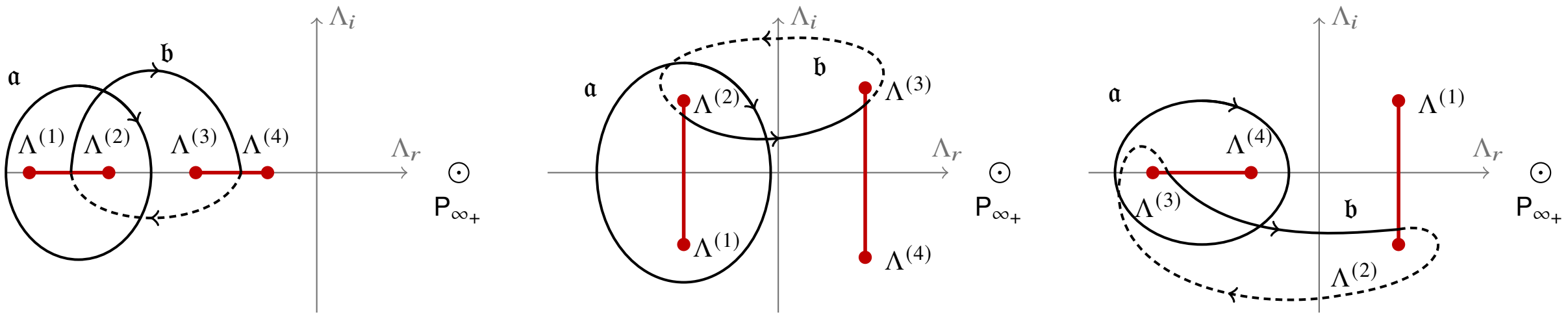

To define the periods, choose oriented cycles $\mathfrak a,\mathfrak b$
whose classes form a basis of $H_1(\mathcal E;\mathbb Z)$ with
$[\mathfrak a]\circ[\mathfrak b]=1$. Here $[\gamma]$ is the homology
class of a closed cycle $\gamma$, and $\circ$ counts the intersections
of transverse representatives with signs.
Figure~\ref{Fig-genus-one-homology-basis} shows the branch cuts and the
projected cycles for all three configurations, following the convention of
\cite[Fig.~1]{LingSun2025TwoPhase}. The two sheets are joined crosswise
along the cuts as in \cite[Sec.~1.2.1 and Fig.~1.20]{Bobenko2011}.

In Figure~\ref{Fig-genus-one-homology-basis}, conjugation reflects each
projected cycle across the real axis and swaps its solid and dashed portions.
Tracing the reflected cycles across the cuts gives $[\mathfrak a^*]=[\mathfrak a]$
in all three cases and $[\mathfrak b^*]=-[\mathfrak b]$ for Types~A and~B.

For Type~C, write $[\mathfrak b^*]=m[\mathfrak a]+n[\mathfrak b]$.
The two cycles meet once on the real cut. In projection, the tangent to
$\mathfrak b^*$ points up and to the right, and the tangent to $\mathfrak b$
points down and to the right. In this order the intersection has sign $-1$, so
$m=[\mathfrak b^*]\circ[\mathfrak b]=-1$.
Conjugation reverses the orientation of $\mathcal E$ and preserves
$[\mathfrak a]$, so $n=[\mathfrak a]\circ[\mathfrak b^*]
=-[\mathfrak a]\circ[\mathfrak b]=-1$. Hence
\begin{equation}\label{Eq-homology-conjugation-AG}
	[\mathfrak a^*]=[\mathfrak a],\quad
	[\mathfrak b^*]=
	\begin{cases}
		-[\mathfrak b],&\text{for Type~A and Type~B solutions},\\
		-[\mathfrak a]-[\mathfrak b],&\text{for Type~C solutions}.
	\end{cases}
\end{equation}

The space of holomorphic differentials on $\mathcal E$ is
one-dimensional and is generated by $\mathrm d\Lambda/Y$.
Define the half-periods by
\begin{equation}\label{Eq-direct-Abel-coordinate}
	\omega_1:=\frac18\oint_{\mathfrak a}\frac{\mathrm d\Lambda}{Y},
	\qquad
	\omega_3:=-\frac18\oint_{\mathfrak b}\frac{\mathrm d\Lambda}{Y},
	\qquad
	\omega_2:=-\omega_1-\omega_3.
\end{equation}
Since $\bigl(\oint_\gamma\mathrm d\Lambda/Y\bigr)^*=\oint_{\gamma^*}\mathrm d\Lambda/Y$, \eqref{Eq-homology-conjugation-AG} gives
\begin{equation}\label{Eq-period-conjugation-AG}
 \omega_1^*=\omega_1,\quad
 \omega_3^*=
 \begin{cases}
 -\omega_3,&\text{for Type~A and Type~B solutions},\\
 \omega_1-\omega_3,&\text{for Type~C solutions}.
 \end{cases}
\end{equation}
The Riemann bilinear relations imply that $\omega_1\neq0$.
Reversing both cycles if necessary preserves their intersection number
and gives $\omega_1>0$.
Define
\begin{equation*}
 \mathcal{B}:=-2\pi\mathrm i\frac{\omega_3}{\omega_1}.
\end{equation*}
The Riemann bilinear relations give $\operatorname{Re}(\mathcal B)<0$
\cite[Theorem~16]{Bobenko2011}.
Since $\operatorname{Re}(\mathcal B)
=2\pi\operatorname{Im}(\omega_3)/\omega_1$, it follows that
$\operatorname{Im}(\omega_3)<0$.
Equation~\eqref{Eq-period-conjugation-AG} also gives
$\operatorname{Re}(\omega_3)=0$ for Type~A and Type~B solutions,
and $\operatorname{Re}(\omega_3)=\omega_1/2$ for Type~C solutions.
Define the period lattice and Jacobi variety as
$\mathfrak L(\mathcal E):=2\pi\mathrm i\mathbb Z+\mathcal B\mathbb Z$,
$\operatorname{Jac}(\mathcal E):=\mathbb C/\mathfrak L(\mathcal E)$.
Fix a base point $\mathsf P_\star\in\mathcal E$.
The Abel map from $\mathcal E$ to $\operatorname{Jac}(\mathcal E)$ is given by
\begin{equation}\label{Eq-Abel-map-1}
	\mathcal A_{\mathsf P_\star}(\mathsf P)
	:=\frac{\pi\mathrm i}{4\omega_1}
	\int_{\mathsf P_\star}^{\mathsf P}\frac{\mathrm d\Lambda}{Y},
\end{equation}
where Abel coordinates are taken modulo $\mathfrak L(\mathcal E)$ unless a representative in $\mathbb C$ is specified.
For brevity, we write $\mathcal A:=\mathcal A_{\mathsf P_\star}$ below.

We construct the Baker--Akhiezer vector from the component ratio of an $\mathrm iY$-eigenvector of the gauged stationary matrix \eqref{Eq-quotient-stationary-matrix-entries-AG}:
\begin{equation}\label{Eq-component-ratio-AG}
	r(\xi,t;\mathsf P)
	:=\frac{\mathrm iY+\Lambda^2-\frac{s_1+\nu}{2}\Lambda-\gamma}
	{u(\Lambda-\mu)}
	=\frac{v\Lambda(\Lambda-\chi)}
	{\mathrm iY-\Lambda^2+\frac{s_1+\nu}{2}\Lambda+\gamma}.
\end{equation}
The expansions at the two points at infinity follow from \eqref{Eq-elliptic-quotient-polynomial}:
\begin{equation}\label{Eq-quotient-infinity-expansion}
	Y=\pm\mathrm i\left(
	\Lambda^2-\frac{s_1}{2}\Lambda+\frac{4s_2-s_1^2}{8}
	+\frac{-s_1^3+4s_1s_2-8s_3}{16\Lambda}
	+\mathcal O(\Lambda^{-2})\right),
	\quad \mathsf P\to\mathsf P_{\infty_\pm}.
\end{equation}
Substituting \eqref{Eq-quotient-infinity-expansion} into
\eqref{Eq-component-ratio-AG} and using $\nu=uv$ yields
\begin{equation}\label{Eq-component-ratio-infinity-AG}
	r(\xi,t;\mathsf P)=
	\begin{cases}
		-\dfrac{v}{2}-\dfrac{4s_2-s_1^2+8\gamma+4\nu\mu}
		{8u\Lambda}+\mathcal O(\Lambda^{-2}),
		&\mathsf P\to\mathsf P_{\infty_+},\\[2mm]
		\dfrac{2\Lambda}{u}+\dfrac{4\mu-2s_1-\nu}{2u}
		+\mathcal O(\Lambda^{-1}),
		&\mathsf P\to\mathsf P_{\infty_-}.
	\end{cases}
\end{equation}
To locate the zeros and poles of $r$, introduce the points
\begin{equation}\label{Eq-auxiliary-points-AG}
	\begin{aligned}
		&\mathsf P_0^\pm=(0,\pm\mathrm i\gamma),\\
		&\hat\mu=\left(\mu,
		\mathrm i\left(-\mu^2+\frac{s_1+\nu}{2}\mu+\gamma\right)\right),\\
		&\hat\chi=\left(\chi,
		-\mathrm i\left(-\chi^2+\frac{s_1+\nu}{2}\chi+\gamma\right)\right).
	\end{aligned}
\end{equation}

Taking the $(1,2)$-entry of
$(\mathbf G\mathbf M\mathbf G^{-1})_\xi
=\mathbf G[\mathbf U,\mathbf M]\mathbf G^{-1}$
and then setting $\Lambda=\mu$ gives
$-u\mu_\xi=-4uY(\hat\mu)$, so $\mu_\xi=4Y(\hat\mu)$.
Comparing coefficients in the two off-diagonal entries of
$(\mathbf G\mathbf M\mathbf G^{-1})_t
=-8\mathrm i\gamma[\bm\sigma_3,\mathbf G\mathbf M\mathbf G^{-1}]$
gives $u_t=-16\mathrm i\gamma u$, $v_t=16\mathrm i\gamma v$,
and $\mu_t=\chi_t=0$.
Thus $\nu=uv$, $\mu$, and $\chi$ depend only on $\xi$.
Choose $\nu_1:=\nu(0)>0$ and $\mu(0)=\chi(0)\in\mathbb R$.
By \eqref{Eq-nu-mu},
\begin{equation}\label{Eq-mu-Im}
 \mu-\chi=-\frac{\mathrm i}{4}\frac{\nu_\xi}{\nu},
\end{equation}
so $\nu_\xi(0)=0$.
Take $\mathsf P_\star=\hat\mu_0:=\hat\mu(0)$
as the base point of the Abel map.
Using $\mu_\xi=4Y(\hat\mu)$ and $\mu_t=0$ in the normalized Abel integral gives
\begin{equation}
	\frac{\mathrm d}{\mathrm d\xi}
	\mathcal A(\hat\mu(\xi))
	=\frac{\pi\mathrm i}{\omega_1},
	\quad
	\frac{\mathrm d}{\mathrm dt}
	\mathcal A(\hat\mu(\xi))=0.
\end{equation}
Integrating and using
$\mathcal A(\hat\mu_0)=0$, we obtain
\begin{equation}\label{Eq-Abel-linearization}
	\mathcal A(\hat\mu(\xi))
	=\frac{\pi\mathrm i}{\omega_1}\xi.
\end{equation}

We reconstruct $r$ from its divisor, which \eqref{Eq-component-ratio-AG} and the asymptotics \eqref{Eq-component-ratio-infinity-AG} identify as
\begin{equation}\label{Eq-quotient-ratio-divisor}
	\operatorname{div}(r)
	=\hat\chi+\mathsf P_0^-
	-\hat\mu-\mathsf P_{\infty_-}.
\end{equation}
Abel's theorem gives
\begin{equation}\label{Eq-conjugate-divisor-shift-AG}
	\mathcal A(\hat\chi)
	=\mathcal A(\hat\mu)
	+\mathcal A(\mathsf P_{\infty_-})
	-\mathcal A(\mathsf P_0^-).
\end{equation}
Define the theta function by
\[
\theta(w\mid\mathcal B)
:=\sum_{n\in\mathbb Z}
\exp\left(\frac12n^2\mathcal B+nw\right).
\]
It has simple zeros at
$w=-\mathcal K$ modulo $\mathfrak L(\mathcal E)$,
where $\mathcal K:=\pi\mathrm i+\mathcal B/2$.
To supply the fixed zero and pole of $r$, let $\mathrm d\Omega_0$ be the third-kind differential with residues $1$ at $\mathsf P_0^-$ and $-1$ at $\mathsf P_{\infty_-}$, normalized to have vanishing $\mathfrak a$-period. Define
\begin{equation}\label{Eq-Omega-0-definition}
	\Omega_0(\mathsf P)
	:=\int_{\hat\mu_0}^{\mathsf P}
	\mathrm d\Omega_0+c_0,
	\quad
	\lim_{\mathsf P\to\mathsf P_{\infty_-}}
	\frac{\exp(\Omega_0(\mathsf P))}{\Lambda}=1,
\end{equation}
The bilinear relation and \eqref{Eq-conjugate-divisor-shift-AG} give
\begin{equation}
\oint_{\mathfrak b}\mathrm d\Omega_0
=\mathcal A(\mathsf P_0^-)-\mathcal A(\mathsf P_{\infty_-})
=\mathcal A(\hat\mu)-\mathcal A(\hat\chi).
\end{equation}
Therefore, the component ratio can be represented as 
\begin{equation}\label{Eq-quotient-ratio-theta}
	r(\xi,t;\mathsf P)
	=C_r(\xi,t)
	\frac{\theta(\mathcal A(\mathsf P)-\mathcal A(\hat\chi)
		-\mathcal K\mid\mathcal B)}
	{\theta(\mathcal A(\mathsf P)-\mathcal A(\hat\mu)
		-\mathcal K\mid\mathcal B)}
	\exp(\Omega_0(\mathsf P)),
\end{equation}
where $C_r(\xi,t)$ is independent of $\mathsf P$.

Define the Baker--Akhiezer vector
$\bm\psi(\xi,t;\mathsf P)$ as the solution of
\eqref{Eq-Lax-pair-2} with the normalization
\begin{equation}\label{Eq-BA-normalization-AG}
 \bm\psi(0,0;\mathsf P)=(1,r(0,0;\mathsf P))^{\mathsf T}.
\end{equation}
The stationary zero-curvature equations preserve $\mathbf G\mathbf M\mathbf G^{-1}\bm\psi=\mathrm iY\bm\psi$, hence $(\bm\psi)_2=r(\bm\psi)_1$. Here $(\cdot)_i$ denotes the $i$-th component. Substitution into \eqref{Eq-Lax-pair-2} gives
\begin{equation}\label{Eq-BA-logarithmic-asymptotics-AG}
	\partial_\xi\log(\bm\psi)_1=-2\mathrm i\Lambda+2\mathrm iur,
	\quad
	\partial_t\log(\bm\psi)_1=-8(Y+\mathrm i\gamma).
\end{equation}
The principal parts of \eqref{Eq-BA-logarithmic-asymptotics-AG}
at $\mathsf P_{\infty_\pm}$ determine the exponential factors.
Let $\mathrm d\Omega_\xi$ be the normalized second-kind
differential with vanishing $\mathfrak a$-period whose
Abelian integral,
\begin{equation}\label{Eq-Omega-xi-definition}
	\Omega_\xi(\mathsf P)
	:=\int_{\mathsf P_0^-}^{\mathsf P}\mathrm d\Omega_\xi,
\end{equation}
satisfies
\begin{equation}\label{Eq-second-kind-principal-parts-AG}
	\Omega_\xi(\mathsf P)
	=\mp2\mathrm i\Lambda+\mathcal O(1),
	\quad \mathsf P\to\mathsf P_{\infty_\pm}.
\end{equation}
The second identity in
\eqref{Eq-BA-logarithmic-asymptotics-AG}
allows us to take
\begin{equation}
	\Omega_t(\mathsf P)
	:=-8\int_{\mathsf P_0^-}^{\mathsf P}\mathrm dY
	=-8(Y+\mathrm i\gamma).
\end{equation}
Matching the divisor and period multipliers using
\eqref{Eq-BA-logarithmic-asymptotics-AG}, the bilinear relation, and
\eqref{Eq-Abel-linearization} gives the following theta-function representation:
\begin{equation}\label{Eq-BA-theta-AG}
	\begin{aligned}
		(\bm\psi)_1(\xi,t;\mathsf P)
		&\xlongequal{\eqref{Eq-Abel-linearization}}
		C_\psi(\xi,t)
		\frac{\theta(\mathcal A(\mathsf P)-\mathcal A(\hat\mu)
			-\mathcal K\mid\mathcal B)}
		{\theta(\mathcal A(\mathsf P)-\mathcal K\mid\mathcal B)}
		\exp(\xi\Omega_\xi(\mathsf P)+t\Omega_t(\mathsf P)),\\[2mm]
		(\bm\psi)_2(\xi,t;\mathsf P)
		&\xlongequal{\eqref{Eq-quotient-ratio-theta}}
		C_\psi(\xi,t)C_r(\xi,t)
		\frac{\theta(\mathcal A(\mathsf P)-\mathcal A(\hat\chi)
			-\mathcal K\mid\mathcal B)}
		{\theta(\mathcal A(\mathsf P)-\mathcal K\mid\mathcal B)}
		\exp(\xi\Omega_\xi(\mathsf P)+t\Omega_t(\mathsf P)
		+\Omega_0(\mathsf P)).
	\end{aligned}
\end{equation}

\subsubsection{Theta-function reconstruction of the potentials}
The leading terms in \eqref{Eq-component-ratio-infinity-AG} recover the potentials through
\begin{equation}\label{Eq-direct-potential-limit}
	\begin{aligned}
		u(\xi,t)
		&=2\lim_{\mathsf P\to\mathsf P_{\infty_-}}
		\frac{\Lambda}{r(\xi,t;\mathsf P)}
		=2\lim_{\mathsf P\to\mathsf P_{\infty_-}}
		\Lambda\frac{(\bm\psi)_1}{(\bm\psi)_2},\\[1mm]
		v(\xi,t)
		&=-2\lim_{\mathsf P\to\mathsf P_{\infty_+}}
		r(\xi,t;\mathsf P)
		=-2\lim_{\mathsf P\to\mathsf P_{\infty_+}}
		\frac{(\bm\psi)_2}{(\bm\psi)_1}.
	\end{aligned}
\end{equation}
At $\mathsf P_0^-$, the gauged Lax pair
\eqref{Eq-Lax-pair-2} and the normalization
\eqref{Eq-BA-normalization-AG} give
$\bm\psi(\xi,t;\mathsf P_0^-)=(1,0)^{\mathsf T}$. Evaluating \eqref{Eq-BA-theta-AG} at $\mathsf P_0^-$
therefore gives
\begin{equation}\label{Eq-Cpsi-theta-AG}
	C_\psi(\xi,t)=
	\frac{\theta(\mathcal A(\mathsf P_0^-)-\mathcal K\mid\mathcal B)}
	{\theta(\mathcal A(\mathsf P_0^-)-\mathcal A(\hat\mu)
		-\mathcal K\mid\mathcal B)}.
\end{equation}
Applying Abel's theorem to the zeros $\mathsf P_0^\pm$ and poles $\mathsf P_{\infty_\pm}$ of $\Lambda$ gives, in $\operatorname{Jac}(\mathcal E)$,
\begin{equation}\label{Eq-Abel-lambda}
\mathcal A(\mathsf P_0^+)+\mathcal A(\mathsf P_0^-)
=\mathcal A(\mathsf P_{\infty_+})
+\mathcal A(\mathsf P_{\infty_-}).
\end{equation}
For the theta-function representations below, use compatible integration paths throughout
and choose representatives of the four Abel coordinates so that \eqref{Eq-Abel-lambda} holds in $\mathbb C$.
 Set
$\omega:=\Omega_\xi(\mathsf P_0^+)$ and
choose the constant normalization
$u(0,0)=\sqrt{\nu_1}>0$.
At $\mathsf P_0^+$, where $\Lambda=0$,
the second components of \eqref{Eq-Lax-pair-2}, with the entries in \eqref{Eq-quotient-stationary-matrix-entries-AG}, give
$\partial_\xi(\bm\psi)_2(\xi,t;\mathsf P_0^+)
=\partial_t(\bm\psi)_2(\xi,t;\mathsf P_0^+)=0$.
Evaluating \eqref{Eq-component-ratio-AG} at $\mathsf P_0^+=(0,\mathrm i\gamma)$ and using \eqref{Eq-BA-normalization-AG}, gives
\[
(\bm\psi)_2(\xi,t;\mathsf P_0^+)
=r(0,0;\mathsf P_0^+)
=\frac{2\gamma}{\sqrt{\nu_1}\mu(0)}.
\]
Since $(\bm\psi)_2(\xi,t;\mathsf P_0^+)=(\bm\psi)_2(0,0;\mathsf P_0^+)$ and $\Omega_t(\mathsf P_0^+)=-16\mathrm i\gamma$, evaluating \eqref{Eq-BA-theta-AG} at $\mathsf P_0^+$ and using \eqref{Eq-conjugate-divisor-shift-AG} and \eqref{Eq-Abel-lambda} gives
\begin{equation}\label{Eq-Cr-theta-AG}
\begin{aligned}
	C_r(\xi,t)
	={}&\frac{C_r(0,0)}{C_\psi(\xi,t)}
	\frac{\theta(\mathcal A(\mathsf P_{\infty_+})
		-\mathcal K\mid\mathcal B)}
	{\theta(\mathcal A(\mathsf P_{\infty_+})
		-\mathcal A(\hat\mu)-\mathcal K\mid\mathcal B)}
	\exp(-\omega\xi+16\mathrm i\gamma t),
\end{aligned}
\end{equation}
At $(\xi,t)=(0,0)$, comparing \eqref{Eq-quotient-ratio-theta} with \eqref{Eq-component-ratio-infinity-AG} gives
\begin{equation}\label{Eq-Cr0-theta-AG}
C_r(0,0)=\frac{2}{\sqrt{\nu_1}}
\frac{\theta(\mathcal A(\mathsf P_{\infty_-})
	-\mathcal K\mid\mathcal B)}
{\theta(\mathcal A(\mathsf P_0^-)
	-\mathcal K\mid\mathcal B)}.
\end{equation}
Substituting \eqref{Eq-Cpsi-theta-AG} and \eqref{Eq-Cr0-theta-AG} into \eqref{Eq-Cr-theta-AG} gives
\begin{equation}\label{Eq-Cr2-theta-AG}
	C_r(\xi,t)={}\frac{2}{\sqrt{\nu_1}}
	\frac{\theta(\mathcal A(\mathsf P_{\infty_+})-\mathcal K\mid\mathcal B)
		\theta(\mathcal A(\mathsf P_{\infty_-})-\mathcal K\mid\mathcal B)}
	{\theta^2(\mathcal A(\mathsf P_0^-)-\mathcal K\mid\mathcal B)}
	\frac{\theta(\mathcal A(\mathsf P_0^-)-\mathcal A(\hat\mu)-\mathcal K\mid\mathcal B)}
	{\theta(\mathcal A(\mathsf P_{\infty_+})-\mathcal A(\hat\mu)-\mathcal K\mid\mathcal B)}
	\exp(-\omega\xi+16\mathrm i\gamma t).
\end{equation}
Substituting this into \eqref{Eq-quotient-ratio-theta}, then applying \eqref{Eq-conjugate-divisor-shift-AG} and \eqref{Eq-direct-potential-limit}     , gives
\begin{equation}\label{Eq-u-theta-AG}
	\begin{aligned}
		u(\xi,t)={}&\sqrt{\nu_1}
		\frac{\theta^2(\mathcal A(\mathsf P_0^-)-\mathcal K\mid\mathcal B)}
		{\theta^2(\mathcal A(\mathsf P_0^-)-\mathcal A(\hat\mu)
			-\mathcal K\mid\mathcal B)}
		\prod_{\pm}
		\frac{\theta(\mathcal A(\mathsf P_{\infty_\pm})
			-\mathcal A(\hat\mu)-\mathcal K\mid\mathcal B)}
		{\theta(\mathcal A(\mathsf P_{\infty_\pm})
			-\mathcal K\mid\mathcal B)}
		\exp(\omega\xi-16\mathrm i\gamma t).
	\end{aligned}
\end{equation}
On the other hand, 
from the local behavior of $\mathrm d\Omega_0$ and the
normalization in \eqref{Eq-Omega-0-definition}, we have
\[
\exp(\Omega_0(\mathsf P))=
\begin{cases}
	c_+\bigl(1+\mathcal O(\Lambda^{-1})\bigr),
	&\mathsf P\to\mathsf P_{\infty_+},\\[1mm]
	\Lambda\bigl(1+\mathcal O(\Lambda^{-1})\bigr),
	&\mathsf P\to\mathsf P_{\infty_-},
\end{cases}
\]
where
\[
c_+:=\exp\left(c_0+
\int_{\hat\mu_0}^{\mathsf P_{\infty_+}}\mathrm d\Omega_0\right)
\neq0.
\]
Using this expansion in \eqref{Eq-quotient-ratio-theta} and the second reconstruction limit in \eqref{Eq-direct-potential-limit} gives
\begin{equation}\label{Eq-v}
v(\xi,t)=-2c_+C_r(\xi,t)
\frac{\theta(\mathcal A(\mathsf P_{\infty_+})
	-\mathcal A(\hat\chi)-\mathcal K\mid\mathcal B)}
{\theta(\mathcal A(\mathsf P_{\infty_+})
	-\mathcal A(\hat\mu)-\mathcal K\mid\mathcal B)}.
\end{equation}
Since $\chi(0)=\mu(0)$,
\eqref{Eq-auxiliary-points-AG} gives $\hat\chi(0)=\iota(\hat\mu_0)$.
Combining \eqref{Eq-conjugate-divisor-shift-AG} at $\xi=0$
with Abel's theorem applied to $\Lambda-\mu(0)$, we obtain
\begin{equation}\label{Eq-theta-reality-fixed-Abel}
\mathcal A(\mathsf P_0^-)=-\mathcal A(\mathsf P_{\infty_+}),
\quad
\mathcal A(\hat\chi)
=\mathcal A(\hat\mu)
+\mathcal A(\mathsf P_{\infty_+})
+\mathcal A(\mathsf P_{\infty_-}).
\end{equation}
Using \eqref{Eq-Cr2-theta-AG}, we rewrite \eqref{Eq-v} as
\begin{equation}\label{Eq-v-theta-AG}
	\begin{aligned}
		v(\xi,t)=&-\frac{4c_+}{\sqrt{\nu_1}}
		\exp\bigl(\mathcal A(\mathsf P_{\infty_+})
		-\mathcal A(\mathsf P_{\infty_-})\bigr)
		\frac{\theta^2(\mathcal A(\mathsf P_{\infty_-})
			-\mathcal K\mid\mathcal B)}
		{\theta^2(\mathcal A(\mathsf P_{\infty_+})
			-\mathcal K\mid\mathcal B)}
		\frac{\theta^2(\mathcal A(\mathsf P_0^-)
			-\mathcal K\mid\mathcal B)}
		{\theta^2(\mathcal A(\mathsf P_0^-)
			+\mathcal A(\hat\mu)-\mathcal K\mid\mathcal B)}\\
		&\quad
		\prod_{\pm}
		\frac{\theta(\mathcal A(\mathsf P_{\infty_\pm})
			+\mathcal A(\hat\mu)-\mathcal K\mid\mathcal B)}
		{\theta(\mathcal A(\mathsf P_{\infty_\pm})
			-\mathcal K\mid\mathcal B)}
		\exp(-\omega\xi+16\mathrm i\gamma t).
	\end{aligned}
\end{equation}

\subsubsection{Conjugate reduction and regularity}
To recover regular DNLS solutions from the two-field construction, we now verify the conjugate reduction and regularity of the theta-function representations for the specified spectral data.

\begin{theorem}[Conjugate reduction]
	\label{Theorem-theta-conjugate-reduction}
	For the Type~A--C spectral data in
	\eqref{Eq-A-branch}--\eqref{Eq-C-lambda}, take
	$\gamma=-\prod_{j=1}^4\lambda^{(j)}$ and choose
	\begin{equation}\label{Eq-theta-reality-initial-data}
		\nu_1=-\Bigl(\sum_{j=1}^4\lambda^{(j)}\Bigr)^2,
		\quad
		\mu(0)=\chi(0)=-\frac{\displaystyle\sum_{1\le i<j<k\le4}
			\lambda^{(i)}\lambda^{(j)}\lambda^{(k)}}
		{\displaystyle\sum_{j=1}^4\lambda^{(j)}}.
	\end{equation}
	Then the expressions
	\eqref{Eq-u-theta-AG} and \eqref{Eq-v-theta-AG} are regular and satisfy
	\begin{equation}\label{Eq-theta-conjugate-reduction}
		v(\xi,t)=u^*(\xi,t),\quad (\xi,t)\in\mathbb R^2.
	\end{equation}
\end{theorem}

\begin{proof}
Using \eqref{Eq-P-polynomial} and \eqref{Eq-theta-reality-initial-data}, we obtain
	\begin{equation}
		\Bigl(-\Lambda^2+\frac{s_1+\nu_1}{2}\Lambda+\gamma\Bigr)^2
		+\nu_1\Lambda(\Lambda-\mu(0))^2
		=-\tilde{\mathscr P}(\Lambda).
	\end{equation}
At $\Lambda=\mu(0)$, this identity places $\hat\mu_0$ in \eqref{Eq-auxiliary-points-AG} on $\mathcal E$. Since $\mu(0),\nu_1,s_1,\gamma$ are real, it also gives $\hat\chi(0)=\hat\mu_0^*$.
At $(\xi,t)=(0,0)$ with $u(0,0)=\sqrt{\nu_1}$, the algebraic ratio \eqref{Eq-component-ratio-AG} has divisor $\hat\mu_0^*+\mathsf P_0^--\hat\mu_0-\mathsf P_{\infty_-}$.
Its asymptotics \eqref{Eq-component-ratio-infinity-AG} give $\lim_{\mathsf P\to\mathsf P_{\infty_-}}r(0,0;\mathsf P)/\Lambda=2/\sqrt{\nu_1}$ and $\lim_{\mathsf P\to\mathsf P_{\infty_+}}r(0,0;\mathsf P)=-\sqrt{\nu_1}/2$.
The theta-function representation \eqref{Eq-quotient-ratio-theta}, normalized by \eqref{Eq-Cr0-theta-AG}, has the same divisor and leading coefficient at $\mathsf P_{\infty_-}$. Their quotient is one, so reconstruction gives $u(0,0)=v(0,0)=\sqrt{\nu_1}$.
Substituting $v(0,0)=\sqrt{\nu_1}$ and \eqref{Eq-Cr0-theta-AG} into \eqref{Eq-v}, gives
	\begin{equation}\label{Eq-theta-reality-cplus}
		c_+=-\frac{\nu_1}{4}
		\frac{\theta^2(\mathcal A(\mathsf P_{\infty_+})-\mathcal K\mid\mathcal B)}
		{\theta^2(\mathcal A(\mathsf P_{\infty_-})-\mathcal K\mid\mathcal B)}
		\exp\bigl(\mathcal A(\mathsf P_{\infty_-})-\mathcal A(\mathsf P_{\infty_+})\bigr).
	\end{equation}
	
	The involution $\mathcal C$ interchanges $\mathsf P_{\infty_+}$ and
	$\mathsf P_{\infty_-}$, as well as $\mathsf P_0^+$ and
	$\mathsf P_0^-$, by \eqref{Eq-quotient-infinity-expansion}
	and \eqref{Eq-auxiliary-points-AG}.
Since $\omega_1\in\mathbb R$ by \eqref{Eq-period-conjugation-AG}, the Abel map \eqref{Eq-Abel-map-1} gives,
	\begin{equation}\label{Eq-theta-reality-Abel-conjugation}
		\mathcal A(\mathsf P^*)=-\mathcal A^*(\mathsf P)
		+\mathcal A(\hat\mu_0^*).
	\end{equation}
Since $\hat\mu_0^*=\hat\chi(0)$, combining \eqref{Eq-theta-reality-Abel-conjugation} with \eqref{Eq-theta-reality-fixed-Abel} at $\xi=0$ gives, in $\operatorname{Jac}(\mathcal E)$,
	\begin{equation}\label{Eq-theta-reality-Abel-fixed}
		\mathcal A^*(\mathsf P_{\infty_\pm})
		=\mathcal A(\mathsf P_{\infty_\pm}),\quad
		\mathcal A^*(\mathsf P_0^-)=\mathcal A(\mathsf P_0^-).
	\end{equation}
	Equation \eqref{Eq-Abel-linearization} gives
	$-\mathcal A^*(\hat\mu(\xi))=\mathcal A(\hat\mu(\xi))$. Therefore,
	equations~\eqref{Eq-conjugate-divisor-shift-AG} and
	\eqref{Eq-theta-reality-Abel-conjugation}, together with the
	injectivity of the Abel map, therefore show that
	$\hat\chi(\xi)=\hat\mu(\xi)^*$.
	
On differentials, $\mathcal C^\sharp$ denotes pullback by $\mathcal C$, so $\int_\gamma\mathcal C^\sharp\alpha=\int_{\gamma^*}\alpha$. By \eqref{Eq-second-kind-principal-parts-AG} and $[\mathfrak a^*]=[\mathfrak a]$, the differential $(\mathcal C^\sharp\mathrm d\Omega_\xi)^*$ has the same principal parts and vanishing $\mathfrak a$-period as $\mathrm d\Omega_\xi$. Uniqueness gives $(\mathcal C^\sharp\mathrm d\Omega_\xi)^*=\mathrm d\Omega_\xi$.
The path $\Gamma$ defining $\omega$ and its conjugate $\Gamma^*$ have opposite endpoints, so $\Gamma+\Gamma^*$ is a closed cycle fixed by conjugation. If its class is $m[\mathfrak a]+n[\mathfrak b]$, \eqref{Eq-homology-conjugation-AG} gives $n=-n$. Thus only the vanishing $\mathfrak a$-period contributes:
	\begin{align}\label{Eq-theta-reality-omega}
		0&=\oint_{\Gamma+\Gamma^*}\mathrm d\Omega_\xi=\int_\Gamma\mathrm d\Omega_\xi
		+\int_{\Gamma^*}\mathrm d\Omega_\xi
		=\omega+\omega^*.
	\end{align}
	Equation~\eqref{Eq-period-conjugation-AG} and the definition of $\mathcal B$ give
	$\mathcal B^*=\mathcal B$ for Type~A and Type~B solutions, and
	$\mathcal B^*=\mathcal B+2\pi\mathrm i$ for Type~C solutions.
	The theta series and the definition of $\mathcal K$ then give,
	in all three cases,
	\begin{equation}\label{Eq-theta-reality-theta-conjugation}
		\theta^*(w-\mathcal K\mid\mathcal B)
		=\theta(w^*-\mathcal K\mid\mathcal B).
	\end{equation}
For real $(\xi,t)$, \eqref{Eq-theta-reality-theta-conjugation} preserves the fixed theta arguments modulo $2\pi\mathrm i$ and sends $\mathcal A(\hat\mu)$ to $-\mathcal A(\hat\mu)$.
Together with $\omega^*=-\omega$ and \eqref{Eq-theta-reality-cplus}, it transforms the expression for $u$ exactly into \eqref{Eq-v-theta-AG}, proving $v=u^*$.

Finally, $\mu(0)>0$ places the fixed points $\mathsf P_{\infty_\pm},\mathsf P_0^-$ away from $\hat\mu_0$, so their constant theta factors do not vanish.
A zero of the variable denominator of $u$ would give $\hat\mu(\xi)=\mathsf P_0^-$ and, by conjugation, $\hat\chi(\xi)=\mathsf P_0^+$.
The divisor shift would then imply $\mathcal A(\mathsf P_0^+)=\mathcal A(\mathsf P_{\infty_-})$, contradicting injectivity of the Abel map.
The denominator of $v$ is its conjugate and is also nonzero. Thus both potentials are regular on $\mathbb R^2$.
\end{proof}

For these spectral data, \eqref{Eq-nu-mu} and
\eqref{Eq-theta-conjugate-reduction} give $\nu=uv=|u|^2$ and $\chi=\mu^*$.
These identities are used throughout the subsequent analysis.

\subsection{The Weierstrass representation of the elliptic function solutions}
	\label{subsec:direct-u-reconstruction}
In this subsection, we express the elliptic function solution and the fundamental
solution matrix of \eqref{Eq-Lax pair} in Weierstrass form using
\begin{equation}\label{Eq-theta-sigma-relation}
	\sigma(w)
	=
	\frac{\omega_1}
	{\pi\mathrm{i}\,\theta'(-\mathcal K\mid\mathcal B)}
	\exp\left(
	\frac{\eta}{2}w^2
	-\frac{\pi\mathrm{i}}{2\omega_1}w
	\right)
	\theta\left(
	\frac{\pi\mathrm{i}}{\omega_1}w-\mathcal K
	\,\middle|\,
	\mathcal B
	\right).
\end{equation}

\subsubsection{Uniformization of the spectral curve}
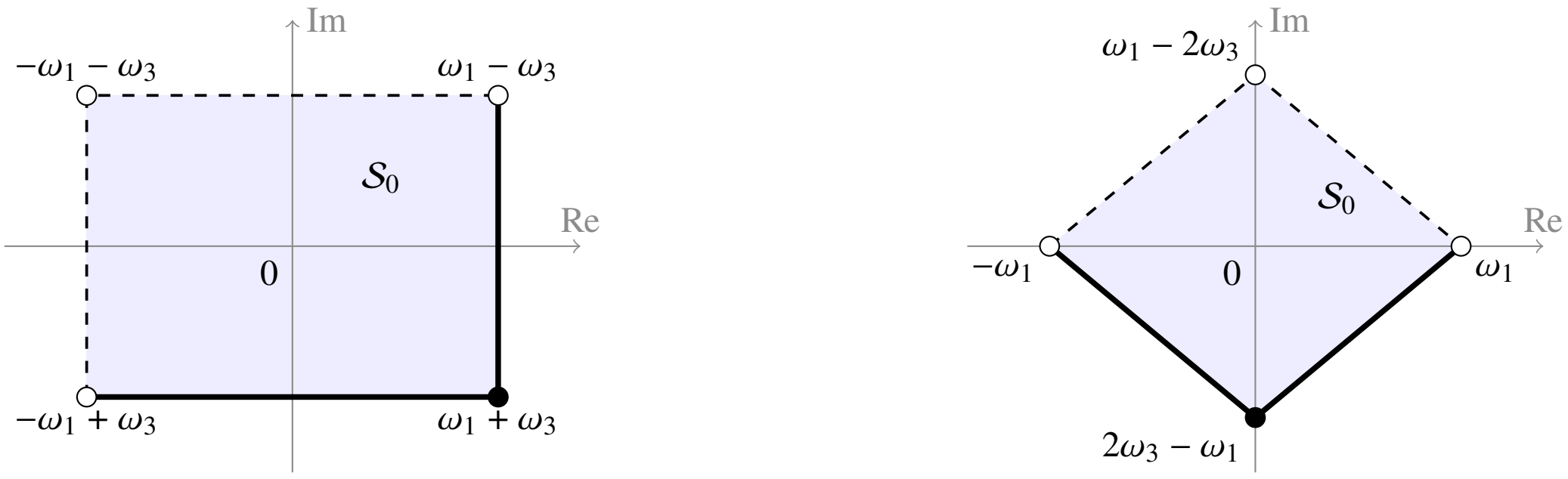
\begin{figure}[!htbp]
	\centering
	\begin{subfigure}[t]{0.48\linewidth}
		\centering
		\begin{tikzpicture}[x=1.2cm,y=1.2cm,font=\small,
			included/.style={line width=1.4pt},excluded/.style={line width=0.7pt,dashed},
			open/.style={circle,draw,fill=white,inner sep=1.7pt},
			closed/.style={circle,draw,fill=black,inner sep=1.7pt}]
			\path[use as bounding box] (-2.45,-1.95) rectangle (2.45,1.95);
			\fill[blue!7] (-1.5,-1.1) rectangle (1.5,1.1);
			\draw[->,black!45,thin] (-2.1,0) -- (2.1,0) node[above] {$\operatorname{Re}$};
			\draw[->,black!45,thin] (0,-1.65) -- (0,1.65) node[right] {$\operatorname{Im}$};
			\draw[excluded] (-1.5,-1.1) -- (-1.5,1.1) -- (1.5,1.1);
			\draw[included] (-1.5,-1.1) -- (1.5,-1.1) -- (1.5,1.1);
			\node[open] at (-1.5,-1.1) {};
			\node[open] at (-1.5,1.1) {};
			\node[open] at (1.5,1.1) {};
			\node[closed] at (1.5,-1.1) {};
			\node[above] at (-1.5,1.1) {$-\omega_1-\omega_3$};
			\node[above] at (1.5,1.1) {$\omega_1-\omega_3$};
			\node[below] at (-1.5,-1.1) {$-\omega_1+\omega_3$};
			\node[below] at (1.5,-1.1) {$\omega_1+\omega_3$};
			\node[below left] at (0,0) {$0$};
			\node at (0.65,0.5) {$\mathcal S_0$};
		\end{tikzpicture}
		\caption{Type~A and Type~B solutions.}
	\end{subfigure}
	\hfill
	\begin{subfigure}[t]{0.48\linewidth}
		\centering
		\begin{tikzpicture}[x=1.2cm,y=1.2cm,font=\small,
			included/.style={line width=1.4pt},excluded/.style={line width=0.7pt,dashed},
			open/.style={circle,draw,fill=white,inner sep=1.7pt},
			closed/.style={circle,draw,fill=black,inner sep=1.7pt}]
			\path[use as bounding box] (-2.45,-1.95) rectangle (2.45,1.95);
			\fill[blue!7] (-1.5,0) -- (0,1.25) -- (1.5,0) -- (0,-1.25) -- cycle;
			\draw[->,black!45,thin] (-2.1,0) -- (2.1,0) node[above] {$\operatorname{Re}$};
			\draw[->,black!45,thin] (0,-1.65) -- (0,1.65) node[right] {$\operatorname{Im}$};
			\draw[excluded] (-1.5,0) -- (0,1.25) -- (1.5,0);
			\draw[included] (-1.5,0) -- (0,-1.25) -- (1.5,0);
			\node[open] at (-1.5,0) {};
			\node[open] at (0,1.25) {};
			\node[open] at (1.5,0) {};
			\node[closed] at (0,-1.25) {};
			\node[below left] at (-1.5,0) {$-\omega_1$};
			\node[below right] at (1.5,0) {$\omega_1$};
			\node[above left] at (0,1.25) {$\omega_1-2\omega_3$};
			\node[below left] at (0,-1.25) {$2\omega_3-\omega_1$};
			\node[below left] at (0,0) {$0$};
			\node at (0.6,0.35) {$\mathcal S_0$};
		\end{tikzpicture}
		\caption{Type~C solutions.}
	\end{subfigure}
	\caption{The domain $\mathcal S_0$.
Solid and dashed edges are included and excluded, respectively.
Filled and open circles mark included and excluded vertices, respectively.}
	\label{Fig-S0-domain}
\end{figure}

The Abel coordinates of the two points at infinity determine the poles of the Weierstrass parameterization. Introduce $\kappa$ and $\rho$ by
\begin{equation}\label{Eq-distinguished-Abel-coordinates-AG}
	\mathcal A(\mathsf P_{\infty_+})=-\frac{\pi\mathrm{i}}{\omega_1}\kappa,
	\quad
	\mathcal A(\mathsf P_{\infty_-})=-\frac{\pi\mathrm{i}}{\omega_1}\rho.
\end{equation}
We choose both $\kappa$ and $\rho$ in the fundamental domain
\begin{equation}
	\mathcal S_0
	:=
	\begin{dcases}
		\left\{
		\ell_1\omega_1+\ell_3\omega_3
		\;\middle|\;
		-1<\ell_1\leq 1,\quad
		-1<\ell_3\leq 1
		\right\},
		& \text{for Type A and Type B solutions},\\[4mm]
		\left\{
		\ell_1\omega_3+\ell_3(\omega_1-\omega_3)
		\;\middle|\;
		-1<\ell_1\leq1,\quad
		-1\leq \ell_3<1
		\right\},
		& \text{for Type C solutions}.
	\end{dcases}
\end{equation}
The domain $\mathcal S_0$ is illustrated in Figure~\ref{Fig-S0-domain},
with its included and excluded boundaries indicated explicitly.

Introduce the uniformizing parameters $z,\hat z\in\mathbb C$ through
\begin{equation}\label{Eq-z-hatz-Abel-coordinates}
	\mathcal A(\mathsf P)
	=
	\frac{\pi\mathrm{i}}{\omega_1}z,
	\quad
	\mathcal A(\iota(\mathsf P))
	=
	\frac{\pi\mathrm{i}}{\omega_1}\hat z.
\end{equation}
For a fixed finite point $\mathsf R\in\mathcal E$,
Abel's theorem applied to the meromorphic function
$\mathsf P\mapsto\Lambda(\mathsf P)-\Lambda(\mathsf R)$ gives
$\mathcal A(\mathsf R)+\mathcal A(\iota(\mathsf R))
=\mathcal A(\mathsf P_{\infty_+})+\mathcal A(\mathsf P_{\infty_-})$.
Together with \eqref{Eq-distinguished-Abel-coordinates-AG} and
\eqref{Eq-z-hatz-Abel-coordinates}, this allows us to choose
$
\hat z
=
-\kappa-\rho-z
.
$
Taking $\mathsf R=\mathsf P^*$ in this Abel identity and using
\eqref{Eq-theta-reality-Abel-conjugation} gives
$\mathcal A(\iota(\mathsf P^*))=\mathcal A^*(\mathsf P)$. It is also direct to verify that 
the representatives $\kappa,\rho\in\mathcal S_0$ can be chosen such that
\begin{equation}\label{Eq-kappa-rho-reality}
 \kappa^*=-\kappa,\quad
 \rho^*=\begin{cases}
 -\rho, & \text{for Type~A and Type~C solutions},\\
 2\omega_1-\rho, & \text{for Type~B solutions}.
 \end{cases}
\end{equation}
Equations~\eqref{Eq-Abel-lambda},
\eqref{Eq-theta-reality-fixed-Abel}, and \eqref{Eq-distinguished-Abel-coordinates-AG}
give
\begin{equation}\label{Eq-P0plus-Abel-coordinate}
	\mathcal A(\mathsf P_0^+)
	=
	-\frac{\pi\mathrm{i}}{\omega_1}\rho
	-2\frac{\pi\mathrm{i}}{\omega_1}\kappa.
\end{equation}
The divisor of $\Lambda$ and \eqref{Eq-Abel-lambda} gives
\begin{equation}\label{Eq-Lambda-theta-representation}  
	\mathrm{Proj}_\Lambda(\mathsf P)  
	=  
	C_\Lambda  
	\frac{  
		\theta(  
		\mathcal A(\mathsf P)-\mathcal A(\mathsf P_0^+)-\mathcal K  
		\mid\mathcal B)  
		\theta(  
		\mathcal A(\mathsf P)-\mathcal A(\mathsf P_0^-)-\mathcal K  
		\mid\mathcal B)  
	}{  
		\theta(  
		\mathcal A(\mathsf P)-\mathcal A(\mathsf P_{\infty_+})-\mathcal K  
		\mid\mathcal B)  
		\theta(  
		\mathcal A(\mathsf P)-\mathcal A(\mathsf P_{\infty_-})-\mathcal K  
		\mid\mathcal B)  
	},  
\end{equation}  
where $C_\Lambda$ is independent of $\mathsf P$. In the Abel coordinates
$z,\kappa,\rho$, the theta--sigma identity \eqref{Eq-theta-sigma-relation}
converts this quotient into a quotient of sigma functions.
The normalized Abel integral gives $\mathrm d\Lambda/\mathrm dz=4Y$. Together with $Y\sim\pm\mathrm i\Lambda^2$ at $\mathsf P_{\infty_\pm}$ and $\Lambda(\kappa)=0$, this fixes the normalization and gives
\begin{equation}\label{Eq-parameterization-lambda-y}  
	(\Lambda(z),Y(z))  
	=  
	\frac{\mathrm{i}}{16}  
	\bigl(  
	4\bigl(  
	\zeta(z+\kappa)-\zeta(z+\rho)  
	+\zeta(\kappa+\rho)-\zeta(2\kappa)  
	\bigr),  
	\wp(z+\rho)-\wp(z+\kappa)  
	\bigr). 
\end{equation}

For Types~A and~B, choose the representative $z(\Lambda^{(4)})$ of the branch point $(\Lambda^{(4)},0)$ with real part $-\operatorname{Re}(\kappa+\rho)/2$ and
$\operatorname{Im}(\omega_3)\leq\operatorname{Im}(z(\Lambda^{(4)})+\kappa)<-\operatorname{Im}(\omega_3)$.
We restrict $z$ to
\begin{equation}\label{Eq-S}
	\mathcal S
	:=
	\begin{dcases}
		\left\{
		z(\Lambda^{(4)})+\ell_1\omega_1+2\ell_3\omega_3
		\;\middle|\;
		0\leq \ell_1\leq1,\quad
		-\dfrac12\leq \ell_3<\dfrac12
		\right\},
		& \text{Types A and B},\\[4mm]
		\left\{
		-\tfrac12(\kappa+\rho)+\ell_1\omega_1+\ell_3(\omega_1-2\omega_3)
		\;\middle|\;
		\begin{gathered}
		-\dfrac12\leq \ell_1\leq\dfrac12,\quad 0\leq \ell_3\leq1,\\
		(\ell_1,\ell_3)\neq(\pm\tfrac12,1)
		\end{gathered}
		\right\},
		& \text{Type C}.
	\end{dcases}
\end{equation}
Since $\operatorname{Im}(\omega_3)<0$, the lower horizontal edge is
omitted for Type~A and Type~B solutions. For Type~C solutions, only the two upper vertices
are omitted. 

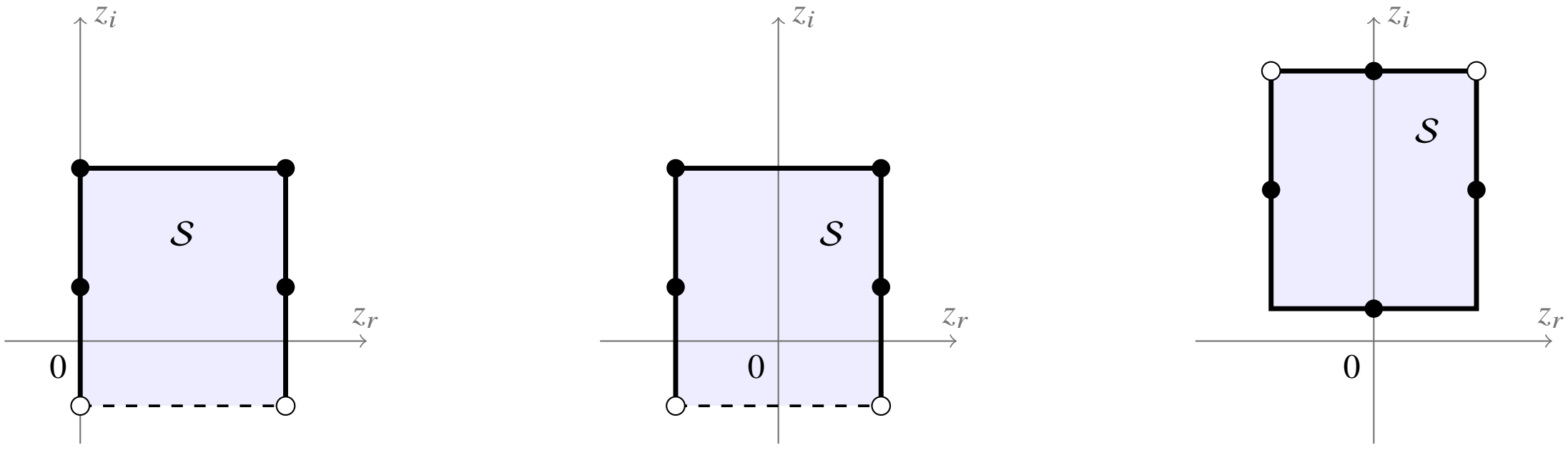
\begin{figure}[!htbp]
	\centering
	\begin{subfigure}[t]{0.32\linewidth}
		\centering
		\begin{tikzpicture}[x=1cm,y=1cm,font=\small,
			point/.style={circle,fill=black,inner sep=1.7pt},
			open/.style={circle,draw,fill=white,inner sep=1.7pt}]
			\path[use as bounding box] (-1.05,-1.05) rectangle (2.95,3.25);
			\fill[blue!7] (0,-0.6) rectangle (1.9,1.6);
			\draw[->,black!55,thin] (-0.7,0) -- (2.65,0) node[above] {$z_r$};
			\draw[->,black!55,thin] (0,-0.95) -- (0,3) node[right] {$z_i$};
			\draw[line width=1.3pt] (0,-0.6) -- (0,1.6) -- (1.9,1.6) -- (1.9,-0.6);
			\draw[dashed,line width=0.7pt] (0,-0.6) -- (1.9,-0.6);
			\node[open] at (0,-0.6) {};
			\node[open] at (1.9,-0.6) {};
			\node[point] at (0,1.6) {};
			\node[point] at (1.9,1.6) {};
			\node[point] at (1.9,0.5) {};
			\node[point] at (0,0.5) {};
			\node[below left] at (0,0) {$0$};
			\node at (0.95,1) {$\mathcal S$};
		\end{tikzpicture}
		\caption{Type~A.}
	\end{subfigure}
	\hfill
	\begin{subfigure}[t]{0.32\linewidth}
		\centering
		\begin{tikzpicture}[x=1cm,y=1cm,font=\small,
			point/.style={circle,fill=black,inner sep=1.7pt},
			open/.style={circle,draw,fill=white,inner sep=1.7pt}]
			\path[use as bounding box] (-2,-1.05) rectangle (2,3.25);
			\fill[blue!7] (-0.95,-0.6) rectangle (0.95,1.6);
			\draw[->,black!55,thin] (-1.65,0) -- (1.65,0) node[above] {$z_r$};
			\draw[->,black!55,thin] (0,-0.95) -- (0,3) node[right] {$z_i$};
			\draw[line width=1.3pt] (-0.95,-0.6) -- (-0.95,1.6) -- (0.95,1.6) -- (0.95,-0.6);
			\draw[dashed,line width=0.7pt] (-0.95,-0.6) -- (0.95,-0.6);
			\node[open] at (-0.95,-0.6) {};
			\node[open] at (0.95,-0.6) {};
			\node[point] at (-0.95,1.6) {};
			\node[point] at (0.95,1.6) {};
			\node[point] at (0.95,0.5) {};
			\node[point] at (-0.95,0.5) {};
			\node[below left] at (0,0) {$0$};
			\node at (0.5,1) {$\mathcal S$};
		\end{tikzpicture}
		\caption{Type~B solutions.}
	\end{subfigure}
	\hfill
	\begin{subfigure}[t]{0.32\linewidth}
		\centering
		\begin{tikzpicture}[x=1cm,y=1cm,font=\small,
			point/.style={circle,fill=black,inner sep=1.7pt},
			open/.style={circle,draw,fill=white,inner sep=1.7pt}]
			\path[use as bounding box] (-2,-1.05) rectangle (2,3.25);
			\fill[blue!7] (-0.95,0.3) rectangle (0.95,2.5);
			\draw[->,black!55,thin] (-1.65,0) -- (1.65,0) node[above] {$z_r$};
			\draw[->,black!55,thin] (0,-0.95) -- (0,3) node[right] {$z_i$};
			\draw[line width=1.3pt] (-0.95,0.3) rectangle (0.95,2.5);
			\node[open] at (-0.95,2.5) {};
			\node[open] at (0.95,2.5) {};
			\node[point] at (-0.95,1.4) {};
			\node[point] at (0.95,1.4) {};
			\node[point] at (0,2.5) {};
			\node[point] at (0,0.3) {};
			\node[below left] at (0,0) {$0$};
			\node at (0.5,1.95) {$\mathcal S$};
		\end{tikzpicture}
		\caption{Type~C solutions.}
	\end{subfigure}
	\caption{The domain $\mathcal S$ for solutions of Types~A--C.
Solid and dashed edges are included and excluded, respectively,
with open circles marking excluded vertices.
Filled dots mark the branch-point representatives $z(\Lambda^{(i)})$.}
	\label{Fig-S-domain}
\end{figure}

\begin{figure}[!htbp]
\centering
\begin{subfigure}[t]{.32\textwidth}
\centering
\includegraphics[height=.83\linewidth,trim={3mm 1mm 123mm 10mm},clip]{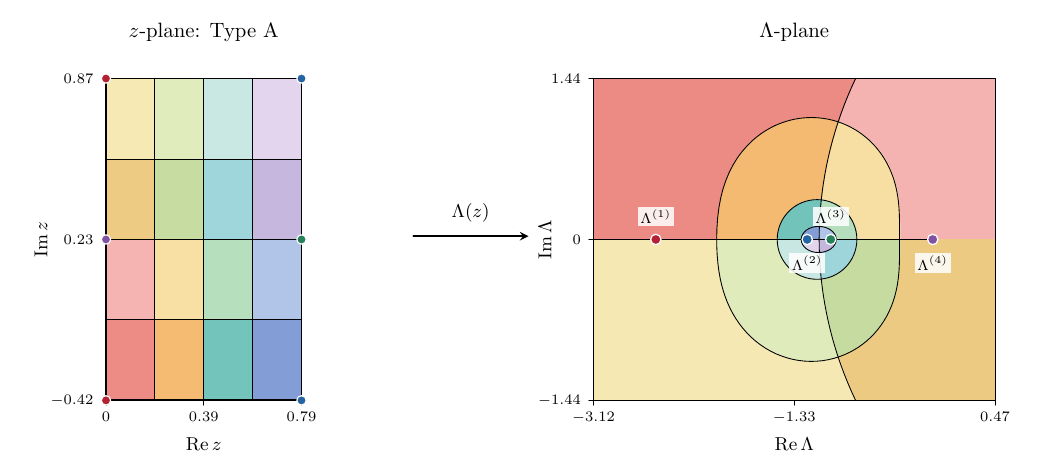}
\caption{Type~A: $z$-plane.}
\end{subfigure}%
\hfill
\begin{subfigure}[t]{.32\textwidth}
\centering
\includegraphics[height=.83\linewidth,trim={3mm 1mm 123mm 10mm},clip]{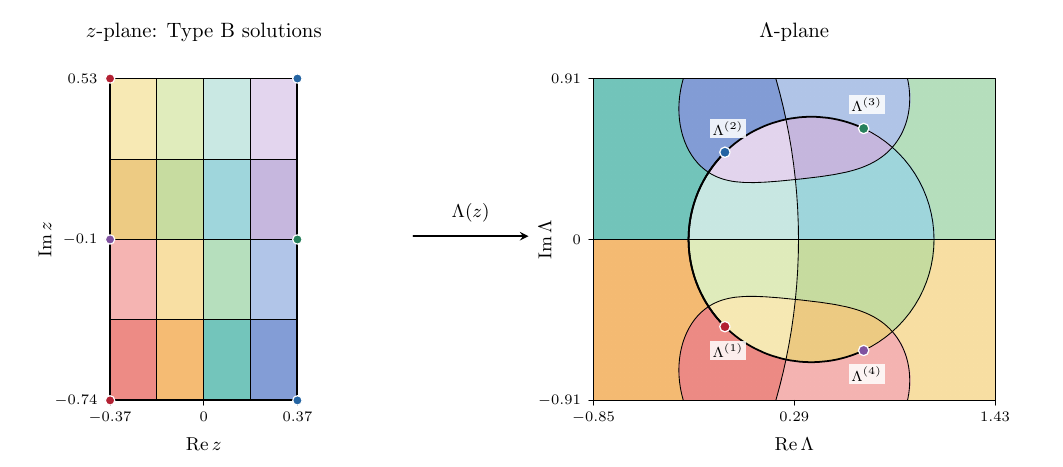}
\caption{Type~B: $z$-plane.}
\end{subfigure}%
\hfill
\begin{subfigure}[t]{.32\textwidth}
\centering
\includegraphics[height=.83\linewidth,trim={3mm 1mm 123mm 10mm},clip]{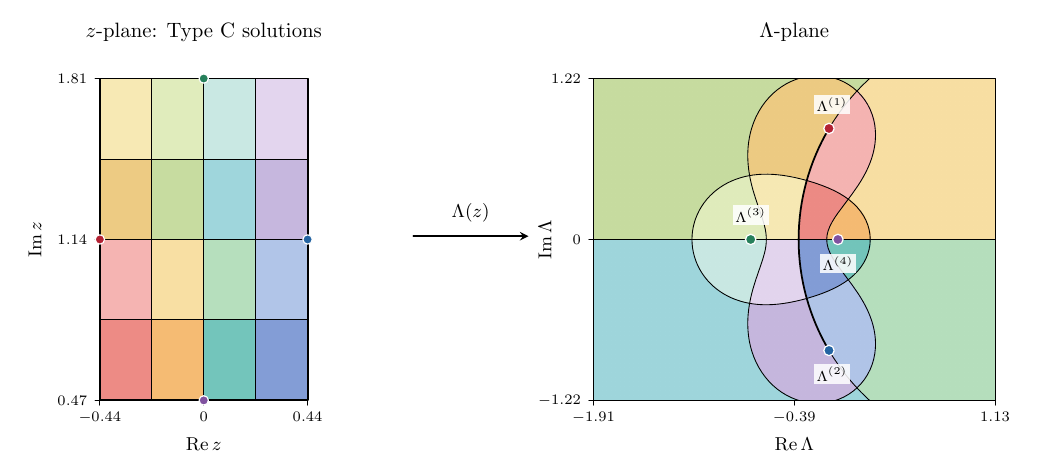}
\caption{Type~C: $z$-plane.}
\end{subfigure}

\medskip

\begin{subfigure}[t]{.32\textwidth}
\centering
\includegraphics[height=.83\linewidth,trim={90mm 1mm 9mm 10mm},clip]{conformal_mapping_type_A.pdf}
\caption{Type~A: $\Lambda$-plane.}
\end{subfigure}%
\hfill
\begin{subfigure}[t]{.32\textwidth}
\centering
\includegraphics[height=.83\linewidth,trim={90mm 1mm 9mm 10mm},clip]{conformal_mapping_type_B.pdf}
\caption{Type~B: $\Lambda$-plane.}
\end{subfigure}%
\hfill
\begin{subfigure}[t]{.32\textwidth}
\centering
\includegraphics[height=.83\linewidth,trim={90mm 1mm 9mm 10mm},clip]{conformal_mapping_type_C.pdf}
\caption{Type~C: $\Lambda$-plane.}
\end{subfigure}
\caption{The maps $z\mapsto\Lambda(z)$ for Types~A--C (left to right),
with the $z$-plane above and the corresponding $\Lambda$-plane below.
The parameters $(a,b,c,d)$ are $(1.6,1.1,1,0.3)$,
$(0.45,0.55,0.9,0.35)$, and $(0.6,0.7,0.85,0.25)$, respectively.
Colors identify corresponding regions and marked points within each column.}
\label{Fig-conformal-maps}
\end{figure}

\subsubsection{The elliptic function solution and Lax eigenfunctions}
Combining the theta-function representations \eqref{Eq-BA-theta-AG} and \eqref{Eq-u-theta-AG} with \eqref{Eq-theta-sigma-relation}
gives the following Weierstrass formulas.
\begin{theorem}\label{Theorem-fundamental-solution-matrix}
The elliptic function solution has the Weierstrass representation
\begin{equation}\label{Eq-elliptic}
	\begin{aligned}
		&u(\xi,t)
		=U(\xi)e^{\omega\xi-16\mathrm{i}\gamma t},\\
		&U(\xi)
		:=
		\frac{\sqrt{\nu_1}\sigma(\kappa)
		\sigma(\xi+\rho)\sigma(\xi+\kappa)}
		{\sigma(\rho)\sigma^2(\xi-\kappa)}
		\exp(-\eta(\rho+3\kappa)\xi),
	\end{aligned}
\end{equation}
where
\begin{equation}\label{Eq-F} 
	\begin{split}
		\omega=\eta(\rho+3\kappa)
		-(\zeta(\rho+\kappa)+\zeta(2\kappa)).
	\end{split}
\end{equation}
The fundamental solution matrix
of the Lax pair \eqref{Eq-Lax pair} is given by
	\begin{equation}\label{Eq-solution to the Lax pair-1}
		\begin{split}
			\mathbf{\Phi}(\xi,t;\lambda(z))
			=
			-\frac{\sigma(\kappa)}{\sigma(z)\mathsf D(z)}
			\begin{pmatrix}
				\mathsf K(\xi;z)\mathsf D(z)\mathsf E(\xi,t;z)
				& \mathsf K(\xi;\hat{z})\mathsf D(\hat{z})\mathsf E(\xi,t;\hat{z}) \\
				\mathrm{i}\mathsf K(-\xi;\hat{z})\mathsf D(\hat{z})
				\mathsf E(\xi,t;z)e^{\mathsf G(\xi,t)}
				& \mathrm{i}\mathsf K(-\xi;z)\mathsf D(z)
				\mathsf E(\xi,t;\hat{z})e^{\mathsf G(\xi,t)}
			\end{pmatrix},
		\end{split}
	\end{equation}
	where
	\begin{equation}\label{Eq-solution to the Lax pair-2}
		\begin{alignedat}{2}
			&\mathsf K(\xi;z)
			=\frac{\sigma(z-\xi)}{\sigma(\xi-\kappa)},\\
			&	\mathsf D(z)=\sqrt{\sigma(\rho+z)\sigma(z+2\kappa+\rho)},\\
			&\mathsf G(\xi,t)
			=(\zeta(\kappa+\rho)+\zeta(2\kappa))\xi
			+16\mathrm{i}\gamma t,\\
			&\mathsf E(\xi,t;z)
			=\exp\Big(
			\frac{1}{2}
			(\zeta(\kappa+z)+\zeta(\rho+z)
			-\zeta(\rho+\kappa)-\zeta(2\kappa))\xi
			-8(\mathrm{i}\gamma+Y(z))t
			\Big).
		\end{alignedat}
	\end{equation}
\end{theorem}

\subsubsection{The squared modulus and spectral identities}
We next relate the squared modulus to the spectral data and derive the identities used in the stability estimates.
Comparing the coefficients of $\mathscr P=\det\mathbf M$ in
\eqref{Eq-P-polynomial} with those obtained from the matrix
\eqref{Eq-quotient-stationary-matrix-entries-AG} gives
\begin{equation}\label{Eq-mu-vieta}
	\mu+\mu^*
	=
	\frac{1}{\nu}
	\left(
	\frac{(s_1+\nu)^2}{4}
	-2\gamma-s_2
	\right),
	\quad
	|\mu|^2
	=
	-\frac{(s_1+\nu)\gamma+s_3}{\nu}.
\end{equation}
Using $\chi=\mu^*$ and eliminating $\mu$ from
\eqref{Eq-mu-Im} and \eqref{Eq-mu-vieta} yields
		\begin{equation}\label{Eq-nu-x}
		-\nu_\xi^2=\mathscr R(\nu):=	\nu^4+4s_1\nu^3
		+(6s_1^2-8s_2+48\gamma)\nu^2+(4s_1^3-16s_1s_2+64s_3+32s_1\gamma)\nu
		+(s_1^2-4s_2-8\gamma)^2.
	\end{equation}
Since $\nu_\xi(0)=0$ and $\nu(0)=\nu_1$, \eqref{Eq-nu-x} shows that $\nu_1$ is a zero of $\mathscr R$. Denote the other three zeros by $\nu_2,\nu_3,\nu_4$.
	At a nonzero zero $\nu_i$ of $\mathscr R$, the quadratic
	whose coefficients are given by \eqref{Eq-mu-vieta} has a double
	zero. Denote it by $\mu_{\nu_i}$ and define
	\begin{equation*}
		\mathscr P_i(\lambda)
		:=
		\lambda^4+\mathrm{i}\sqrt{\nu_i}\lambda^3
		-\frac{s_1+\nu_i}{2}\lambda^2
		-\mathrm{i}\mu_{\nu_i}\sqrt{\nu_i}\lambda-\gamma.
	\end{equation*}
The determinant of \eqref{Eq-quotient-stationary-matrix-entries-AG} then factors as $\mathscr P(\lambda)=-\mathscr P_i(\lambda)\mathscr P_i(-\lambda)$ for $\nu_i\neq0$.
With $\gamma$ fixed as in Theorem~\ref{Theorem-theta-conjugate-reduction},
comparing the constant and cubic coefficients of $\mathscr P_i$ gives
	\begin{equation}\label{Eq-connection-P-R-}
		\begin{aligned}
			\nu_1 &= -(\lambda^{(1)} + \lambda^{(2)} + \lambda^{(3)} + \lambda^{(4)})^2,
			&\nu_2 &= -(\lambda^{(1)} + \lambda^{(2)} - \lambda^{(3)} - \lambda^{(4)})^2,\\
			\nu_3 &= -(\lambda^{(1)} - \lambda^{(2)} + \lambda^{(3)} - \lambda^{(4)})^2,
			&\nu_4 &= -(\lambda^{(1)} - \lambda^{(2)} - \lambda^{(3)} + \lambda^{(4)})^2.
		\end{aligned}
	\end{equation}

	Substituting the branch values for each type into \eqref{Eq-connection-P-R-}
	gives the following classification of the zeros:
	\begin{itemize}
		\item[-]\textbf{Type A}: With the ordering in \eqref{Eq-A-branch},
		the four zeros of $\mathscr R(\nu)$ are real and satisfy
		$
		\nu_1>\nu_2>\nu_3>\nu_4\geq 0.
		$
		\item[-]\textbf{Type B }:
		The branch values in \eqref{Eq-B-lambda} give
		$
		\nu_1 > \nu_2 \geq 0 \geq \nu_3 > \nu_4.
		$
		\item[-]\textbf{Type C }: The branch values in \eqref{Eq-C-lambda} give
		$
		\nu_1>\nu_2\geq 0, \nu_3=\nu_4^*.
		$
	\end{itemize}

The following relation expresses $e_i=\wp(\omega_i)$ in terms of the zeros of
$\mathscr R$, linking the Weierstrass quantities used in the stability
estimates to the spectral data.
\begin{prop}\label{Prop-direct-Abel-inversion}
The values $e_1,e_2,e_3$ satisfy
\begin{equation}\label{Eq-ei}
 e_i=-\frac{\mathscr R''(\nu_1)}{24}
 +\frac{\mathscr R'(\nu_1)}{4(\nu_1-\nu_{i+1})},\quad i=1,2,3.
\end{equation}
\end{prop}
\begin{proof}
To evaluate $\nu=uv$, multiply the theta-function representations of $u$ and $v$.
The theta--sigma identity \eqref{Eq-theta-sigma-relation} and the sigma
addition formula \eqref{Eq-wp-sigma-diff} then give, with $z$ in place of $\xi$,
\begin{equation}\label{Eq-nu-representation}
 \nu(z)=\nu_1\frac{\wp(z)-\wp(\rho)}{\wp(z)-\wp(\kappa)}.
\end{equation}
Using $\wp(z)=z^{-2}+\mathcal O(z^2)$, comparison of the
coefficients of $z^2$ and $z^4$ in \eqref{Eq-nu-x} gives
\begin{equation*}
 \nu_1\bigl(\wp(\kappa)-\wp(\rho)\bigr)=-\frac{\mathscr R'(\nu_1)}4,
 \quad \wp(\kappa)=-\frac{\mathscr R''(\nu_1)}{24}.
\end{equation*}
The fractional linear transformation $\wp(z)\mapsto\nu(z)$ in
\eqref{Eq-nu-representation} sends
$\infty,e_1,e_2,e_3$ to the four zeros of $\mathscr R$, with
$\infty$ sent to $\nu_1$. 
For Type~A and Type~B solutions, $\mathscr R'(\nu_1)>0$ and the ordering of the
real zeros give $\nu(\omega_i)=\nu_{i+1}$.
For Type~C solutions, $\nu(\omega_1)=\nu_2$, and $\mathscr R'(\nu_1)>0$
implies that $\operatorname{Im}\nu(z)$ and $\operatorname{Im}\wp(z)$ have
the same sign. Since
$\operatorname{Im}(e_2)<0<\operatorname{Im}(e_3)$ and
$\operatorname{Im}(\nu_3)<0<\operatorname{Im}(\nu_4)$, we obtain
$\nu(\omega_2)=\nu_3$ and $\nu(\omega_3)=\nu_4$. Solving \eqref{Eq-nu-representation} for $\wp(z)$
at $z=\omega_i$ proves \eqref{Eq-ei}.
\end{proof}

The following identities relate the Weierstrass quantities to the
spectral coefficients and will be used in the stability analysis.

		\begin{prop}\label{Prop-wp-zeta-values}
			The following identities hold:
			\begin{equation}\label{Eq-wp-zeta-values}
				\begin{alignedat}{2}
					\zeta(2\kappa)-\zeta(\kappa+\rho)-\zeta(\kappa-\rho)
					=\mathrm{i}s_1,\quad \wp
					=-s_1^2+\frac{8}{3}s_2,\quad \wp'
					=-2\mathrm{i}(s_1^3-4s_1s_2+8s_3).
				\end{alignedat}
			\end{equation}
		\end{prop}
		\begin{proof}
		Set \(\delta=z+\rho\). As \(\delta\to0\),
\(\mathsf P\to\mathsf P_{\infty_-}\), and
\eqref{Eq-parameterization-lambda-y} gives
\begin{equation}
				\begin{aligned}
					\Lambda(z)
					={}&
					-\frac{\mathrm{i}}{4\delta}
					+\frac{\mathrm{i}}{4}
					\bigl(
					\zeta(\kappa-\rho)
					+\zeta(\kappa+\rho)
					-\zeta(2\kappa)
					\bigr)
					-\frac{\mathrm{i}}{4}\wp\delta
					-\frac{\mathrm{i}}{8}\wp'\delta^2
					+\mathcal O(\delta^3),\\
					Y(z)
					={}&
					\frac{\mathrm{i}}{16\delta^2}
					-\frac{\mathrm{i}}{16}\wp
					-\frac{\mathrm{i}}{16}\wp'\delta
					+\mathcal O(\delta^2).
				\end{aligned}
			\end{equation}
			Substituting the expansion of \(\Lambda\) into
\eqref{Eq-quotient-infinity-expansion} with the lower sign and
comparing the coefficients of \(\delta^{-1},\delta^0,\delta^1\)
in \(Y\) proves \eqref{Eq-wp-zeta-values}.
\end{proof}

In Figure~\ref{Fig-S-domain} we take the two upper corners and the midpoints of the vertical boundaries for Types~A and~B, and the four side midpoints for Type~C.
By \eqref{Eq-parameterization-lambda-y}, the zeros of $Y$ satisfy
$2z+\kappa+\rho\in2\omega_1\mathbb Z+2\omega_3\mathbb Z$.
The four points above are their representatives in $\mathcal S$.
The maps $z\mapsto\Lambda(z)$ for the three solution types are illustrated in
Figure~\ref{Fig-conformal-maps}.
Within each column, colors identify corresponding regions in the $z$- and
$\Lambda$-planes, and the marked points indicate branch values and their representatives.

\section[Completeness of squared eigenfunctions and the stability spectrum]{Completeness of squared eigenfunctions and the stability spectrum}\label{Section-linearized}

We solve the linearized eigenvalue problem using squared eigenfunctions
and determine the Floquet multipliers. These multipliers identify the full
stability spectrum and the $P$-subharmonic spectra.
Subsection~\ref{subsec:linearized-setting} writes the linearized equation
as a periodic first-order system and proves that the squared eigenfunctions
form a basis at regular eigenvalues. Subsection~\ref{subsec:exceptional-monodromy}
computes the multipliers, extends their characterization to exceptional
eigenvalues, and proves Theorem~\ref{Thm-exact-Floquet}.

We call a spectral value $\Omega$ an exceptional eigenvalue if $\Omega=0$ or if
$\Omega^2-256\tilde{\mathscr P}(\Lambda)$ has a zero at $\Lambda=0$ or a repeated
zero. All other spectral values are called regular eigenvalues. In the linearized eigenvalue
problem and its first-order system, we write $u=u(\xi,0)$ and
$\nu=|u(\xi,0)|^2$ unless stated otherwise.

\subsection{The linearized DNLS equation and its solution space}\label{subsec:linearized-setting}

We linearize the DNLS equation \eqref{Eq-DNLS} in the moving frame \eqref{Eq-coordinate-transformation}, where it becomes
	\begin{equation}\label{Eq-linearized DNLS equation}
		\mathrm{i}u_t
		+2\mathrm{i}s_1u_\xi
		+u_{\xi\xi}
		+2\mathrm{i}(|u|^2u)_\xi
		=0.
	\end{equation}
	We consider a perturbed solution
	\begin{equation}\label{Eq-perturbation}
		u_\epsilon(\xi,t)
		=
		u(\xi,t)+\epsilon p(\xi,t)+\mathcal O(\epsilon^2),
	\end{equation}
	where $\epsilon$ is a small real parameter and $p$ is a complex-valued
	perturbation. Substituting the perturbation expansion into \eqref{Eq-linearized DNLS equation} and collecting terms of order $\epsilon$ gives
	\begin{align}\label{Eq-linearized-DNLS}
		\mathrm{i}p_t+2\mathrm{i}s_1p_\xi+p_{\xi\xi}
		+2\mathrm{i}(u^2p^*+2|u|^2p)_\xi=0.
	\end{align}

Let $\boldsymbol\phi(\xi,t;z)=(\phi_1,\phi_2)^{\mathsf T}$ denote the first
column of $\mathbf\Phi(\xi,t;\lambda(z))$ in
Theorem~\ref{Theorem-fundamental-solution-matrix}.
The column $\boldsymbol\phi$ satisfies the spatial Lax equation \eqref{Eq-Lax pair}
and, by the Baker--Akhiezer construction, the $\mathrm iY(z)$-eigenvector
relation for $\mathbf M$:
\begin{equation}\label{Eq-relation-1} 
	\boldsymbol\phi_\xi 
	= 
	\mathbf U\boldsymbol\phi, 
	\quad 
	\mathbf M\boldsymbol\phi 
	= 
	\mathrm{i}Y(z)\boldsymbol\phi.
\end{equation} 
To form the squared eigenfunctions that solves the linearized DNLS equation, define
\begin{equation*} 
	\bm\sigma_2 
	:= 
	\begin{pmatrix} 
		0 & -\mathrm i\\ 
		\mathrm i & 0 
	\end{pmatrix},
	\quad 	
	\mathbf N 
	:= 
	\boldsymbol\phi\boldsymbol\phi^{\mathsf T} 
	(\mathrm i\bm\sigma_2) 
	= 
	\begin{pmatrix} 
		-\phi_1\phi_2 & \phi_1^2\\ 
		-\phi_2^2 & \phi_1\phi_2 
	\end{pmatrix}. 
\end{equation*} 
Since every traceless $2\times2$ matrix $\mathbf A$ satisfies 
$\mathbf A^{\mathsf T}\bm\sigma_2+\bm\sigma_2\mathbf A=0$, 
equation \eqref{Eq-relation-1} 
implies
\begin{equation}\label{Eq-N-ODE} 
	\mathbf N_\xi=[\mathbf U,\mathbf N], 
	\quad 
	[\mathbf M,\mathbf N]=2\mathrm{i}Y(z)\mathbf N. 
\end{equation} 
Set 
$
\Omega(z):=-16Y(z),
$
and define
\begin{equation}\label{Eq-squared-eigenfunction-p}
	\mathbf p(\xi;z)
	:=
	\begin{pmatrix}
		p_1(\xi;z)\\
		p_2(\xi;z)
	\end{pmatrix}
	=
	\begin{pmatrix}
		e^{(16\mathrm{i}\gamma-\Omega(z))t}
	\mathbf N_{12,\xi}\\[2pt]
		e^{(-16\mathrm{i}\gamma-\Omega(z))t}
		\mathbf N_{21,\xi}
	\end{pmatrix}.
\end{equation}
Eliminating the derivatives of $\mathbf N$ by \eqref{Eq-N-ODE} and using the stationary matrix \eqref{Eq-quotient-stationary-matrix-entries-AG} give
\begin{equation}\label{Eq-linearized-system}  
	\mathscr A\mathbf p  
	=  
	8\mathrm{i}\,\partial_\xi  
	\begin{pmatrix}  
		e^{(16\mathrm{i}\gamma-\Omega(z))t}
		[\mathbf M,\mathbf N]_{12}\\[2pt]  
		e^{(-16\mathrm{i}\gamma-\Omega(z))t}
		[\mathbf M,\mathbf N]_{21}  
	\end{pmatrix}  
	= 
	\Omega(z)\mathbf p,  
\end{equation}
where  
\begin{equation*} 
	\mathscr A
	:=
	\mathcal J\mathcal L 
	+16\mathrm{i}\gamma\bm{\sigma}_3,
	\quad
	\mathcal J 
	= 
	\begin{pmatrix} 
		0 & \partial_\xi\\ 
		\partial_\xi & 0 
	\end{pmatrix}, 
	\quad 
	\mathcal L 
	= 
	\begin{pmatrix} 
		-2(u^*)^2 
		& 
		-\mathrm{i}\partial_\xi-2s_1-4\nu 
		\\ 
		\mathrm{i}\partial_\xi-2s_1-4\nu 
		& 
		-2u^2 
	\end{pmatrix}. 
\end{equation*} 
To apply Floquet theory, set
$\hat{\mathbf p}(\xi;z):=(p_1,p_{1,\xi},p_2,p_{2,\xi})^\mathsf T$
and $\mathbf v(\xi;z):=\mathcal G(\xi)\hat{\mathbf p}(\xi;z)$.
At $\Omega=\Omega(z)$, equation \eqref{Eq-linearized-system} becomes
the first-order system
\begin{equation}\label{Eq-first-order-system}
	\mathbf v_{\!\xi}
	=
	\mathbf A(\xi;\Omega)\mathbf v,
\end{equation}
where
\begin{equation*}
	\begin{alignedat}{2}
			&\mathcal G(\xi)
		:=
		\operatorname{diag}
		(e^{-\omega\xi},e^{-\omega\xi},
		e^{\omega\xi},e^{\omega\xi}),\\
		&\mathbf A(\xi;\Omega)
		:=
		-\omega\bm{\sigma}_3\otimes\mathbb I_2
		+
		\mathcal G(\xi)\mathbf H(\xi;\Omega)\mathcal G^{-1}(\xi),\\
		&\mathbf H(\xi;\Omega)
		:=
		\begin{pmatrix}
			0 & 1 & 0 & 0\\[2pt]
			-16\gamma-\mathrm{i}(\Omega+4\nu_\xi)
			& -2\mathrm{i}s_1-4\mathrm{i}\nu
			& -2\mathrm{i}(u^2)_\xi
			& -2\mathrm{i}u^2\\[2pt]
			0 & 0 & 0 & 1\\[2pt]
			2\mathrm{i}((u^*)^2)_\xi
			& 2\mathrm{i}(u^*)^2
			& -16\gamma+\mathrm{i}(\Omega+4\nu_\xi)
			& 2\mathrm{i}s_1+4\mathrm{i}\nu
		\end{pmatrix}.
	\end{alignedat}
\end{equation*}

To prove completeness, fix a regular eigenvalue $\Omega$, let $\Lambda_j=\lambda_j^2$, $j=1,2,3,4$, be the zeros of $\mathscr T(\Lambda;\Omega):=\Omega^2-256\tilde{\mathscr P}(\Lambda)$, and choose a representative $z_j$ in the $z$-plane
for each point $(\Lambda_j,-\Omega/16)$ on $\mathcal E$.

\begin{prop}\label{Prop-linear-independence}
\textbf{Case~1.} For every regular eigenvalue $\Omega$, the four modes
$\mathbf v(\cdot;z_j)$ form a basis of the solution space of
\eqref{Eq-first-order-system}.
\par\noindent\textbf{Case~2.} At an exceptional eigenvalue $\Omega_\bullet$, every solution is a
limit in $C^1_{\mathrm{loc}}(\mathbb R;\mathbb C^4)$ of linear combinations
of these modes at regular eigenvalues $\Omega_n\to\Omega_\bullet$, with coefficients depending on $n$.
\end{prop}
	\begin{proof}
\textbf{Case~1.} Since $\mathbf p\mapsto\hat{\mathbf p}$ is injective and $\mathcal G$ is invertible, it suffices to prove independence of $\mathbf p_j:=\mathbf p(\xi;z_j)$.
Write $\boldsymbol\phi(\xi,0;z_j)=(\phi_{1,j},\phi_{2,j})^{\mathsf T}$. The spatial part of \eqref{Eq-relation-1} gives
\begin{equation}\label{Eq-alt-symmetric-square-system}
	\begin{aligned}
		&(\phi_{1,j}^2)_\xi
		=-4\mathrm{i}\Lambda_j\phi_{1,j}^2
		+4\mathrm{i}\lambda_j u\phi_{1,j}\phi_{2,j},\\
		&(\phi_{1,j}\phi_{2,j})_\xi
		=2\mathrm{i}\lambda_j
		\bigl(u^*\phi_{1,j}^2+u\phi_{2,j}^2\bigr),\\
		&(\phi_{2,j}^2)_\xi
		=4\mathrm{i}\Lambda_j\phi_{2,j}^2
		+4\mathrm{i}\lambda_j u^*\phi_{1,j}\phi_{2,j}.
	\end{aligned}
\end{equation}

If $\mathbf p_j\equiv0$, then $\boldsymbol\phi$ is constant, so $\mathbf U\boldsymbol\phi=\mathbf U_\xi\boldsymbol\phi=0$ by \eqref{Eq-relation-1}. The expression for $\mathbf V$ in \eqref{Eq-Q} then gives $\mathbf V\boldsymbol\phi=0$. Hence \eqref{Eq-M-1} gives
$\mathrm iY(z_j)\boldsymbol\phi=\gamma\bm\sigma_3\boldsymbol\phi$,
so $\Omega^2=256Y(z_j)^2=-256\gamma^2$.
Since $\tilde{\mathscr P}(0)=-\gamma^2$, we have $\mathscr T(0;\Omega)=0$,
contrary to the assumption that $\Omega$ is a regular eigenvalue.
Suppose that $\sum_{j=1}^4c_j\mathbf p_j=\mathbf0$. For \(l\geq0\), define
$
\mathbf P_l:=\sum_{j=1}^4c_j\Lambda_j^l\mathbf p_j$ and $
D_l:=\sum_{j=1}^4c_j\Lambda_j^l\lambda_j\phi_{1,j}\phi_{2,j}.
$
Starting from $\mathbf P_0=\mathbf0$, we purpose to verify that $\mathbf P_l=\mathbf0$ leads to $\mathbf P_{l+1}=\mathbf0$.
If $\mathbf P_l=\mathbf0$, the first and third equations in \eqref{Eq-alt-symmetric-square-system} give
$
\sum_{j=1}^4c_j\Lambda_j^{l+1}\phi_{1,j}^2=uD_l$ and $
\sum_{j=1}^4c_j\Lambda_j^{l+1}\phi_{2,j}^2=-u^*D_l.
$
The second equation in \eqref{Eq-alt-symmetric-square-system} then gives
\begin{equation*}
	(D_l)_\xi=2\mathrm{i}\Big(
	u^*\sum_{j=1}^4c_j\Lambda_j^{l+1}\phi_{1,j}^2
	+u\sum_{j=1}^4c_j\Lambda_j^{l+1}\phi_{2,j}^2
	\Big)=0.
\end{equation*}
Hence differentiation of the preceding two equations gives
\(\mathbf P_{l+1}=D_l\mathbf T\), where
$\mathbf T:=(u_\xi,u_\xi^*)^{\mathsf T}$.
Differentiating   \eqref{Eq-linearized DNLS equation}
and its complex conjugate
with respect to $\xi$, using $u_t=-16\mathrm i\gamma u$, and evaluating at
$t=0$ gives $\mathscr A\mathbf T=\mathbf0$.
Since each $\mathbf p_j$ satisfies \eqref{Eq-linearized-system} at the
same $\Omega$, so does $\mathbf P_{l+1}$. Therefore,
$
\Omega\mathbf P_{l+1}
=\mathscr A\mathbf P_{l+1}
=D_l\mathscr A\mathbf T=\mathbf0.
$
Since $\Omega\neq0$, induction gives $\mathbf P_l=\mathbf0$ for $l=0,1,2,3$.
The equations $\mathbf P_l=\mathbf0$, $l=0,1,2,3$, form a linear system
for the four unknown vectors $c_j\mathbf p_j$, with coefficient matrix
$(\Lambda_j^l)_{0\le l\le3,\,1\le j\le4}$.
This is a Vandermonde matrix, which is invertible because the $\Lambda_j$
are distinct, so $c_j\mathbf p_j=\mathbf0$ for each $j$.
Since $\mathbf p_j\not\equiv\mathbf0$, all $c_j$ vanish, and the four modes form a basis of \eqref{Eq-first-order-system}.

\par\noindent\textbf{Case~2.} The exceptional eigenvalues form a finite set: besides $0$ and $\pm16\mathrm i\gamma$, they satisfy $\Omega^2=256\tilde{\mathscr P}(\Lambda)$ at a zero of the cubic $\tilde{\mathscr P}'$.
Choose regular eigenvalues $\Omega_n\to\Omega_\bullet$ and let $\mathbf S_n$ have columns $\mathbf v(\xi;z_{j,n})$.
By Case~1, $\mathbf S_n(0)$ is invertible, so
$\mathbf F_n(\xi)=\mathbf S_n(\xi)\mathbf S_n^{-1}(0)$ is the fundamental
matrix with $\mathbf F_n(0)=\mathbb I_4$.
Let $\mathbf F_\bullet$ be the fundamental matrix at $\Omega_\bullet$
with the same initial value.
For each $R>0$, the convergence $\Omega_n\to\Omega_\bullet$ and continuity
of $\mathbf A$ give a constant $C_R$, independent of $n$, such that
\[
 \sup_{|\xi|\le R}\max\bigl\{
 \|\mathbf A(\xi;\Omega_n)\|,
 \|\mathbf A(\xi;\Omega_\bullet)\|\bigr\}\le C_R,
\]
where $\|\cdot\|$ denotes the Euclidean operator norm.
Moreover, $\|\mathbf A(\xi;\Omega_n)-\mathbf A(\xi;\Omega_\bullet)\|
=|\Omega_n-\Omega_\bullet|$, so variation of constants gives
\begin{equation}\label{Eq-linear-independence-continuity}
\sup_{|\xi|\leq R}\|\mathbf F_n(\xi)-\mathbf F_\bullet(\xi)\|
\leq R e^{C_RR}|\Omega_n-\Omega_\bullet|\longrightarrow0.
\end{equation}
Equation~\eqref{Eq-first-order-system} then gives
\[
 \partial_\xi\mathbf F_n
 =\mathbf A(\xi;\Omega_n)\mathbf F_n
 \longrightarrow\mathbf A(\xi;\Omega_\bullet)\mathbf F_\bullet
 =\partial_\xi\mathbf F_\bullet
\]
uniformly for $|\xi|\le R$.
For every initial vector $\mathbf c$, the linear combination
$\mathbf S_n(\xi)\bigl(\mathbf S_n^{-1}(0)\mathbf c\bigr)
=\mathbf F_n(\xi)\mathbf c$ therefore converges to
$\mathbf F_\bullet(\xi)\mathbf c$ in $C^1_{\rm loc}$, proving the claim.
\end{proof}

\subsection[Floquet multipliers and the stability spectrum]{Floquet multipliers and the stability spectrum}\label{subsec:exceptional-monodromy}

Equations~\eqref{Eq-solution to the Lax pair-1} and \eqref{Eq-quasi-periodicity-sigma} give
\begin{equation}\label{Eq-squared-mode-Floquet}
 \mathbf v(\xi+2\omega_1;z)=m(z)\mathbf v(\xi;z).
\end{equation}
Proposition~\ref{Prop-linear-independence} and \eqref{Eq-squared-mode-Floquet}
give nonzero Floquet modes at regular eigenvalues. The following lemma
extends this conclusion to exceptional eigenvalues.

\begin{lemma}\label{Lem-squared-mode-continuation}
For each $z_\bullet$ with $\Omega(z_\bullet)\in\mathbb C$, there exists
a scalar factor $c(z)$ such that $c(z)\mathbf v(\xi;z)$ converges as $z\to z_\bullet$,
uniformly on every compact interval of $\xi\in\mathbb R$, to a nonzero
solution $\mathbf v_\bullet(\xi)$ of \eqref{Eq-first-order-system} at
$\Omega=\Omega(z_\bullet)$ satisfying
\begin{equation}\label{Eq-limit}
 \mathbf v_\bullet(\xi+2\omega_1)=m(z_\bullet)\mathbf v_\bullet(\xi).
\end{equation}
\end{lemma}

\begin{proof}
The exponential factors are holomorphic near
$z_\bullet$, so differentiation in $\xi$ and the gauge $\mathcal G$ give a meromorphic initial vector $\mathbf v(0;z)$.
At nearby regular eigenvalues the modes are nonzero by Proposition~\ref{Prop-linear-independence},
so their initial vectors cannot vanish. Write
$\mathbf v(0;z)=(z-z_\bullet)^\ell(\mathbf c_\bullet+\mathcal O(z-z_\bullet))$
with $\ell\in\mathbb Z$ and $\mathbf c_\bullet\neq\mathbf0$.
Set $c(z)=(z-z_\bullet)^{-\ell}$. Uniqueness for \eqref{Eq-first-order-system}
and continuous dependence \eqref{Eq-linear-independence-continuity} give
\begin{equation*}
 c(z)\mathbf v(\xi;z)
 =\mathbf F(\xi;\Omega(z))c(z)\mathbf v(0;z)
 \longrightarrow\mathbf F(\xi;\Omega(z_\bullet))\mathbf c_\bullet
 :=\mathbf v_\bullet(\xi)
\end{equation*}
as $z\to z_\bullet$, uniformly on every compact interval of $\xi\in\mathbb R$.
By its definition, $\mathbf v_\bullet$ solves the system at $\Omega(z_\bullet)$
and has $\mathbf v_\bullet(0)=\mathbf c_\bullet\neq\mathbf0$.
The poles of $I$ are poles of $\Omega$, so $m$ in \eqref{Eq-Floquet-multiplier}
is holomorphic at $z_\bullet$. Passing to the limit in \eqref{Eq-squared-mode-Floquet}
after multiplication by $c(z)$ gives \eqref{Eq-limit}.
\end{proof}

\begin{delayedproof}{Thm-exact-Floquet}
For a regular eigenvalue $\Omega$, the four modes in Proposition~\ref{Prop-linear-independence}
have initial vectors $\mathbf v(0;z_j)$ that form a basis of $\mathbb C^4$.
By \eqref{Eq-squared-mode-Floquet}, these are eigenvectors of $\mathcal M(\Omega)$
with eigenvalues $m(z_j)$. Thus
\begin{equation}\label{Eq-Floquet-characteristic-polynomial}
 \det(s\mathbb I_4-\mathcal M(\Omega))
 =\prod_{j=1}^4(s-m(z_j)).
\end{equation}

For an exceptional eigenvalue $\Omega_\bullet$, take regular eigenvalues $\Omega_n\to\Omega_\bullet$.
After relabeling, the four roots $\Lambda_{j,n}$ of $\mathscr T(\cdot;\Omega_n)$ converge
to the roots $\Lambda_{j,\bullet}$ of $\mathscr T(\cdot;\Omega_\bullet)$, counted with multiplicity.
Choose representatives $z_{j,n}$ of $(\Lambda_{j,n},-\Omega_n/16)$
so that $z_{j,n}\to z_{j,\bullet}$ in the $z$-plane. Since $m$ is holomorphic at each
$z_{j,\bullet}$ and $\mathcal M(\Omega_n)\to\mathcal M(\Omega_\bullet)$ by
\eqref{Eq-linear-independence-continuity}, \eqref{Eq-Floquet-characteristic-polynomial}
holds at $\Omega_\bullet$ with $z_{j,\bullet}$ in place of $z_j$.

By Floquet theory, the factorization gives $\Sigma$ and $\Sigma_P$ as the
values of $\Omega(z)$ with $|m(z)|=1$ and $m^P(z)=1$, respectively.
Period translations preserve $\Omega$ and $m$. The two points $z$ and $\hat z$
have opposite values of $\Omega$ and reciprocal multipliers, the latter
following from $I(z)+I(\hat z)=\omega$. Since both multiplier conditions
are preserved, \eqref{Eq-S} lets us restrict to $z\in\mathcal S$ and take both
signs of $\Omega(z)$. On $\mathcal S$, $|m(z)|=1$ means $z\in\mathcal Q$,
which gives \eqref{Eq-overview-spectra}.
\hfill$\square$
\end{delayedproof}

	\section{Level sets of the spatial and temporal exponents}\label{sec:spectral-level-sets}

We characterize the zero level sets of the spatial and temporal exponents,
$\operatorname{Re}(I)=0$ and $\operatorname{Re}(\Omega)=0$. Their intersections
locate the Floquet modes with purely imaginary temporal exponents among those with
unit-modulus Floquet multipliers. We investigate on these two level set in the $z$-plane and $\Lambda$-plane in Subsection 4.1 and 4.2 respectively.

\subsection{\texorpdfstring{The structure of $\mathrm{Re}(I(z))=0$}{The level set Re(I(z))=0}} 
	\label{Section-Q}
Based on the mapping \eqref{Eq-parameterization-lambda-y}, it suffices to study the set $\mathcal{Q}$ given in \eqref{Eq-set-Q-definition}. In this subsection, we first establish some fundamental properties of this set which are common to all three types of solutions. Afterwards, we further investigate the three types separately and ultimately give a description of the geometric structure of $\mathcal{Q}$. Since $I(z)$ is meromorphic, the components of $\mathcal{Q}$ may reach the boundary $\partial\mathcal{S}$, approach a pole of $I(z)$, meet other components only at points satisfying $I'(z)=0$, or form a closed curve enclosing a region without poles. Among these configurations, the last one can be ruled out. Actually, if such a closed curve existed, the maximum principle would give $\mathrm{Re}(I(z))=0$ throughout its interior, forcing the function $I(z)$ to be constant, which is a contradiction. Therefore, our methodology follows this order: we first determine $\mathcal{Q}\cap\partial \mathcal{S}$, then examine its behavior near the poles of $I(z)$, and finally locate the possible intersections at which $I'(z)=0$. These results determine how the components of $\mathcal{Q}$ are connected.

	\subsubsection{\texorpdfstring{Common properties of $\mathcal{Q}$ for the three solution types}{Common properties of Q for the three solution types}}
The explicit form of the fundamental solution matrix
\eqref{Eq-solution to the Lax pair-1} give the following boundedness criterion.

	\begin{prop}\label{prop-I}
For $z\in\mathcal S$ with $\lambda(z)\in\mathbb C$, the fundamental solution matrix \eqref{Eq-solution to the Lax pair-1}
admits a nonzero solution bounded for all $\xi\in\mathbb R$ if and only if $z\in\mathcal Q$.
	\end{prop}
	\begin{proof}
Using $\hat z=-\kappa-\rho-z$ and the oddness of $\zeta$ in
\eqref{Eq-I-definition} and \eqref{Eq-F} gives $I(z)+I(\hat z)=\omega$.
	Equations~\eqref{Eq-solution to the Lax pair-1}--\eqref{Eq-solution to the Lax pair-2}
	and \eqref{Eq-quasi-periodicity-sigma} give
	\begin{equation}
		\mathbf\Phi(\xi+2\omega_1,t;\lambda(z))
		=
		\begin{pmatrix}
			1&0\\
			0&e^{-2\omega_1\omega}
		\end{pmatrix}
		\mathbf\Phi(\xi,t;\lambda(z))
		\begin{pmatrix}
			e^{2\omega_1I(z)}&0\\
			0&e^{2\omega_1I(\hat z)}
		\end{pmatrix}.
	\end{equation}
	By \eqref{Eq-theta-reality-omega}, multiplication on the left by
	$\operatorname{diag}(1,e^{\omega\xi})$ preserves boundedness and cancels the
	left diagonal factor under a period shift. The Floquet multipliers are $e^{2\omega_1 I(z)}$ and $e^{2\omega_1 I(\hat z)}$ by continuity of the monodromy matrix. A nonzero solution bounded
	on $\mathbb R$ exists precisely when one of these has modulus one.
	Since $I(\hat z)=\omega-I(z)$ and $\operatorname{Re}(\omega)=0$, this is equivalent
	to $\operatorname{Re}(I(z))=0$, hence to $z\in\mathcal Q$.
	\end{proof}

	We next record the conjugation symmetry of $I(z)$.
	
\begin{prop}\label{prop-I-symmetry}
It holds that 
	\begin{equation}\label{Eq-I-symmetry}
	I(-z^*)=-I^*(z).
\end{equation}
\end{prop}
\begin{proof}
Taking the conjugate of \eqref{Eq-I-definition} and using the Abel parameter relations
\eqref{Eq-kappa-rho-reality} gives the stated symmetry by the oddness and quasi-periodicity of $\zeta$.
\end{proof}

	This symmetry identifies the points of $\mathcal Q$ on $\mathrm{i}\mathbb{R}\cap\mathcal{S}$.

	\begin{prop}\label{Prop-set-Q-purely-imaginary}
	$\{z\in\mathrm{i}\mathbb R\cap\mathcal S:I(z)\in\mathbb C\}
        \subsetneq\mathcal Q$.
	\end{prop}
	\begin{proof}
For $z\in\mathrm i\mathbb R\cap\mathcal S$ with $I(z)$ finite, \eqref{Eq-I-symmetry}
gives $I(z)=-I^*(z)$, hence $z\in\mathcal Q$.
Proposition~\ref{Prop-Lax-branch} puts all branch-point representatives in $\mathcal Q$.
For each type, Figure~\ref{Fig-S-domain} locates at least one off the imaginary axis, so the inclusion is strict.
\end{proof}

We call the components of $\mathcal Q$ other than
$\mathrm i\mathbb R\cap\mathcal S$ its {\it additional components}.
Recall that $\mathfrak Z=\{z(\Lambda^{(j)}):j=1,2,3,4\}$ is the set of branch-point representatives in $\mathcal S$.

	\begin{prop}\label{Prop-Lax-branch}
The branch-point representatives satisfy $\mathfrak Z\subsetneq\mathcal Q$.
	\end{prop}
	\begin{proof}
At $z\in\mathfrak Z$, write $2z+\kappa+\rho=2m\omega_1+2n\omega_3$ with $m,n\in\mathbb Z$.
Using \eqref{Eq-I-definition} and \eqref{Eq-F}, oddness and quasi-periodicity give
\begin{equation}\label{Eq-I-branch-value-1}
 I(z)-\frac{\omega}{2}
 =n\bigl(\zeta(\omega_3)-\eta\omega_3\bigr)
 =\frac{n\pi\mathrm i}{2\omega_1},
\end{equation}
where the last equality is the Legendre relation \eqref{Eq-Legendre-relation}.
Since $\omega\in\mathrm i\mathbb R$, all four representatives lie in $\mathcal Q$.
By \eqref{Eq-I-symmetry}, $\mathcal Q$ also contains the segments of the imaginary axis in $\mathcal S$
away from the poles, so $\mathfrak Z\subsetneq\mathcal Q$.
		The same quasi-periodicity and Legendre relation give
\begin{equation}\label{Eq-I-period}
 I(z+2\omega_1)=I(z),\quad
 I(z+2\omega_3)=I(z)+\frac{\mathrm i\pi}{\omega_1}.
\end{equation}
Thus $\operatorname{Re}(I(z))$ also vanishes at every period translate of a branch-point representative.
	\end{proof}
	
Differentiating \eqref{Eq-I-definition} gives
\begin{align}\label{Eq-I-prime}
 I'(z)&=-\eta-\frac12\bigl(\wp(\kappa+z)+\wp(\rho+z)\bigr).
\end{align}
The zeta addition formula \eqref{Eq-addition-zeta}, the parameterization
\eqref{Eq-parameterization-lambda-y}, and the fixed values \eqref{Eq-wp-zeta-values} give
\begin{equation}\label{Eq-I-prime-in-mu}
 I'(z)=-\eta+8\Lambda^2(z)-4s_1\Lambda(z)+\frac43s_2.
\end{equation}
Hence $I''(z)=4(4\Lambda(z)-s_1)\Lambda'(z)$ has six zeros per period
parallelogram, counted with multiplicity: the four branch-point representatives and the two
preimages of $s_1/4$. We use these identities in the boundary, pole, and
intersection analysis below.

\subsubsection{\texorpdfstring{The set $\mathcal{Q}$ for the Type~A solutions}{The set Q for the Type A solutions}}

For Type~A solutions, the boundary values, pole expansions, and signs of $I'$
will show that $\mathcal Q$ lies on the two vertical sides of $\mathcal S$.
\begin{prop}\label{Prop-TypeA-Q}
For Type~A solutions,
$
 \mathcal Q=\{z\in(\mathrm i\mathbb R\cup(\omega_1+\mathrm i\mathbb R))
 \cap\mathcal S:I(z)\in\mathbb C\}.
$
\end{prop}
\begin{proof}
The symmetry \eqref{Eq-I-symmetry} and real periodicity \eqref{Eq-I-period} give
$\operatorname{Re}(I)=0$ on $z_r=0,\omega_1$ wherever $I$ is finite.
Since $\kappa,\rho\in\mathrm i\mathbb R$, the poles of $I$ in $\overline{\mathcal S}$ lie on $z_r=0$.
Near $-\kappa$,
\begin{equation}\label{Eq-I-TypeA-pole-expansion}
 2\operatorname{Re}(I(z))=\frac{z_r}{|z+\kappa|^2}+\mathcal O(z_r),
\end{equation}
with analogous expansions at $-\rho$ and the period translates of both poles.
Equation~\eqref{Eq-I-prime}, the real ranges \eqref{Eq-wp-real-value-ranges}, and
\eqref{Eq-Weierstrass-ineq-TypeA} give
$I'\geq-\eta-e_3>0$ and $I'\leq-\eta-e_2<0$ on the left and right sides, respectively.
Thus no {\it additional component} meets either vertical side.
Remove small open discs of equal radius around the poles from $\overline{\mathcal S}$.
The pole expansions give positive values on the resulting circular boundaries with $z_r>0$.
A negative minimum could therefore occur only in the interior or on an open horizontal edge.
At such an edge, periodicity of $\operatorname{Re}(I)$ by \eqref{Eq-I-period}
makes a minimum there a local minimum across the edge as well.
The strong minimum principle excludes both possibilities, since $I$ is nonconstant.
As the discs shrink, this gives $\operatorname{Re}(I)\geq0$ for $0<z_r<\omega_1$ in $\overline{\mathcal S}$.
An interior or horizontal-edge zero would then also be a local minimum, so the inequality is strict.
\end{proof}

\subsubsection{\texorpdfstring{The set $\mathcal{Q}$ for the Type~B solutions}{The set Q for the Type B solutions}}
	For Type~B solutions, we first locate $\mathcal Q\cap \partial\mathcal{S}$,
then examine the pole of $I$ and the possible intersections of different components of $\mathcal{Q}$ on $\mathrm{i}\mathbb{R}\cap\mathcal{S}$.
This analysis ultimately determines the connections between the points in $\mathfrak Z$.

\begin{lemma}\label{lem-TypeB-lambda}
		For the Type~B solutions, it holds that
	$
			\operatorname{Re}(I'(z))<0$ when $ z\in(\pm\omega_1/2+\mathrm{i}\mathbb R)\cap\mathcal S.
	$
	\end{lemma}
	\begin{proof}
On $z_r=\pm\omega_1/2$, conjugation and real-period translation give
$\wp(\kappa+z+\omega_1)=\wp^*(\kappa+z)$, and likewise for $\rho$.
The half-period formula \eqref{Eq-special-value-wp} therefore yields
$|\wp(\kappa+z)-e_1|^2=|\wp(\rho+z)-e_1|^2=(e_1-e_2)(e_1-e_3)$.
Consequently, \eqref{Eq-I-prime} and \eqref{Eq-Weierstrass-ineq-TypeB} imply
\[
 \operatorname{Re}(I'(z))\leq-\eta-e_1+\sqrt{(e_1-e_2)(e_1-e_3)}<0.
\]
\end{proof}

The branch-point representatives are therefore regular points of the level set.
We next locate all boundary intersections.

\begin{lemma}\label{Lemma-TypeB-boundary}
For the Type~B solutions with $q\leq0$,
\begin{equation*}
 \mathcal Q\cap(\partial\mathcal S\setminus\mathrm{i}\mathbb R)
 =
 \begin{cases}
  (\pm\omega_1/2+\mathrm{i}\mathbb R)\cap\mathcal S,&q=0,\\
  \mathfrak Z,&q<0.
 \end{cases}
\end{equation*}
\end{lemma}
\begin{proof}
Substituting the Type~B branch values \eqref{Eq-B-lambda} into
\eqref{Eq-connection-P-R-} gives the zeros of $\mathscr R$.
Equations~\eqref{Eq-ei} and \eqref{Eq-wp-zeta-values} then give
\begin{equation}\label{Eq-ei-wp}
 e_1-\wp=4q^2.
\end{equation}
On the right boundary of $\mathcal{S}$, the quasi-periodicity of zeta functions \eqref{Eq-quasi-periodicity-zeta} gives
\[
 4\operatorname{Re}(I(z))
 =\zeta(\kappa+z)+\zeta(\rho+z)+\zeta(\omega_1-\rho-z)-\zeta(\omega_1+\kappa+z).
\]
Applying the addition formula \eqref{Eq-addition-zeta-sigma}
 yields
\begin{equation}\label{Eq-ReI-right-boundary}
 \operatorname{Re}(I(z))=\frac14
 \frac{\sigma(\omega_1)\sigma(2z+\kappa+\rho)\sigma(\kappa-\rho+\omega_1)}
 {\sigma(\rho+z)\sigma(-\rho+\omega_1-z)\sigma(\kappa+z)\sigma(\kappa+\omega_1+z)}.
\end{equation}
By \eqref{Eq-ei-wp}, $\sigma(\kappa-\rho+\omega_1)=0$ exactly when $q=0$.
Hence the whole right boundary belongs to $\mathcal Q$ if $q=0$.
Otherwise the only points in $\mathcal{Q}$ on this boundary are $z(\Lambda^{(2)}),z(\Lambda^{(3)})$.
Reflection gives the left boundary.
\par On the two horizontal boundaries of $\mathcal S$, combining
\eqref{Eq-kappa-rho-reality} and \eqref{Eq-S} with \eqref{Eq-quasi-periodicity-zeta} gives
\[
 2\operatorname{Re}(I(z))
 =\operatorname{Re}\bigl(\zeta(z+\kappa)+\zeta(z+\kappa+\omega_1)
 -2\eta(z+\kappa)-\eta\omega_1\bigr).
\]
The expression on the right is harmonic in the interior of the right half of $\mathcal S$.
It vanishes on $z_r=0,\omega_1/2$ away from its poles.
Near $-\kappa$, its expansion is $z_r/|z+\kappa|^2+\mathcal O(z_r)$, which is positive for $z_r>0$ sufficiently close to the pole.
As in Proposition~\ref{Prop-TypeA-Q}, we apply the maximum principle to the right half of
$\overline{\mathcal S}$, using zeta quasi-periodicity at the horizontal boundaries. This gives
$\operatorname{Re}(I(z))>0$ on the horizontal boundaries for $0<z_r<\omega_1/2$.
By symmetry, $\operatorname{Re}(I(z))<0$ there for $-\omega_1/2<z_r<0$.
Thus the horizontal boundaries contain no additional points of $\mathcal Q$.
\end{proof}

We next examine the behavior of $\mathcal Q$ near the pole $z=-\kappa$ of $I(z)$ in $\mathcal S$.
Near this pole, the expansion \eqref{Eq-I-TypeA-pole-expansion} also applies, thus $\mathrm{i}\mathbb{R}\cap\mathcal{S}$ is the only component in $\mathcal{Q}$ passing through it.

Finally, we consider the intersections of the {\it additional components} of $\mathcal Q$
with $\mathrm i\mathbb R\cap\mathcal S$. These intersections must satisfy
$I'(z)=0$. To obtain a criterion, we introduce the quantity
\begin{equation}\label{Eq-C0}
	\tau
	:=
	-\eta
	+\frac{1}{2}\wp,
\end{equation}
which is the minimum value of $I'(z)$ on $\mathrm i\mathbb R$.
Its sign determines whether there are points $z\in\mathrm i\mathbb R\cap\mathcal S$ satisfying $I'(z)=0$.

	\begin{lemma}\label{Lemma-TypeB-vertical-intersection}
		For the Type~B solutions, the zeros of $I'(z)$ on
		$\mathrm{i}\mathbb R\cap\mathcal S$ are determined by the sign
		of $\tau$ as follows.
		\begin{itemize}
			\item[] \textbf{Case~1.} If $\tau>0$, then $I'(z)$ has no zero on
			$\mathrm{i}\mathbb R\cap\mathcal S$.
			
			\item[] \textbf{Case~2.} If $\tau<0$, then $I'(z)$ has exactly two simple
			zeros $w_1,w_2$ on $\mathrm{i}\mathbb R\cap\mathcal S$,
			satisfying
			\begin{equation}\label{Eq-wi}
				2\eta
				+\wp(\kappa+w_i)+\wp(\rho+w_i)
				=0,
				\quad i=1,2.
			\end{equation}
			
			\item[] \textbf{Case~3.} If $\tau=0$, then $I'(z)$ has a unique double zero
			$w_1=w_2$ on $\mathrm{i}\mathbb R\cap\mathcal S$, satisfying
			\begin{equation}\label{Eq-coincide}
				I''(w_1)=0,
				\quad
				I'''(w_1)=16(\Lambda'(w_1))^2\neq0.
			\end{equation}
		\end{itemize}
	\end{lemma}
	
	\begin{proof}
On the imaginary axis, $I'$ and $\Lambda$ are real, and
\[
 \frac{\mathrm d\Lambda}{\mathrm dz_i}
 =\frac14\bigl(\wp(\kappa+z)-\wp(\rho+z)\bigr)
 \leq\frac14(e_3-e_2)<0,
\]
according to \eqref{Eq-wp-real-value-ranges}. Near $-\kappa$,
$\Lambda(z)=\mathrm i/(4(z+\kappa))+\mathcal O(1)$.
Therefore, between consecutive poles, $\Lambda$ decreases from $+\infty$ to $-\infty$.
Each real value is therefore attained once on $\mathrm i\mathbb R\cap\mathcal S$.
Completing the square in \eqref{Eq-I-prime-in-mu} and using \eqref{Eq-wp-zeta-values} gives
\begin{equation}\label{Eq-TypeB-minimum}
 I'(z)=8\Bigl(\Lambda(z)-\frac{s_1}{4}\Bigr)^2+\tau.
\end{equation}
We consider the following cases.
\par\noindent\textbf{Case~1.} If $\tau>0$, this expression is positive.
\par\noindent\textbf{Case~2.} If $\tau<0$, its two real zeros give $w_1,w_2$ in
\eqref{Eq-wi}, with $I''(w_i)=16(\Lambda(w_i)-s_1/4)\Lambda'(w_i)\neq0$.
\par\noindent\textbf{Case~3.} If $\tau=0$, the unique zero gives
$I''(w_1)=0$ and $I'''(w_1)=16(\Lambda'(w_1))^2<0$, proving \eqref{Eq-coincide}.
\end{proof}

Combining these results, we determine the {\it additional components} of $\mathcal Q$ as follows.
\begin{prop}\label{Prop-TypeB-Q}
For the Type~B solutions with $q\leq0$, $\mathcal Q$ is the union of
$\{z\in\mathrm{i}\mathbb R\cap\mathcal S:I(z)\in\mathbb C\}$ and the following {\it additional components}.
\begin{itemize}
 \item[] \textbf{Case~1.} If $q=0$, the two vertical segments
 $(\pm\omega_1/2+\mathrm{i}\mathbb R)\cap\mathcal S$.
 \item[] \textbf{Case~2.} If $q<0$ and $\tau>0$, two {\it additional components} joining
 $z(\Lambda^{(1)})$ to $z(\Lambda^{(4)})$ and $z(\Lambda^{(2)})$ to $z(\Lambda^{(3)})$, respectively,
 neither meeting $\mathrm{i}\mathbb R$.
 \item[] \textbf{Case~3.} If $q<0$ and $\tau\leq0$, two {\it additional components} joining
 $z(\Lambda^{(1)})$ to $z(\Lambda^{(2)})$ and $z(\Lambda^{(3)})$ to $z(\Lambda^{(4)})$, respectively,
 meeting $\mathrm{i}\mathbb R$ at $w_2$ and $w_1$ defined by
 \eqref{Eq-wi}, with $\operatorname{Im}(w_1)\leq\operatorname{Im}(w_2)$.
 Moreover, $w_1=w_2$ if and only if $\tau=0$.
\end{itemize}
\end{prop}
\begin{proof}
By reflection it suffices to work in the right half of $\mathcal S$.
Lemma~\ref{Lemma-TypeB-boundary} gives all boundary intersections.
When $q=0$, $\operatorname{Re}(I(z))=0$ and $I'(z)\neq0$ on
$(\pm\omega_1/2+\mathrm i\mathbb R)\cap\mathcal S$.
For $q<0$, substituting \eqref{Eq-B-lambda} into \eqref{Eq-TypeB-minimum} gives
\begin{equation}\label{Eq-TypeB-Iprime-endpoint-signs}
 \operatorname{Im}(I'(z(\Lambda^{(2)})))=16abq<0,\quad
 \operatorname{Im}(I'(z(\Lambda^{(3)})))=-16cdq>0.
\end{equation}
Together with $\operatorname{Re}(I')<0$, these give one component entering the interior of $\mathcal{S}$ at each $z\in\mathfrak Z$ on the right boundary of $\mathcal{S}$. 
We must also exclude {\it additional components} entering $\mathcal S$ through the endpoints of
$\mathrm i\mathbb R\cap\overline{\mathcal S}$, which are not covered by Lemma~\ref{Lemma-TypeB-boundary}.
When $q<0$, $\wp(z+\kappa)\leq e_3$ at both endpoints of
$\mathrm i\mathbb R\cap\overline{\mathcal S}$.
Since $z+\rho=(z+\kappa)^*+\omega_1+2n\omega_3$ with $n\in\mathbb Z$ at these points,
the half-period formula \eqref{Eq-special-value-wp} gives
\[
 \wp(z+\kappa)+\wp(z+\rho)+e_1
 =\frac{(\wp(z+\kappa)-e_2)(\wp(z+\kappa)-e_3)}{\wp(z+\kappa)-e_1}\leq0.
\]
Thus $I'(z)\geq e_1/2-\eta>0$ by \eqref{Eq-Weierstrass-ineq-TypeB}.
The implicit function theorem then shows that the imaginary axis is the only local zero level curve
at these endpoints, so no {\it additional component} enters $\mathcal S$ there.
The expansion \eqref{Eq-I-TypeA-pole-expansion} shows that no {\it additional component} approaches $z=-\kappa$.
An {\it additional component} can meet the imaginary axis only where $I'=0$.
Lemma~\ref{Lemma-TypeB-vertical-intersection} determines these points.
Based on these results, we consider the following three cases.
\par\noindent\textbf{Case~1.} If $q=0$, \eqref{Eq-ei-wp} and \eqref{Eq-Weierstrass-ineq-TypeB}
give $\tau=e_1/2-\eta>0$, so no {\it additional component} meets $\mathrm{i}\mathbb{R}\cap\mathcal{S}$.
By Lemma~\ref{Lemma-TypeB-boundary}, these two boundaries are the only {\it additional components}.
\par\noindent\textbf{Case~2.} If $q<0$ and $\tau>0$, no {\it additional component} meets $\mathrm{i}\mathbb{R}\cap\mathcal{S}$.
In the right half of $\mathcal S$, the only possible endpoints are
$z(\Lambda^{(2)})$ and $z(\Lambda^{(3)})$.
Therefore, one component joins these two points.
\par\noindent\textbf{Case~3.} Suppose that $q<0$ and $\tau\leq0$.
By Lemma~\ref{Lemma-TypeB-vertical-intersection}, the zeros of $I'$ on
$\mathrm i\mathbb R\cap\mathcal S$ are $w_1,w_2$, which coincide when $\tau=0$.
If $\tau<0$, the two {\it additional components} in the right half of $\mathcal S$
join $w_1$ to $z(\Lambda^{(3)})$ and $w_2$ to $z(\Lambda^{(2)})$, respectively.
\par If $\tau=0$, \eqref{Eq-coincide} and the expansion of $I(z)$ at $w_1=w_2$
give two {\it additional components} through this point.
Both extend into the right half of $\mathcal S$, one ending at $z(\Lambda^{(2)})$
and the other at $z(\Lambda^{(3)})$.
In each case, reflection in the imaginary axis gives the components in the left half of $\mathcal S$
and completes the proof.
\end{proof}

	\subsubsection{\texorpdfstring{The set $\mathcal{Q}$ for the Type~C solutions}{The set Q for the Type C solutions}}
	As in the Type~B case, we first determine $\mathcal Q\cap\partial\mathcal S$,
then examine the behavior of $\mathcal Q$ near the poles of $I(z)$, and finally locate
 the possible intersections of the {\it additional components} with $\mathrm i\mathbb R\cap\mathcal S$.
The same calculation as for \eqref{Eq-ei-wp}, using the Type~C branch values
\eqref{Eq-C-lambda}, gives
\begin{equation}\label{Eq-kappa-minus-rho}
 e_1-\wp=4q^2.
\end{equation}
Using this relation, we determine the sign of $\operatorname{Re}(I'(z))$ at
$z(\Lambda^{(1)})$ and $z(\Lambda^{(2)})$, as in Lemma~\ref{lem-TypeB-lambda}.

\begin{lemma}\label{lem-TypeC-lambda}
	For the Type~C solutions,
	\begin{equation*}
		\operatorname{Re}(I'(z(\Lambda^{(j)})))<0,
		\quad j=1,2.
	\end{equation*}
\end{lemma}
	\begin{proof}
Completing the square in \eqref{Eq-I-prime-in-mu} and using
\eqref{Eq-wp-zeta-values} and \eqref{Eq-kappa-minus-rho} gives
\begin{equation}\label{Eq-TypeC-Iprime-centered}
 I'(z)=8\Bigl(\Lambda(z)-\frac{s_1}{4}\Bigr)^2
 +\frac{e_1-4q^2}{2}-\eta.
\end{equation}
At the nonreal branch values given by \eqref{Eq-C-lambda}, we have
\[
 \{I'(z(\Lambda^{(1)})),I'(z(\Lambda^{(2)}))\}
 =\left\{\frac{e_1}{2}-\eta-32a^2b^2\pm16\mathrm iabq\right\}.
\]
Their real parts are negative by \eqref{Eq-inequality-1}.
\end{proof}
The two nonreal branch-point representatives are thus regular points of $\mathcal Q$ on the vertical sides.
To locate the intersections on the horizontal sides, we next evaluate $I'$ at their midpoints, which represent the real branch points.
Write $z_{\downarrow}$ and $z_{\uparrow}$ for the midpoints of the lower and upper edges of $\mathcal S$.
By \eqref{Eq-S}, $z_{\downarrow}=-(\kappa+\rho)/2$ and $z_{\uparrow}-z_{\downarrow}=\omega_1-2\omega_3$;
the two real branch-point representatives satisfy $\{z_{\downarrow},z_{\uparrow}\}=\{z(\Lambda^{(3)}),z(\Lambda^{(4)})\}$.
Since $Y=0$ at these points, \eqref{Eq-parameterization-lambda-y},
\eqref{Eq-I-prime}, and \eqref{Eq-TypeC-Iprime-centered} give
\begin{equation}\label{Eq-TypeC-p-values}
\begin{aligned}
 &I'(z(\Lambda^{(j)}))=-\eta-\wp(\kappa+z(\Lambda^{(j)})),\\
  &\wp(\kappa+z(\Lambda^{(j)}))
=e_1-4\bigl((a^2-b^2-\Lambda^{(j)})^2+4a^2b^2\bigr),\quad j=3,4,
\end{aligned}
\end{equation}
and hence
\begin{equation}\label{Eq-Tpm-difference}
 \wp(\kappa+z(\Lambda^{(4)}))-\wp(\kappa+z(\Lambda^{(3)}))
 =8(\Lambda^{(4)}-\Lambda^{(3)})q.
\end{equation}
Let $I_-$ and $I_+$ be the minimum and maximum of $I'(z(\Lambda^{(3)}))$ and $I'(z(\Lambda^{(4)}))$.
Evaluating \eqref{Eq-TypeC-Iprime-centered} at these two points gives
	\begin{equation}\label{Eq-I-plus-minus}
		I_{\pm}
		=
		\frac{e_1}{2}-\eta
		+2(c^2-d^2)(c^2-d^2\pm2|q|).
	\end{equation}
Choose $z_\star\in\{z(\Lambda^{(3)}),z(\Lambda^{(4)})\}$ such that
		\begin{equation*}
\Lambda(z_\star)=
\begin{cases}
-d^2,&q\geq0,\\
-c^2,&q<0.
\end{cases}
		\end{equation*}
Then $I'(z_\star)=I_-$ by \eqref{Eq-Tpm-difference}.
We first show that the larger value $I_+$ is positive, so the horizontal boundary analysis can be split according to the sign of $I_-$.

	\begin{prop}\label{Corr-extrema-Iz}
		For the Type~C solutions, it holds that $I_+>0$.
	\end{prop}
	
	\begin{proof}
If $I_+\leq0$, \eqref{Eq-TypeC-p-values} gives
\begin{equation}\label{Eq-inequality}
 0<e_1-\wp(\kappa+z(\Lambda^{(j)}))\leq e_1+\eta,\qquad j=3,4.
\end{equation}
Since $z_{\uparrow}-z_{\downarrow}=\omega_1-2\omega_3$, the periodicity of $\wp$
and the half-period formula \eqref{Eq-special-value-wp} yield
\[
 (e_1-e_2)(e_1-e_3)
 =\prod_{j=3,4}\bigl(e_1-\wp(\kappa+z(\Lambda^{(j)}))\bigr)
 \leq(e_1+\eta)^2<(e_1-e_2)(e_1-e_3),
\]
where the last inequality uses \eqref{Eq-inequality-1}. This contradiction proves $I_+>0$.
\end{proof}

For $q=0$, Proposition~\ref{Corr-extrema-Iz} gives
\begin{equation}\label{Eq-TypeC-equal-tau-positive}
 I_-=I_+=e_1/2-\eta+2(c^2-d^2)^2>0.
\end{equation}

We now locate the boundary intersections by combining the vertical boundary identity used for Type~B
with the signs of $I'$ on the horizontal boundaries.

\begin{lemma}\label{Lemma-TypeC-boundary}
For the Type~C solutions, the following statements hold.
\begin{itemize}
 \item[] \textbf{Case~1.} If $q=0$, then
 $\mathcal Q\cap(\partial\mathcal S\setminus\mathrm{i}\mathbb R)
 =(\pm\omega_1/2+\mathrm{i}\mathbb R)\cap\mathcal S$,
 and $I'(z)\neq0$ there.
 \item[] \textbf{Case~2.} If $q\neq0$, the off-axis points of $\mathcal Q\cap\partial\mathcal S$ are
 $z(\Lambda^{(1)}),z(\Lambda^{(2)})$ and, only when $I_->0$, one additional point
 in each of $\{\operatorname{Re}(z)>0\}$ and $\{\operatorname{Re}(z)<0\}$,
 on the horizontal boundary containing $z_\star$.
\end{itemize}
\end{lemma}
\begin{proof}
The derivation of \eqref{Eq-ReI-right-boundary} uses only
$z^*=\omega_1-z$, $\kappa^*=-\kappa$, and
$\rho^*\equiv-\rho\pmod{2\omega_1}$, which are also valid for Type~C by \eqref{Eq-kappa-rho-reality}.
Thus the same formula applies, and $\sigma(\kappa-\rho+\omega_1)=0$
exactly when $q=0$ by \eqref{Eq-kappa-minus-rho}.

To locate the remaining horizontal boundary intersections, define
\begin{equation}\label{Eq-f-C}
 f(z_r):=-\eta z_r+\frac12\bigl(
 \zeta(\kappa+z_{\downarrow}+z_r)+\zeta(-\kappa-z_{\downarrow}+z_r)\bigr).
\end{equation}
Using $2z_{\downarrow}+\kappa+\rho=0$ in \eqref{Eq-I-definition} and \eqref{Eq-I-prime},
together with \eqref{Eq-quasi-periodicity-zeta}, gives
\begin{equation}\label{Eq-f-derivative-C}
 f(z_r)=\operatorname{Re}(I(z_{\downarrow}+z_r)),\quad
 f'(z_r)=I'(z_{\downarrow}+z_r),\quad f(0)=f(\omega_1)=0.
\end{equation}
For the upper boundary, \eqref{Eq-I-period} gives
\[
 I(z_{\uparrow}+z_r)=I(z_{\downarrow}+\omega_1+z_r)-\frac{\mathrm i\pi}{\omega_1}.
\]
Thus $\operatorname{Re}(I(z_{\uparrow}+z_r))=-f(\omega_1-z_r)$.
Equation~\eqref{Eq-parameterization-lambda-y} gives $\Lambda'=4Y$, and
\eqref{Eq-C-lambda} gives $\tilde{\mathscr P}(\Lambda)>0$ when $\Lambda\in(-c^2,-d^2)$.
Thus $\Lambda(z_{\downarrow}+z_r)$ varies monotonically between $-c^2$ and $-d^2$
as $z_r$ runs from $0$ to $\omega_1$.
The quadratic \eqref{Eq-TypeC-Iprime-centered} has negative minimum
$e_1/2-\eta-2q^2$ and endpoint values $I_-,I_+$.
If $I_-\geq0$, \eqref{Eq-I-plus-minus} gives $2|q|<c^2-d^2$, so its vertex lies
inside the real branch interval. For $I_->0$, $f'$ therefore has sign pattern $+,-,+$ on $(0,\omega_1)$.
Since $f(0)=f(\omega_1)=0$, the local maximum is positive
and the local minimum is negative, giving exactly one interior zero, with $f'<0$.
When $I_-\leq0$, $f'$ changes sign only once inside $(0,\omega_1)$, so $f$ has a fixed sign there:
negative if $z_\star=z_{\downarrow}$, positive if $z_\star=z_{\uparrow}$.
\par To locate the zero when $I_->0$, the zeta addition formula
\eqref{Eq-addition-zeta} and the half-period formula \eqref{Eq-special-value-wp} give
\[
 f\Bigl(\frac{\omega_1}{2}\Bigr)
 =\frac{(I'(z_{\downarrow})-I'(z_{\uparrow}))\wp'(\omega_1/2)
 (\wp(\kappa+z_{\downarrow})-e_1)}
 {4(\wp(\omega_1/2)-e_1)(\wp(\omega_1/2)-\wp(\kappa+z_{\downarrow}))^2}.
\]
Here $\wp(\kappa+z_{\downarrow})<e_1<\wp(\omega_1/2)$ and
$\wp'(\omega_1/2)<0$. Thus the midpoint value has the sign of
$I'(z_{\downarrow})-I'(z_{\uparrow})$.
\par\noindent\textbf{Case~1.} If $q=0$, both vertical boundaries are level curves.
The identity $\Lambda(z+\omega_1)+\Lambda(z)=s_1/2$ and conjugation give
$\operatorname{Re}\Lambda=s_1/4$ there, so
$I'=e_1/2-\eta-8(\operatorname{Im}\Lambda)^2<0$.
Also $I_->0$ and $I'(z_{\downarrow})=I'(z_{\uparrow})$, so the midpoint formula
places the unique zero of $f$ at $\omega_1/2$, giving only the lower vertices already
on the vertical level curves.
\par\noindent\textbf{Case~2.} If $q\neq0$, the only vertical boundary zeros are
$\sigma(2z+\kappa+\rho)=0$, namely the two edge midpoints.
If $I_->0$, the unique zero $z_r$ of $f$ lies in $(0,\omega_1/2)$ when
$z_\star=z_{\downarrow}$ and in $(\omega_1/2,\omega_1)$ when
$z_\star=z_{\uparrow}$. It gives the two boundary points
$z_{\downarrow}\pm z_r$ or $z_{\uparrow}\pm(\omega_1-z_r)$, respectively.
For $I_-\leq0$ there are no further horizontal zeros.
Finally, $|\operatorname{Im}I'(z(\Lambda^{(j)}))|=16ab|q|>0$ at the vertical
midpoints, and $f'<0$ at the additional horizontal zeros, so exactly one
component enters $\mathcal S$ at each of these points.
\end{proof}

Having located the boundary intersections, we next check whether a component can approach a pole.
The poles of $I$ in $\mathcal S$ are simple and lie on the imaginary axis.
As in the Type~B case, the same local expansion as in \eqref{Eq-I-TypeA-pole-expansion}
shows that no {\it additional component} of $\mathcal Q$ approaches a pole.
It remains to locate the zeros of $I'$. Since $I'$ is quadratic in $\Lambda$, we use the Abel integral
to study the preimages of real values of $\Lambda$, beginning with the vertex value $s_1/4$.

\begin{prop}\label{prop-Lambda-critical}
		For the Type~C solutions, the zeros of
		$\Lambda(z)-s_1/4$ are located as follows.
		\begin{itemize}
			\item[] \textbf{Case~1.} If
			$
			|q|<c^2-d^2,
			$
			then all the zeros lie on the horizontal lines
			$
			\operatorname{Im}(z)
			=
			\operatorname{Im}(z_\star+2n\omega_3),
			$
			$n\in\mathbb Z$.
			
			\item[] \textbf{Case~2.} If
			$
			|q|>c^2-d^2,
			$
			then all the zeros lie on the vertical lines
			$
			\operatorname{Re}(z)
			=
			\operatorname{Re}(z_\star)+n\omega_1,
			$
			$n\in\mathbb Z$.
			
			\item[] \textbf{Case~3.} If
			$
			|q|=c^2-d^2,
			$
			then the zeros are precisely
			$
			z=z_\star+2m\omega_1+2n\omega_3,
			$
			$m,n\in\mathbb Z$.
		\end{itemize}
	\end{prop}
\begin{proof}
The Type~C branch values \eqref{Eq-C-lambda} and the definition
\eqref{Eq-spectral-parameters} give
\begin{equation}\label{Eq-s1-c-d-value}
 \frac{s_1}{4}+c^2=\frac{q+c^2-d^2}{2},\qquad
 \frac{s_1}{4}+d^2=\frac{q-c^2+d^2}{2}.
\end{equation}
Here $\tilde{\mathscr P}(\Lambda)
=-((\Lambda-a^2+b^2)^2+4a^2b^2)(\Lambda+c^2)(\Lambda+d^2)$.
Since $\Lambda'=4Y$ and $\Lambda$ has degree two, for
$|q|\neq c^2-d^2$ the two preimages are
\[
 z-z_\star=\pm\frac14\int_{\Lambda(z_\star)}^{s_1/4}
 \frac{\mathrm d\Lambda}{\sqrt{\tilde{\mathscr P}(\Lambda)}}
 \quad\pmod{2\omega_1\mathbb Z+2\omega_3\mathbb Z}.
\]
\par\noindent\textbf{Case~1.} If $|q|<c^2-d^2$, the integration interval lies in
$[-c^2,-d^2]$, where its interior has $\tilde{\mathscr P}>0$.
The integral is real, giving the stated horizontal lines.
\par\noindent\textbf{Case~2.} If $|q|>c^2-d^2$, the interval lies outside
$(-c^2,-d^2)$ and its interior has $\tilde{\mathscr P}<0$.
The integral is imaginary; $\operatorname{Re}(2\omega_3)=\omega_1$ gives the stated vertical lines.
\par\noindent\textbf{Case~3.} If $|q|=c^2-d^2$, then $s_1/4=\Lambda(z_\star)$.
Here $\Lambda'=0$ and $\Lambda''=8\tilde{\mathscr P}'(\Lambda(z_\star))\neq0$,
so this is a double zero and exhausts the degree of $\Lambda$.
\end{proof}

The same Abel integral locates the preimages of the two real roots of \eqref{Eq-TypeC-Iprime-centered}
and hence the points where a component can meet the imaginary axis.

\begin{lemma}\label{Lemma-TypeC-Iprime-imaginary}
For the Type~C solutions, $I'(z)$ has no zeros in
$\operatorname{int}\mathcal S\setminus\mathrm{i}\mathbb R$.
On $\mathrm{i}\mathbb R\cap\overline{\mathcal S}$, it has no zero
if $I_->0$ and exactly one zero $w_C$ otherwise, simple if
$I_-<0$ and double if $I_-=0$.
\end{lemma}
\begin{proof}
The quadratic in \eqref{Eq-TypeC-Iprime-centered} has a negative minimum and takes the values
$I_-,I_+$ at the real branch values. When $I_-\geq0$, its vertex lies between them by
\eqref{Eq-I-plus-minus}. Thus both roots lie in $(-c^2,-d^2)$ when $I_->0$.
When $I_-=0$, one lies at a branch value and the other inside the interval.
When $I_-<0$, one lies inside and the other outside.
\par Integrating $\mathrm dz=\mathrm d\Lambda/(4Y)$ along the real branch interval gives
the monotone map of $z_{\downarrow}+[0,\omega_1]$ onto
$[-c^2,-d^2]$. The two axis portions separated by the pole map monotonically
onto $(-\infty,-c^2]$ and $[-d^2,\infty)$.
The involution $z\mapsto-\kappa-\rho-z$ supplies the other preimage of each
regular real value, so all such preimages in $\mathcal S$ lie on the axis or
horizontal boundaries. This proves the claimed locations of the zeros of $I'$.
\par If $I_-<0$, the exterior root has $\Lambda'(w_C)\neq0$ and
$I''(w_C)=(16\Lambda(w_C)-4s_1)\Lambda'(w_C)\neq0$.
If $I_-=0$, then $w_C=z_\star$ is a branch-point representative and
\begin{equation}\label{Eq-TypeC-axis-double-zero}
 I''(w_C)=0,\qquad
 I'''(w_C)=(16\Lambda(w_C)-4s_1)\Lambda''(w_C)<0.
\end{equation}
Both factors are nonzero, since the quadratic roots are simple and the branch values are distinct.
On the horizontal boundary $I'$ is real, equals zero at $w_C$, and is negative
immediately inside the real branch interval. Thus it has a strict local maximum
there, proving the sign and the double multiplicity.
\end{proof}

The boundary intersections and the zeros of $I'$ determine how the {\it additional components} of $\mathcal Q$ connect,
since no such component approaches a pole.

\begin{prop}\label{Prop-Type C-Q}
For the Type~C solutions, $\mathcal Q$ is the union of
$\{z\in\mathrm{i}\mathbb R\cap\mathcal S:I(z)\in\mathbb C\}$ and the following {\it additional components}.
\begin{itemize}
 \item[] \textbf{Case~1.} If $I_->0$ and $q=0$, the two vertical segments
 $(\pm\omega_1/2+\mathrm{i}\mathbb R)\cap\mathcal S$.
 \item[] \textbf{Case~2.} If $I_->0$ and $q\neq0$, two {\it additional components} from
 \lm{$z(\Lambda^{(1)})$ and $z(\Lambda^{(2)})$ to the horizontal boundary containing
 $z_\star$.}
 \item[] \textbf{Case~3.} If $I_-\leq0$, one {\it additional component} joining $z(\Lambda^{(1)})$ to $z(\Lambda^{(2)})$
 and meeting $\mathrm{i}\mathbb R\cap\mathcal S$ only at $w_C$.
\end{itemize}
\end{prop}
\begin{proof}
As in the Type~B case, it suffices to consider the right half of $\mathcal S$.
Lemma~\ref{Lemma-TypeC-boundary} gives the boundary intersections.
At the omitted upper vertices, $\operatorname{Re}(I)\neq0$ if $q\neq0$.
If $q=0$, then $I'=e_1/2-\eta<0$ and the local level curve is the vertical boundary.
The expansion \eqref{Eq-I-TypeA-pole-expansion} excludes {\it additional components} approaching the poles.
By Lemma~\ref{Lemma-TypeC-Iprime-imaginary}, $I'\neq0$ in the interior of the right half of $\mathcal S$,
so {\it additional components} cannot intersect there.
\par\noindent\textbf{Case~1.} If $I_->0$ and $q=0$, both vertical sides are contained in $\mathcal Q$.
There are no other boundary intersections off the imaginary axis,
and no {\it additional component} meets the imaginary axis.
Thus these two sides are the only {\it additional components}.
\par\noindent\textbf{Case~2.} If $I_->0$ and $q\neq0$, no {\it additional component} meets the imaginary axis.
The component through the midpoint of the right boundary must therefore join
the zero of $\operatorname{Re}(I)$ on the horizontal boundary containing $z_\star$.
\par\noindent\textbf{Case~3.} If $I_-<0$, one {\it additional component} passes through the simple zero $w_C$ of $I'$.
Its portion in the right half of $\mathcal S$ must join the midpoint of the right boundary.
If $I_-=0$, the expansion at $w_C$, with $I'''(w_C)<0$ by \eqref{Eq-TypeC-axis-double-zero},
gives one {\it additional component} entering the interior on each side of the imaginary axis,
so the same conclusion holds.
Reflection in the imaginary axis gives the components in the left half of $\mathcal S$ and completes the proof.
\end{proof}

\begin{figure}[!htbp]
		\centering
		\begin{subfigure}[b]{0.32\linewidth}
			\includegraphics[width=\linewidth]{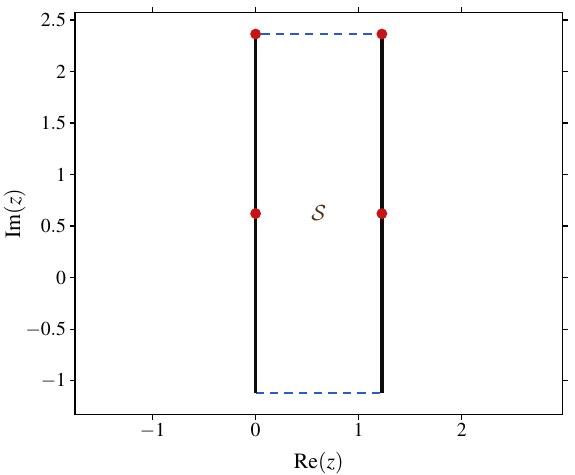}
			\caption{$\overline{\mathcal Q}$.}\label{fig:Lax-A-Q}
		\end{subfigure}
		\begin{subfigure}[b]{0.32\linewidth}
			\includegraphics[width=\linewidth]{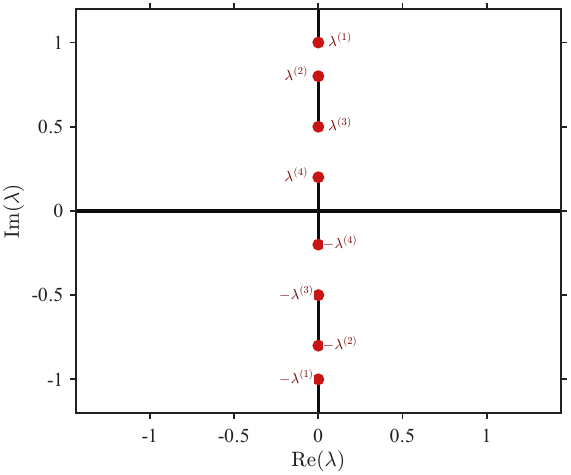}
			\caption{$\Sigma_{\mathrm L}$.}\label{fig:Lax-A-L}
		\end{subfigure}
		\begin{subfigure}[b]{0.32\linewidth}
			\includegraphics[width=\linewidth]{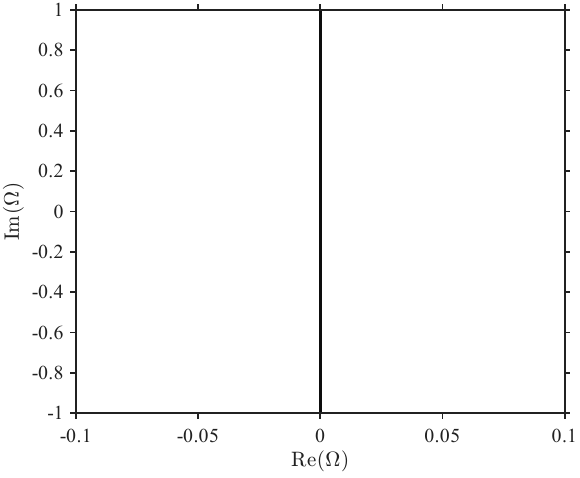}
			\caption{$\Sigma$.}\label{fig:Lax-A-Sigma}
		\end{subfigure}
		\caption{Spectral configuration for Type~A with
$(a,b,c,d)=(1,0.8,0.5,0.2)$. Here $\Sigma\subseteq\mathrm{i}\mathbb R$.}
		\label{fig:Lax-TypeA}
	\end{figure}

\begin{figure}[!htbp]
		\centering
		\begin{subfigure}[b]{0.32\linewidth}
			\includegraphics[width=\linewidth]{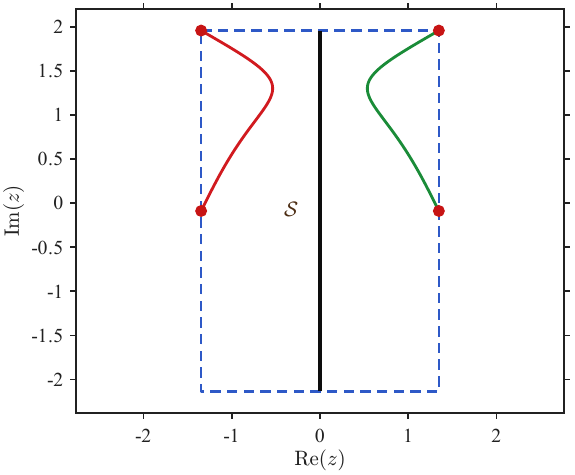}
			\caption{$\overline{\mathcal Q}$.}\label{fig:Lax-B-none-Q}
		\end{subfigure}
		\begin{subfigure}[b]{0.32\linewidth}
			\includegraphics[width=\linewidth]{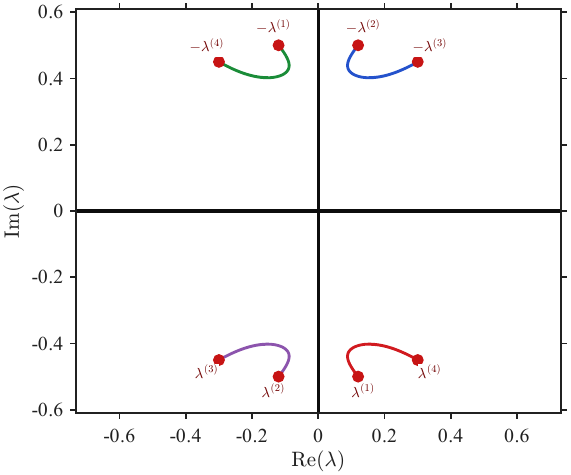}
			\caption{$\Sigma_{\mathrm L}$.}\label{fig:Lax-B-none-L}
		\end{subfigure}
		\begin{subfigure}[b]{0.32\linewidth}
			\includegraphics[width=\linewidth]{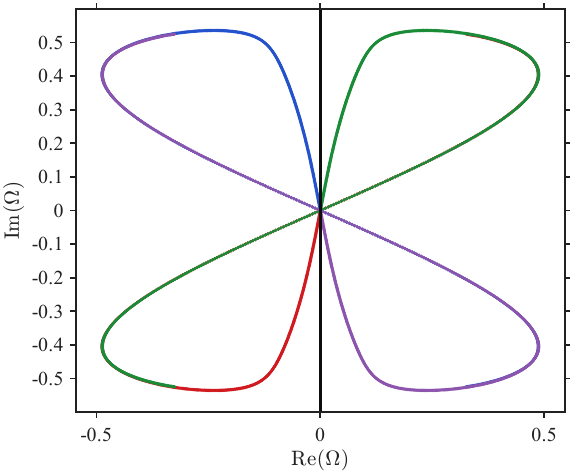}
			\caption{$\Sigma$.}\label{fig:Lax-B-none-Sigma}
		\end{subfigure}
		\caption{Spectral configuration for Type~B solutions with
$(a,b,c,d)=(0.12,0.5,0.3,0.45)$. Here $\tau>0$.}
		\label{fig:Lax-TypeB-none}
	\end{figure}

\begin{figure}[!htbp]
		\centering
		\begin{subfigure}[b]{0.32\linewidth}
			\includegraphics[width=\linewidth]{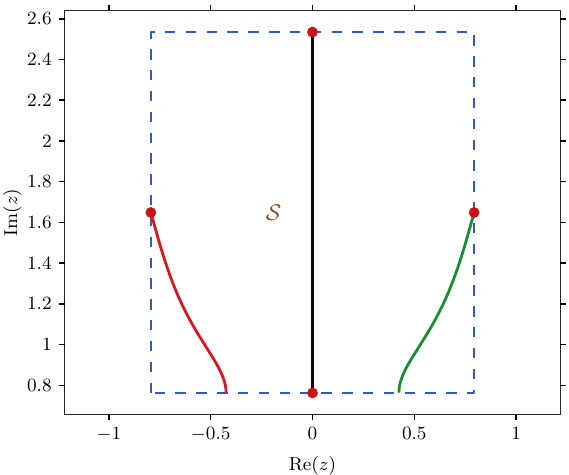}
			\caption{$\overline{\mathcal Q}$.}\label{fig:Lax-C-gap-Q}
		\end{subfigure}
		\begin{subfigure}[b]{0.32\linewidth}
			\includegraphics[width=\linewidth]{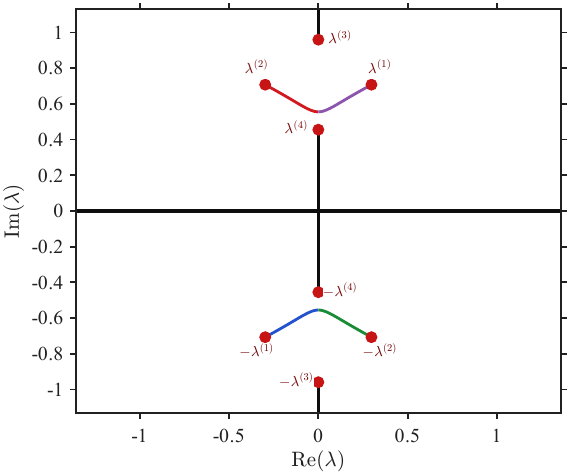}
			\caption{$\Sigma_{\mathrm L}$.}\label{fig:Lax-C-gap-L}
		\end{subfigure}
		\begin{subfigure}[b]{0.32\linewidth}
			\includegraphics[width=\linewidth]{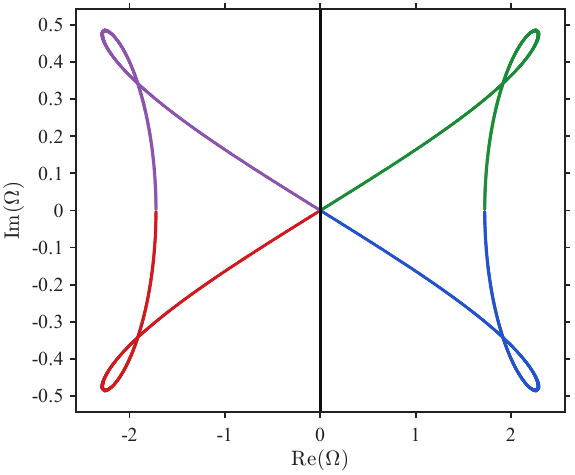}
			\caption{$\Sigma$.}\label{fig:Lax-C-gap-Sigma}
		\end{subfigure}
		\caption{Spectral configuration for Type~C solutions with
$(a,b,c,d)\approx(0.3,0.71,0.96,0.46)$. Here $-c^2<\Lambda_*<-d^2$.}
		\label{fig:Lax-TypeC-gap}
	\end{figure}

\begin{figure}[p]
 \centering
 \includegraphics[width=\linewidth,height=.39\textheight,keepaspectratio]{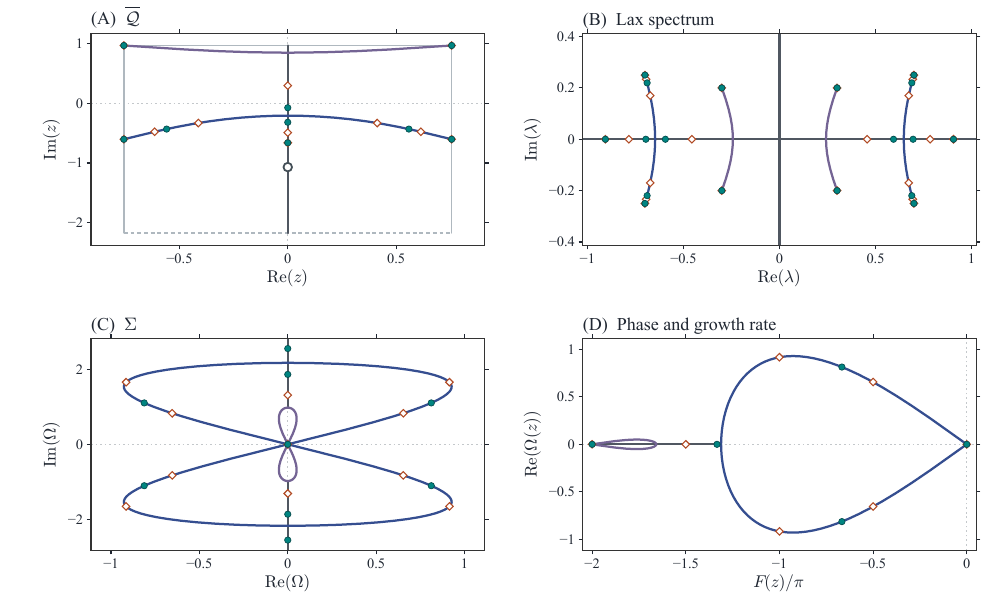}
 \caption{Type~B solution with $(a,b,c,d)=(0.3,0.2,0.7,0.25)$ and $\tau<0$.
 Panel~(A) shows $\overline{\mathcal Q}$, with the pole of $I(z)$ circled on the imaginary axis.
 In~(B), the nonreal bands of the Lax spectrum $\Sigma_{\rm L}$ meet the real axis
 at $\pm\sqrt{\Lambda_-}$ and $\pm\sqrt{\Lambda_+}$.
 Panel~(C) shows the stability spectrum $\Sigma$, and (D) plots
 $\operatorname{Re}(\Omega(z))$ against $F(z)/\pi$.
 Green dots ($P=3$) and open diamonds ($P=4$) mark the modes satisfying $m^P(z)=1$
 in the phase interval shown in~(D). Both periods admit modes with positive growth.}
 \label{fig:Lax-TypeB-rr}

 \vspace{1em}
 \captionsetup{type=figure}
 \includegraphics[width=\linewidth,height=.39\textheight,keepaspectratio]{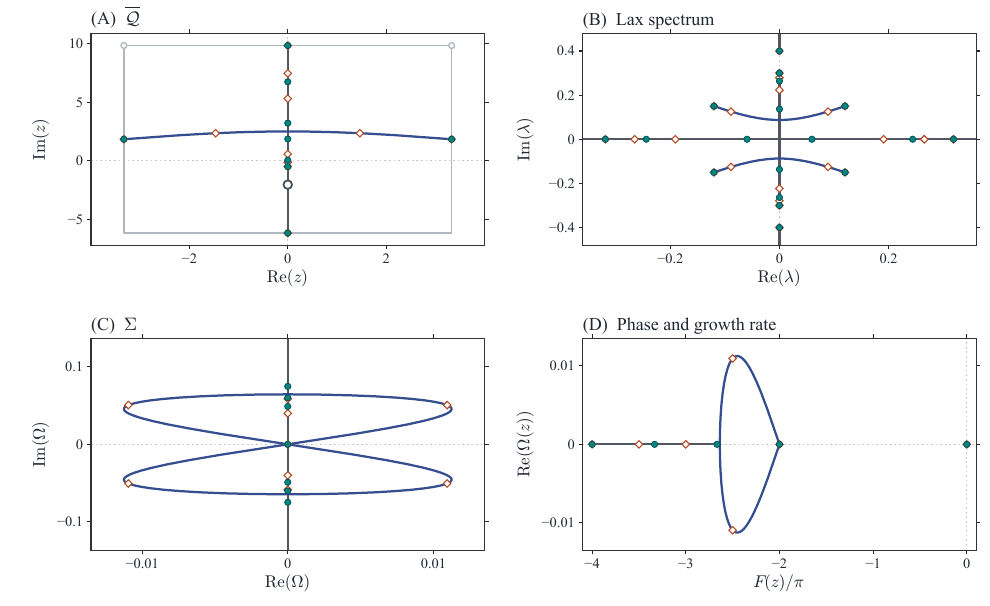}
 \caption{Type~C solution with $(a,b,c,d)=(0.12,0.15,0.4,0.3)$ and $I_-<0$.
 Panel~(A) shows $\overline{\mathcal Q}$, with the pole of $I(z)$ circled on the imaginary axis.
 In~(B), the nonreal bands of the Lax spectrum $\Sigma_{\rm L}$ meet the inner imaginary
 band at $\pm\mathrm i\sqrt{-\Lambda_*}$.
 Panel~(C) shows the stability spectrum $\Sigma$, and (D) plots
 $\operatorname{Re}(\Omega(z))$ against $F(z)/\pi$.
 Green dots ($P=3$) and open diamonds ($P=4$) mark the modes satisfying $m^P(z)=1$
 in the phase interval shown in~(D). The solution is stable for $P=3$ and unstable for $P=4$.}
 \label{fig:Lax-TypeC-inner}
\end{figure}

	The classification of $\mathcal Q$ now gives the points where the off-axis bands of the Lax spectrum
	$\Sigma_{\mathrm L}$ meet the coordinate axes in the $\lambda$-plane. For example, for Type~B solutions with $\tau<0$, define
	\begin{equation*}
		\Lambda_{\pm}
		:=
		\frac{s_1}{4}
		\pm
		\sqrt{-\frac{\tau}{8}},
		\quad \Lambda_-<\Lambda_+.
	\end{equation*}
	By \eqref{Eq-TypeB-minimum}, these are precisely the two values of
	$\Lambda$ at which the off-axis bands meet a coordinate axis.  Since
	$\lambda^2=\Lambda$, a positive value gives a real-axis intersection and a
	negative value gives an imaginary-axis intersection.  Hence
	$0<\Lambda_-<\Lambda_+$, $\Lambda_-<0<\Lambda_+$, and
	$\Lambda_-<\Lambda_+<0$ give the real--real, real--imaginary, and
	imaginary--imaginary configurations, respectively, whereas
	$\tau>0$ gives no coordinate-axis intersection. At $\tau=0$, the two values coalesce at $s_1/4$.
A zero value of $\Lambda$ gives an intersection at $\lambda=0$. 
	Figures~\ref{fig:Lax-TypeA}--\ref{fig:Lax-TypeC-gap}
	display one representative configuration for each solution type. Panels~(A)--(C) show
	$\overline{\mathcal Q}$ in the $z$-plane, the Lax spectrum $\Sigma_{\mathrm L}$ in the
	$\lambda$-plane, and the stability spectrum $\Sigma$ in the $\Omega$-plane, respectively.
	Figures~\ref{fig:Lax-TypeB-rr} and \ref{fig:Lax-TypeC-inner}
	compare the Type~B and Type~C examples for $P=3$ and $P=4$.
	Panel~(D) plots $\operatorname{Re}(\Omega(z))$ against $F(z)/\pi$. The phase uses the normalization in \eqref{Eq-Floquet-phase-I}.
	Within the displayed phase interval, $m^P(z)=1$ selects the points with
	$F(z)/\pi=2j/P$, $j\in\mathbb Z$. Panels~(B) and~(C) show the corresponding
	values in the $\lambda$- and $\Omega$-planes.

	\subsection{The structure of $\mathrm{Re}(\Omega(\Lambda))=0$}\label{sec:W}
	
To find the purely imaginary temporal exponents on $\mathcal Q$, we will
intersect $\Lambda(\mathcal Q)$ with $\mathcal W$.
We now describe $\mathcal W$ for Types~B and~C using
$\Omega^2(\Lambda)=256\tilde{\mathscr P}(\Lambda)$ from
\eqref{Eq-elliptic-quotient-polynomial}.
	By \eqref{Eq-parameterization-lambda-y}
	and \eqref{Eq-linearized-system}, we have
	\begin{equation}\label{Eq-Omega-symmetry}
		\Lambda(z)=\Lambda^*(-z^*),
		\quad
		\Omega(z)=-\Omega^*(-z^*).
	\end{equation}
    On the real axis, $\operatorname{Re}(\Omega)=0$ exactly when
$\tilde{\mathscr P}(\Lambda)\leq0$. By symmetry, it remains to classify
	\begin{equation*}
		\mathcal W
		:=
		\left\{
		\Lambda=\Lambda_r+\mathrm{i}\Lambda_i\in\mathbb C
		\;\middle|\;
		\Lambda_i>0,\quad
		\operatorname{Re}(\Omega(\Lambda))=0
		\right\}.
	\end{equation*}
Since $\operatorname{Re}(\Omega)=0$ exactly when $\Omega^2\in(-\infty,0]$,
we expand the imaginary part:
\begin{equation}\label{Eq-Omega-square-imaginary}
	\operatorname{Im}(\Omega^2(\Lambda))
	=256\Lambda_i
	\bigl(X\Lambda_i^2+N(\Lambda_r)\bigr),
\end{equation}
where
\begin{align}
	N(\Lambda_r)
	&:=\tilde{\mathscr P}'(\Lambda_r)
	=-4\Lambda_r^3+3s_1\Lambda_r^2
	-2s_2\Lambda_r+s_3,
	\label{Eq-N-definition}\\
	X&:=4\Lambda_r-s_1.
	\label{Eq-X}
\end{align}

For Type~B, the real zeros of $N$ determine where $-N(\Lambda_r)/X>0$.
Using \eqref{Eq-wp-zeta-values} and \eqref{Eq-wp}, its discriminant is
\begin{equation}\label{Eq-discriminant-N}
	\Delta_N:=-\frac{27}{16}
	\left(4\wp^3-\wp'^{\,2}\right)
	=-\frac{27}{16}(g_2\wp+g_3).
\end{equation}
For $\Delta_N\geq0$, write the real zeros as
$\Lambda_{r_1}\leq\Lambda_{r_2}\leq\Lambda_{r_3}$, counting multiplicities.
The inequalities are strict when $\Delta_N>0$.
For $\Delta_N<0$, denote the unique real zero by $\Lambda_{r_1}$.
The {\it valid region} of a parameterization consists of the values of its parameter that give points of $\mathcal W$.

	\begin{prop}\label{Prop-Re-Omega-B}
		For the Type~B solutions with $q\leq0$ and $\varepsilon\in\{0,1\}$, the set $\mathcal W$ is characterized as follows.
		\begin{itemize}
			\item[] \textbf{Case~1 (B1).}
			If $q=0$, then
			\begin{equation*}
				\mathcal W
				=\bigl\{a^2-b^2+\mathrm{i}\Lambda_i
				\bigm|\Lambda_i\in(0,2ab]\cup[2cd,\infty)\bigr\}.
			\end{equation*}

			\item[] \textbf{Case~2 (B2).}
			If $q<0$ and $\varepsilon=0$, then
	\begin{equation}\label{Eq-TypeB-W-parameterization}
\begin{aligned}
 \mathcal W
 ={}&\bigl\{s_1/4+\mathrm i\Lambda_i\bigm|\Lambda_i>0\bigr\}\cup
 \left\{\Lambda_r+\mathrm i\sqrt{-\frac{N(\Lambda_r)}{X}}\,\middle|\,
 \begin{aligned}
 &a^2-b^2\leq\Lambda_r\leq c^2-d^2,\\[-2pt]
 &-N(\Lambda_r)/X>0
 \end{aligned}\right\}.
\end{aligned}
\end{equation}
			The {\it valid regions} for $\Lambda_r$ on the non-vertical components are
			\begin{itemize}
				\item[-] \textbf{B2-1:} If $\Delta_N>0$, then
			$
					\Lambda_r\in
					[a^2-b^2,\Lambda_{r_1})
					\cup(\Lambda_{r_3},c^2-d^2].
			$
				\item[-] \textbf{B2-2:} If $\Delta_N=0$, then
			$
					\Lambda_r\in
					[a^2-b^2,s_1/4)
					\cup(s_1/4,c^2-d^2].
			$
				\item[-] \textbf{B2-3:} If $\Delta_N<0$, then
			$
					\Lambda_r\in[a^2-b^2,c^2-d^2].
			$
			At $\Lambda_r=s_1/4$, the non-vertical component has $\Lambda_i=\sqrt{3\wp}/4$.
			\end{itemize}

			\item[] \textbf{Case~3 (B3).}
			If $q<0$ and $\varepsilon=1$, then $\mathcal W$ is given by
			the second set in \eqref{Eq-TypeB-W-parameterization},
			with the following {\it valid regions} for $\Lambda_r$.
			\begin{itemize}
				\item[-] \textbf{B3-1:} If $\Delta_N>0$, then
			$
					\Lambda_r\in
					[a^2-b^2,\Lambda_{r_1})
					\cup(s_1/4,\Lambda_{r_2})
					\cup(\Lambda_{r_3},c^2-d^2].
			$
				\item[-] \textbf{B3-2:} If $\Delta_N=0$, then
				$\Lambda_{r_2}=\Lambda_{r_3}$ and
			$
					\Lambda_r\in
					[a^2-b^2,\Lambda_{r_1})
					\cup(s_1/4,\Lambda_{r_2})
					\cup(\Lambda_{r_2},c^2-d^2].
			$
				\item[-] \textbf{B3-3:} If $\Delta_N<0$, then
			$
					\Lambda_r\in
					[a^2-b^2,\Lambda_{r_1})
					\cup(s_1/4,c^2-d^2].
				$
			\end{itemize}
		\end{itemize}
	\end{prop}
	
\begin{figure}[!htbp]
		\centering
		\includegraphics[width=\linewidth]{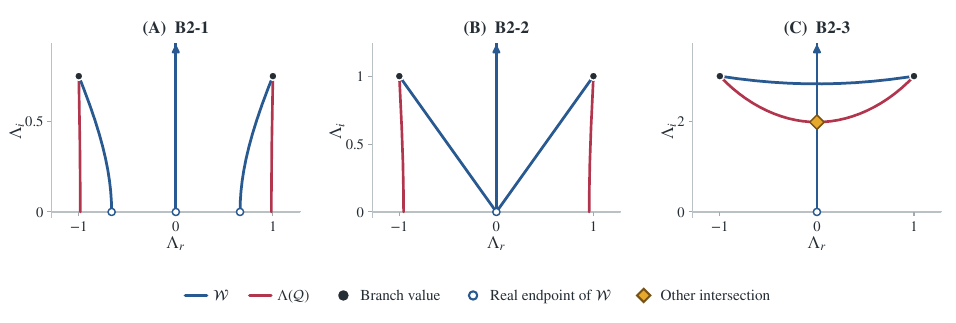}
		\caption{$\Lambda(\mathcal Q)$ and $\mathcal W$ in Subcases~\textbf{B2-1}--\textbf{B2-3}
of Proposition~\ref{Prop-Re-Omega-B}. Here $q<0$ and $\varepsilon=0$.
The sign of $\Delta_N$ is positive in (A), zero in (B), and negative in (C).
The upper-half-plane branch values are $-1+\mathrm ih$ and $1+\mathrm ih$,
with $h=3/4,1,3$ in (A)--(C), respectively.}
		\label{fig:W-TypeB}
	\end{figure}

\begin{figure}[!htbp]
		\centering
		\includegraphics[width=\linewidth]{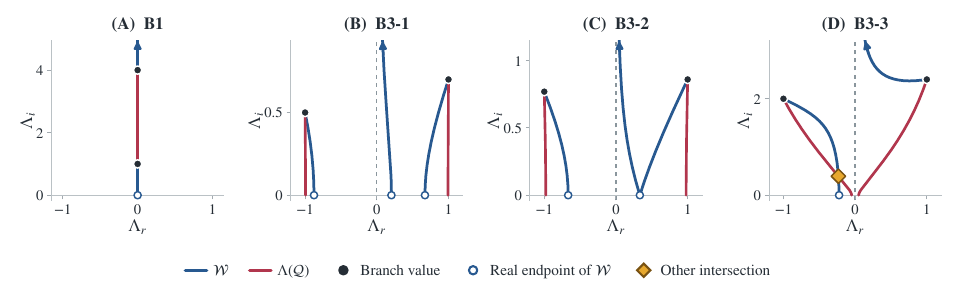}
		\caption{$\Lambda(\mathcal Q)$ and $\mathcal W$ in Case~\textbf{B1} and Subcases~\textbf{B3-1}--\textbf{B3-3}
of Proposition~\ref{Prop-Re-Omega-B}. Here $q=0$ in (A) and $q<0$, $\varepsilon=1$ in (B)--(D).
The upper-half-plane branch values are $\mathrm i$ and $4\mathrm i$ in (A).
In (B)--(D) they are $-1+\mathrm ih_1$ and $1+\mathrm ih_2$, with
$(h_1,h_2)=(1/2,7/10),(4/\sqrt{27},\sqrt{20/27}),(2,12/5)$, respectively.}
		\label{fig:W-TypeB-general}
	\end{figure}

	\begin{proof}
The Type~B branch values \eqref{Eq-B-lambda} give
\begin{equation}\label{Eq-Omega-square-type B}
 \Omega^2(\Lambda)=-256
 \bigl((\Lambda-a^2+b^2)^2+4a^2b^2\bigr)
 \bigl((\Lambda-c^2+d^2)^2+4c^2d^2\bigr).
\end{equation}
For $X\neq0$, substitution of $\Lambda_i^2=-N(\Lambda_r)/X$ yields
\begin{equation}\label{Eq-TypeB-Omega-factorization}
 \Omega^2=\frac{4(X^2-4q^2)}{X^2}
 \bigl(X^2+16(ab+cd)^2\bigr)\bigl(X^2+16(ab-cd)^2\bigr).
\end{equation}
The last two factors are positive, so $\Omega^2\leq0$ is equivalent to
$a^2-b^2\leq\Lambda_r\leq c^2-d^2$.
Differentiating the product in \eqref{Eq-Omega-square-type B} gives $N>0$
to the left of this interval and $N<0$ to its right; for $q<0$, the
endpoint signs are also strict, so all real zeros lie inside.
The fixed values \eqref{Eq-wp-zeta-values} give
\begin{equation}\label{Eq-N-X-Weierstrass}
 N\left(\frac{X+s_1}{4}\right)
 =-\frac{X^3+3\wp X-\mathrm i\wp'}{16},
\end{equation}
while substitution of the Type~B branch values gives
\begin{equation}\label{Eq-TypeB-wp-branch-data}
 3\wp=-4q^2+32(a^2b^2+c^2d^2),\qquad
 \mathrm i\wp'=64q(c^2d^2-a^2b^2).
\end{equation}
\par\noindent\textbf{Case~1 (B1).} If $q=0$, the factorization forces $X=0$.
On this line, \eqref{Eq-Omega-square-type B} gives
$(\Lambda_i^2-4a^2b^2)(\Lambda_i^2-4c^2d^2)\geq0$, proving \textbf{B1}.
\par\noindent\textbf{Case~2 (B2).} Here $ab=cd$ and $\wp'=0$.
At $X=0$, the two factors in \eqref{Eq-Omega-square-type B} are nonzero
complex conjugates, so the vertical half-line belongs to $\mathcal W$.
For $X\neq0$, we have $-N/X=(X^2+3\wp)/16$ and
$\operatorname{sgn}\Delta_N=-\operatorname{sgn}\wp$.
Thus \textbf{B2-1} has zeros at $X=0,\pm\sqrt{-3\wp}$;
in \textbf{B2-2} the quotient is positive except at $X=0$;
in \textbf{B2-3} the polynomial $(X^2+3\wp)/16$ is positive for all $X$.
Intersecting these ranges with $[a^2-b^2,c^2-d^2]$ gives the stated {\it valid regions}.
\par\noindent\textbf{Case~3 (B3).} Differentiating
\eqref{Eq-Omega-square-type B} gives
$N(a^2-b^2)=-8a^2b^2q>0$ and
$N(s_1/4)=4q(c^2d^2-a^2b^2)<0$.
Hence $X=0$ is excluded and there is a zero in $(a^2-b^2,s_1/4)$.
For $\Delta_N\geq0$, Vieta's formulas in \eqref{Eq-N-X-Weierstrass}
give one negative and two positive zeros in $X$, counted with multiplicity.
The positive zeros are distinct in \textbf{B3-1} and coincide in \textbf{B3-2};
in \textbf{B3-3} only the negative zero remains real.
The locations of these zeros and the negative leading coefficient of $N$
give the stated {\it valid regions} by the condition $-N/X>0$.
\end{proof}
	The three geometries of $\mathcal{W}$ for Type~B solutions corresponding to
	Subcases~\textbf{B2-1}--\textbf{B2-3} are illustrated in
	Figure~\ref{fig:W-TypeB}.
	The remaining configurations in \textbf{B1} and \textbf{B3}
	are illustrated in Figure~\ref{fig:W-TypeB-general}.

The same algebraic criterion gives the {\it valid regions} for the Type~C parameterizations of $\mathcal W$.

	\begin{prop}\label{Prop-Wc}
		For the Type~C solutions, the set $\mathcal W$ is characterized as follows.
		\begin{itemize}
			\item[] \textbf{Case~1 (C1).} If $q=0$, then
			$ \mathcal{W}=	\left\{	\Lambda_r+\mathrm{i}\Lambda_i	\,\middle|\,
				\Lambda_r=a^2-b^2,
				\Lambda_i\geq2ab	\right\}.
		$

			\item[] \textbf{Case~2 (C2).} If $q\neq0$, then
			\[
				\mathcal W
				=
				\left\{
				\Lambda_r+\mathrm{i}\sqrt{-\frac{N(\Lambda_r)}{X}}
				\,\middle|\,
				-N(\Lambda_r)/X>0,\ 
				(a^2-b^2-\Lambda_r)(c^2+d^2+2\Lambda_r)\geq0
				\right\}.
			\]
		\end{itemize}
	\end{prop}
	
	\begin{proof}
The Type~C branch values \eqref{Eq-C-lambda} give
\begin{equation}\label{Eq-Omega-square-type C}
 \Omega^2(\Lambda)=-256
 \bigl((\Lambda-a^2+b^2)^2+4a^2b^2\bigr)(\Lambda+c^2)(\Lambda+d^2).
\end{equation}
For $X\neq0$, substituting $\Lambda_i^2=-N(\Lambda_r)/X$ yields
\begin{equation}\label{Eq-TypeC-Omega-factorization}
 \Omega^2=\frac{4(X^2-4q^2)}{X^2}
 \Bigl(\bigl(X^2+16a^2b^2-(c^2-d^2)^2\bigr)^2
 +64a^2b^2(c^2-d^2)^2\Bigr).
\end{equation}
The last factor is positive, so $\Omega^2\leq0$ is equivalent to
$(a^2-b^2-\Lambda_r)(c^2+d^2+2\Lambda_r)\geq0$.
\par\noindent\textbf{Case~1 (C1).} If $q=0$, this forces $X=0$.
There \eqref{Eq-Omega-square-type C} reduces to
$\Omega^2=256(4a^2b^2-\Lambda_i^2)(\Lambda_i^2+(c^2-d^2)^2/4)$,
which is nonpositive exactly when $\Lambda_i\geq2ab$.
\par\noindent\textbf{Case~2 (C2).} If $q\neq0$, differentiating
\eqref{Eq-Omega-square-type C} gives
$N(s_1/4)=-q\bigl((c^2-d^2)^2+16a^2b^2\bigr)/4\neq0$.
Thus $X=0$ is excluded, and the preceding factorization gives the stated set.
\end{proof}
	
\begin{figure}[!htbp]
		\centering
		\includegraphics[width=\linewidth]{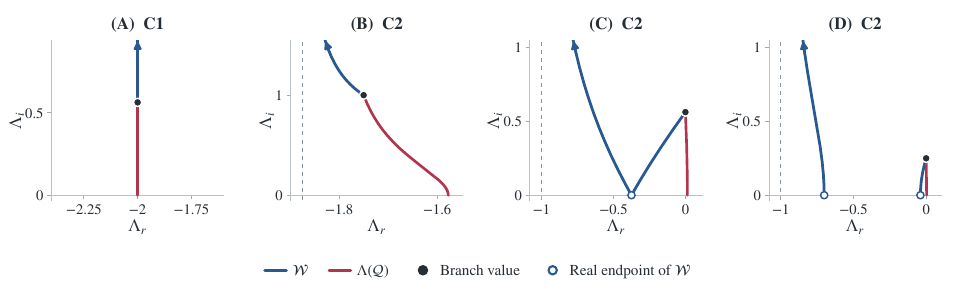}
		\caption{$\Lambda(\mathcal Q)$ and $\mathcal W$ in Cases~\textbf{C1} and \textbf{C2}
of Proposition~\ref{Prop-Wc},
with $c^2=45/16$ and $d^2=19/16$. In (A)--(D), the upper-half-plane branch value
has coordinates $(a^2-b^2,2ab)=(-2,9/16),(-7/4,1),(0,9/16),(0,1/4)$, respectively.}
		\label{fig:W-TypeC}
	\end{figure}

	The configurations of $\mathcal W$ for Type~C solutions in
	Proposition~\ref{Prop-Wc} are illustrated in Figure~\ref{fig:W-TypeC}.
	
	\section{$P$-subharmonic stability of elliptic function solutions}\label{sec:P-subharmonic stability}
In this section,
we prove spectral stability for Type~A and derive the $P$-subharmonic
stability criteria for Types~B and~C. The geometry of the level sets and
the Floquet phase determine whether growing modes occur at a given
perturbation period.
Subsection~5.1 establishes Floquet phase monotonicity and proves Type~A
stability. Subsection~5.2 counts the nontrivial intersections and estimates
the Floquet phases to obtain the Type~B criterion. Subsection~5.3 proves
level-set separation for Type~C and uses the endpoint phases to obtain
its stability criterion.

	\subsection{Spectral stability of Type A solutions}
	We begin with a phase monotonicity property common to all three types.
It will convert the geometry of the {\it additional components} of $\mathcal Q$
into interval bounds for the admissible Floquet phases in the Type~B and Type~C analyses.
		\begin{lemma}\label{lem-monotonicity}
		On each regular {\it additional component} of $\mathcal Q\cap(\mathcal S\setminus\mathrm{i}\mathbb R)$, the function $F(z)$ is strictly monotone.
	\end{lemma}
	\begin{proof}
		By the Cauchy--Riemann equations,
		$\nabla\operatorname{Im}(I(z))=(\operatorname{Im}(I'(z)),\operatorname{Re}(I'(z)))$
		is tangent to $\operatorname{Re}(I(z))=0$. Equation~\eqref{Eq-Floquet-phase-I}
		gives the derivative in this direction as
		$
		\nabla F\cdot\nabla\operatorname{Im}(I(z))
		=4\omega_1|I'(z)|^2>0.
		$

	\end{proof}
	Type~A stability follows directly from the geometry of $\mathcal Q$.
	
	\begin{delayedproof}{Thm-TypeA-spectrally-stable}
Proposition~\ref{Prop-TypeA-Q} places $\mathcal Q$ on $z_r=0,\omega_1$.
Since $\kappa,\rho\in\mathrm i\mathbb R$, the two $\wp$ terms in
\eqref{Eq-parameterization-lambda-y} are real there. Thus $\Omega=-16Y\in\mathrm i\mathbb R$
on $\mathcal Q$. For each positive integer $P$, the zeros of $m^P-1$ away from the poles
of $I$ form a countable set, since $m$ is nonconstant. On a vertical segment in $\mathcal Q$,
$\Omega$ varies continuously and nontrivially, so $\Sigma$ is uncountable.
Thus \eqref{Eq-overview-spectra} gives $\Sigma_P\subsetneq\Sigma\subseteq\mathrm i\mathbb R$.
\hfill $\square$
\end{delayedproof}

	\subsection{P-subharmonic stability of Type B solutions}
The geometry of $\mathcal Q$ shows that Type~B solutions are spectrally
unstable, so we turn to their stability under $P$-subharmonic perturbations.
We first count the nontrivial intersections of $\Lambda(\mathcal Q)$ with
$\mathcal W$, using derivatives of $\operatorname{Re}(I(\Lambda))$ and endpoint values.
The Floquet phases at these intersections and the endpoints of the {\it additional
components} then determine which perturbation periods are stable.

	\subsubsection{\texorpdfstring{Monotonicity of $\operatorname{Re}(I(\Lambda))$ along $\mathcal W$}{Monotonicity of Re(I(Lambda)) along W}}
	By the conjugation symmetries \eqref{Eq-I-symmetry} and \eqref{Eq-Omega-symmetry}, it suffices to count the upper-half-plane intersections in
	\begin{equation}\label{Eq-O}
		\mathcal I
		:=
		\left\{
		\Lambda\in\mathbb C
		\,\middle|\,
		\operatorname{Im}(\Lambda)>0,\ 
		\operatorname{Re}(I(\Lambda))=\operatorname{Re}(\Omega(\Lambda))=0,\ 
		\Omega(\Lambda)\neq0
		\right\}.
	\end{equation}
	Proposition~\ref{Prop-Re-Omega-B} gives the {\it valid regions} for the parameters $\Lambda_i$ and $\Lambda_r$ on the vertical and non-vertical components of $\mathcal W$, respectively. Away from the branch values, choose the sheet with $\Omega_i>0$. On a vertical component, \eqref{Eq-TypeB-minimum} and $\Lambda'(z)=-\Omega(z)/4$ from \eqref{Eq-parameterization-lambda-y} give
	\begin{equation}\label{Eq-I-derivative-mui}
		\frac{\partial\operatorname{Re}(I(\Lambda))}{\partial\Lambda_i}
		=-\frac{4}{\Omega_i}
		\Bigl(8\Bigl(\Lambda_r-\frac{s_1}{4}\Bigr)^2
		-8\Lambda_i^2+\tau\Bigr).
	\end{equation}
	On each non-vertical component of $\mathcal W$ given by
	\eqref{Eq-TypeB-W-parameterization}, $\Lambda_i>0$ is a function of
	$\Lambda_r$. Applying the chain rule, we find
	\begin{equation}\label{Eq-I-derivative-mu-realpart}
		\begin{aligned}
			\frac{\mathrm{d}\mathrm{Re}(I(\Lambda))}{\mathrm{d}\Lambda_r}
			=\frac{\partial\mathrm{Re}(I(\Lambda))}{\partial\Lambda_r}
			+\frac{\partial\mathrm{Re}(I(\Lambda))}{\partial\Lambda_i}
			\frac{\partial\Lambda_i}{\partial\Lambda_r}=
			\mathrm{Re}\left(\frac{\mathrm{d}I(\Lambda)}{\mathrm{d}\Lambda}\right)
			-\mathrm{Im}\left(\frac{\mathrm{d}I(\Lambda)}{\mathrm{d}\Lambda}\right)
			\frac{\partial\Lambda_i}{\partial\Lambda_r}=\frac{H(X)}{3\omega_1\Lambda_i\Omega_iX^3},
		\end{aligned}
	\end{equation}
	where \eqref{Eq-TypeB-minimum} and \eqref{Eq-N-X-Weierstrass} give the polynomial
	\begin{equation}\label{Eq-HX}
		\begin{aligned}
			H(X)
			=
			3\omega_1
			\Big(
			-X^6
			+(\eta-2\wp)X^4
			+\frac{\mathrm{i}}{2}\wp'X^3
			+\frac{\mathrm{i}}{2}(\eta+\wp)\wp'X
			-\frac14(\mathrm{i}\wp')^2
			\Big).
		\end{aligned}
	\end{equation}

	\subsubsection{\texorpdfstring{Intersections for $\tau>0$}{Intersections for tau > 0}}

	For $\tau>0$, we count the intersections on the components of $\mathcal W$ given in Proposition~\ref{Prop-Re-Omega-B}.

	\begin{prop}\label{Prop-Type B-tau geq 0-intersection}
		For Type~B solutions with $\tau>0$, the following statements hold.
		\begin{itemize}
			\item[] \textbf{Case~1.} If \(q=0\), then \(\mathcal I\) is empty.
			\item[] \textbf{Case~2.} If \(q<0\) and \(\varepsilon=0\), then \(\mathcal I\) contains exactly one element.
			\item[] \textbf{Case~3.} If \(q<0\) and \(\varepsilon=1\), then
			\(\mathcal I\) contains exactly one element if and only if
			\(S(2ab)>0\), and is empty otherwise, where $S$ is the polynomial in
			\eqref{Eq-S-polynomial}.
		\end{itemize}
	\end{prop}
	
	\begin{proof}
The quadratic factor in \eqref{Eq-I-derivative-mui} controls the vertical derivative. For non-vertical components, we count the zeros of $H$ by Descartes' rule of signs. Equation~\eqref{Eq-TypeB-wp-branch-data} gives $\operatorname{sgn}(\mathrm i\wp')=-\varepsilon$.
Using $\wp\geq e_2$ from \eqref{Eq-wp-real-value-ranges} and the bound \eqref{Eq-Weierstrass-ineq-TypeB}, we obtain
\begin{equation}\label{Eq-TypeB-eta-wp-positive}
	\eta+\wp\geq\eta+e_2
	>\sqrt{(e_1-e_2)(e_1-e_3)}-(e_1-e_2)>0.
\end{equation}
Moreover, $\tau=\wp/2-\eta$ and \eqref{Eq-TypeB-eta-wp-positive} imply
\begin{equation}\label{Eq-inequalities}
	\eta-2\wp=-\tau-\frac{3\wp}{2}<-2\tau.
\end{equation}
Thus all coefficient signs of $H$ are determined when $\tau\geq0$.
For $\tau<0$, only the sign of $\eta-2\wp$ remains undetermined.

Since $\eta+\wp>0$ and $\tau>0$, we have $\wp>0$, and
\eqref{Eq-discriminant-N} gives $\Delta_N<0$.
		Thus only \textbf{B1}, \textbf{B2-3}, and \textbf{B3-3} in
		Proposition~\ref{Prop-Re-Omega-B} can occur.
		
		\par\noindent\textbf{Case~1.} Suppose that $q=0$.
		By Proposition~\ref{Prop-TypeB-Q}, the {\it additional components} of $\mathcal{Q}$ are
		$(\pm\omega_1/2+\mathrm i\mathbb R)\cap\mathcal S$. Since $\wp=e_1$ by \eqref{Eq-ei-wp},
		$\rho\equiv\kappa+\omega_1$ modulo periods.
		By \eqref{Eq-kappa-rho-reality} and periodicity, $\wp(z+\rho)=\wp(z+\kappa+\omega_1)=\wp^*(z+\kappa)$
		and therefore \eqref{Eq-parameterization-lambda-y} gives $\Omega(z)\in\mathbb R$
		on $(\pm\omega_1/2+\mathrm i\mathbb R)\cap\mathcal S$, with
		$\Omega(z)=0$ only at $z(\Lambda^{(j)})$, $j=1,2,3,4$. Since $\Lambda(z)$ is real when
		$z\in\mathcal Q\cap\mathrm i\mathbb R$, we obtain $\mathcal I=\varnothing$.
		
		\par\noindent\textbf{Case~2.} Suppose that $q<0$ and $\varepsilon=0$.
	This is \textbf{Case B2-3} in
		Proposition~\ref{Prop-Re-Omega-B}.
		The function $\operatorname{Re}(I(s_1/4+\mathrm i\Lambda_i))$ tends
		to zero as $\Lambda_i\to0^+$. By \eqref{Eq-I-derivative-mui}, it
		decreases strictly for $0<\Lambda_i<\sqrt{\tau/8}$ and increases
		strictly for $\Lambda_i>\sqrt{\tau/8}$.
		Moreover, \eqref{Eq-Omega-square-type B} and
		\eqref{Eq-I-derivative-mui} give
		$\Omega_i=16\Lambda_i^2+\mathcal O(1)$ and
		$\mathrm \partial\operatorname{Re}(I(\Lambda))/\mathrm \partial\Lambda_i
		=2+\mathcal O(\Lambda_i^{-2})$, hence
		$\operatorname{Re}(I(\Lambda))=2\Lambda_i+\mathcal O(1)$ as
		$\Lambda_i\to+\infty$. Hence the vertical component of $\mathcal W$ contains exactly one point of $\mathcal I$.

		Equation~\eqref{Eq-inequalities} gives $\eta-2\wp<0$, so
		\eqref{Eq-HX} gives $H(X)\leq 0$.
		By Proposition~\ref{Prop-Re-Omega-B}, the non-vertical component of
		$\mathcal W$ is given by \eqref{Eq-TypeB-W-parameterization} with the {\it valid region}
		$[a^2-b^2,c^2-d^2]$ for $\Lambda_r$. Equation~\eqref{Eq-I-derivative-mu-realpart} gives strict increase of
		$\operatorname{Re}(I(\Lambda))$ up to $\Lambda_r=s_1/4$ and strict decrease
		thereafter. Proposition~\ref{Prop-Lax-branch} gives
		$\operatorname{Re}(I(\Lambda^{(2)}))=\operatorname{Re}(I(\Lambda^{(3)}))=0$.
		Hence $\operatorname{Re}(I(\Lambda))>0$ for $a^2-b^2<\Lambda_r<c^2-d^2$, so this component contributes no element of $\mathcal I$.
		
		\par\noindent\textbf{Case~3.} Suppose that $q<0$ and $\varepsilon=1$.
		This is \textbf{Case B3-3} in
		Proposition~\ref{Prop-Re-Omega-B}.
		Equation~\eqref{Eq-TypeB-wp-branch-data} gives $\mathrm i\wp'<0$.
		Set $X_1=4\Lambda_{r_1}-s_1$, so that
		$2q<X_1<0$. The two components of $\mathcal W$ are given by
		\eqref{Eq-TypeB-W-parameterization}, with {\it valid regions} $[2q,X_1)$ and
		$(0,-2q]$ for $X$, respectively.
		By \eqref{Eq-TypeB-eta-wp-positive} and \eqref{Eq-inequalities}, all nonzero coefficients of $H(X)$ are
		negative, whereas $H(-X)$ has exactly two sign changes.
		Descartes' rule of signs therefore gives no positive real zeros
		and either zero or two negative real zeros of $H(X)$, counted with multiplicity.
		Substituting \eqref{Eq-ei-wp} and \eqref{Eq-TypeB-wp-branch-data}
		into $H$ at $X=2q$ and comparing with \eqref{Eq-S-polynomial} gives
		\begin{equation}\label{Eq-H-endpoint-left}
			H(2q) = -64q^2 S(2ab)
			.
		\end{equation}
		At any real zero $X_j$ of $N((X+s_1)/4)$,
		equation~\eqref{Eq-N-X-Weierstrass}
		gives $X_j^3+3\wp X_j=\mathrm i\wp'$. Substituting into
		\eqref{Eq-HX} yields
		\begin{equation}\label{Eq-TypeB-H-at-N-zero}
			H(X_j)=-\frac94\omega_1X_j^2
			(X_j^2+\wp)(X_j^2+2\tau).
		\end{equation}
		Since $X_1<0$ and $\mathrm i\wp'<0$, it follows from \eqref{Eq-N-X-Weierstrass} that
		$X_1^2+3\wp>0$, hence $X_1^2+\wp>0$. Together with
		$\tau>0$, the preceding equation \eqref{Eq-TypeB-H-at-N-zero} gives $H(X_1)<0$.
		The function $\operatorname{Re}(I(\Lambda(X)))$ is continuous on
		$[2q,X_1]$, with
		$\operatorname{Re}(I(\Lambda(2q)))=\operatorname{Re}(I(\Lambda(X_1)))=0$ because $\Lambda(2q)=\Lambda^{(2)}$ and $\Lambda(X_1)=\Lambda_{r_1}$.
		Since $\mathrm d\Lambda_r/\mathrm dX=1/4$ and
		$\Lambda_i,\Omega_i>0$, equation \eqref{Eq-I-derivative-mu-realpart} gives
		$\operatorname{sgn}(\mathrm d\operatorname{Re}(I(\Lambda(X)))/\mathrm dX)
		=\operatorname{sgn}(H(X)/X^3)$.
		Since $H(X_1)<0$, $\operatorname{Re}(I(\Lambda(X)))$ increases to zero at $X_1$ and is negative nearby. Its zero value at $2q$ and the mean value theorem therefore give a point in $(2q,X_1)$ where its derivative is negative, hence $H>0$. Together with $H(X)\to-\infty$ as $X\to-\infty$, $H(0)<0$, and the bound of two negative zeros, this gives exactly two simple negative zeros of $H$, the larger in $(2q,X_1)$. On $X<0$, $H$ is positive between them and negative outside.
		
		If $H(2q)<0$, both zeros lie in $(2q,X_1)$, so $\operatorname{Re}(I(\Lambda(X)))$ has a positive local maximum, a negative local minimum, and exactly one interior zero. If $H(2q)\geq0$, only the larger zero lies inside; the function decreases and then increases between zero endpoint values, so it is strictly negative inside. This includes $H(2q)=0$, when $2q$ is the smaller zero. Thus there is exactly one element of $\mathcal I$ on this component precisely when $H(2q)H(X_1)>0$, equivalently $S(2ab)>0$ by \eqref{Eq-H-endpoint-left}.
		
		For $0<X<-2q$, $H(X)<0$ gives $\mathrm d\operatorname{Re}(I(\Lambda(X)))/\mathrm dX<0$. Since $\operatorname{Re}(I(\Lambda(-2q)))=0$, this function is positive inside, and $\{\Lambda(X):0<X\leq-2q\}\cap\mathcal I=\varnothing$.
	\end{proof}
	\subsubsection{\texorpdfstring{Intersections for $\tau\leq0$}{Intersections for tau <= 0}}
	For $\tau\leq0$, the undetermined coefficient requires special care when $\varepsilon=1$, $\Delta_N<0$, and $\eta-2\wp>0$. These conditions imply $\tau<0$ by \eqref{Eq-inequalities} and give configuration \textbf{B3-3} of Proposition~\ref{Prop-Re-Omega-B}. In the interior of the right component, whose {\it valid region} for $\Lambda_r$ is $(s_1/4,c^2-d^2]$, $H$ may have two positive zeros. We must show that the resulting local minimum of $\operatorname{Re}(I)$ remains positive.
	
Without loss of generality, we set $\Omega=\mathrm i\Omega_i$ and $\Omega_i>0$ on $0<X<-2q$, the endpoint values are
	\begin{equation}\label{Eq-TypeB-right-I-endpoint-behavior}
		\operatorname{Re}(I(\Lambda(-2q)))=0,
		\quad \lim_{X\to0^+}\operatorname{Re}(I(\Lambda(X)))=+\infty,
	\end{equation}
	 As $X\to0^+$, \eqref{Eq-N-X-Weierstrass} gives $\Lambda_i\to\infty$. For this choice of $\Omega$, \eqref{Eq-Omega-square-type B} and \eqref{Eq-TypeB-minimum} give $\mathrm dI/\mathrm d\Lambda=-2\mathrm i+\mathcal O(\Lambda^{-2})$, hence $\operatorname{Re}(I)=2\Lambda_i+\mathcal O(1)$. Moreover, \eqref{Eq-HX} gives
	\begin{equation}\label{Eq-TypeB-right-HB-end-signs}
		H(0)=\frac34\omega_1\wp'^{\,2}<0,
		\quad \lim_{X\to+\infty}H(X)=-\infty.
	\end{equation}
	Substituting \eqref{Eq-ei-wp} and \eqref{Eq-TypeB-wp-branch-data} into \eqref{Eq-HX} at $X=-2q$, we obtain
	\begin{equation}\label{Eq-TypeB-right-HB-endpoint-factorization}
		\begin{aligned}
			H(-2q)
			={}&-q^2\omega_1
			\left(
			9e_1(e_1-2\eta)
			+384c^2d^2
			\bigl(\eta+e_1-32a^2b^2\bigr)
			\right)<0.
		\end{aligned}
	\end{equation}
	since $\eta+e_1-32a^2b^2=\eta-2\wp+32c^2d^2>0$ by assumption and $e_1-2\eta>0$ by \eqref{Eq-Weierstrass-ineq-TypeB}.
	By \eqref{Eq-TypeB-eta-wp-positive}, only the coefficient of $X^4$ in $H$ is positive. Descartes' rule gives zero or two positive zeros, counted with multiplicity. It therefore remains to treat two distinct zeros $0<X_-<X_+<-2q$ and prove $\operatorname{Re}(I(\Lambda(X_-)))>0$. A related configuration appears in Case~2 of Lemma~13 in \cite{DeconinckUpsal2020}.

	 Combining the identities \eqref{Eq-ei-wp}, \eqref{Eq-TypeB-Omega-factorization} with \eqref{Eq-TypeB-wp-branch-data} yields
	\begin{align}	\label{Eq-TypeB-right-Omega}
		\Omega_i^2(X)
		=
		\frac{4(4q^2-X^2)
			(X^2+\wp-e_2)(X^2+\wp-e_3)}{X^2}.
	\end{align}	
	Integrating \eqref{Eq-I-derivative-mu-realpart} from $-2q$ and using \eqref{Eq-TypeB-right-Omega} gives
	\begin{equation}\label{Eq-TypeB-right-mB-X-integral}
		\operatorname{Re}(I(\Lambda(X_-)))
		=
		\int_{-2q}^{X_-}
		\frac{H(X)}
		{24\omega_1\Lambda_i(X)X^2
			\sqrt{(4q^2-X^2)
				(X^2+\wp-e_2)(X^2+\wp-e_3)}}
		\,\mathrm{d}X.
	\end{equation}
	The substitution $\ell:=\sqrt{4q^2-X^2}$ gives
	\begin{equation}\label{Eq-TypeB-right-mB-integral}
		\mathrm{Re}(I(\Lambda(X_-)))
		=
		-\int_0^{\ell_-}
		\frac{H(X)}
		{24\omega_1\Lambda_i(X)X^3
			\sqrt{(X^2+\wp-e_2)(X^2+\wp-e_3)}}\,\mathrm{d}\ell,\quad \ell_-:=\sqrt{4q^2-X_-^2}.
	\end{equation}
At fixed $\ell$, since $H(X_-)=0$, Leibniz's rule gives
\begin{equation}\label{Eq-TypeB-right-mB-Leibniz}
	\begin{aligned}
		\partial_\wp \mathrm{Re}(I(\Lambda(X_-)))
		={}&-
		\int_0^{\ell_-}
		\partial_{\wp}\left(\frac{H(X)}
		{24\omega_1\Lambda_i(X)X^3
			\sqrt{(X^2+\wp-e_2)(X^2+\wp-e_3)}}
		\right)\,\mathrm{d}\ell.
	\end{aligned}
\end{equation}
Since $-e_1/2<e_2\leq\wp$ and $2\wp<\eta<e_1/2$, we have $-e_1/2<\wp<e_1/4$, so
$g_2-12\wp^2>g_2-3e_1^2=(e_2-e_3)^2>0$.
Differentiating \eqref{Eq-wp} gives
\begin{equation}\label{Eq-wp-value-derivative}
	-\mathrm i\partial_\wp\wp'
	=\frac{g_2-12\wp^2}{-2\mathrm i\wp'}>0.
\end{equation}
Equation~\eqref{Eq-ei-wp} then gives
\begin{equation}\label{Eq-TypeB-right-X-ell-relation}
	X^2+\wp=e_1-\ell^2.
\end{equation}
With $\ell$ and the elliptic lattice held fixed, this gives $\partial_{\wp}X=-1/(2X)$. Substituting \eqref{Eq-N-X-Weierstrass} into $\Lambda_i^2=-N(\Lambda_r)/X$ gives
\begin{align}\label{Eq-mu-i}
	16\Lambda_i^2(X)
	=
	X^2+3\wp-\frac{\mathrm i\wp'}{X}.
\end{align}
Differentiating \eqref{Eq-HX} and \eqref{Eq-mu-i} at fixed $\ell$, using \eqref{Eq-TypeB-right-X-ell-relation}, gives
\begin{equation}\label{Eq-diff-1}
	\begin{aligned}
		&\partial_\wp(16\Lambda_i^2(X))
		=2-\frac{\mathrm i\partial_\wp\wp'}{X}-\frac{\mathrm i\wp'}{2X^3}>0,\\
		&\partial_\wp\left(\frac{H(X)}{3\omega_1X^3}\right)
		=-\frac X2-\frac{\eta-2\wp}{2X}
		+\frac{\mathrm i}{2}\partial_\wp\wp'
		\left(1+\frac{\eta+\wp}{X^2}-\frac{\mathrm i\wp'}{X^3}\right)
		+\frac{\mathrm i\wp'}{2X^2}
		\left(1+\frac{\eta+\wp}{X^2}-\frac{3\mathrm i\wp'}{4X^3}\right)<0,
	\end{aligned}
\end{equation}
since $\eta-2\wp>0$, $\eta+\wp>0$ and
$-\mathrm i\wp',-\mathrm i\partial_\wp\wp'>0$. Therefore we obtain
\begin{equation}\label{Eq-TypeB-right-kernel-derivative}
	\begin{split}
		\partial_{\wp}\left(\frac{H(X)}
		{24\omega_1\Lambda_i(X)X^3
			\sqrt{(X^2+\wp-e_2)(X^2+\wp-e_3)}}
		\right)	=
		\frac{\mathscr N(X;\wp,\eta)}
		{4\sqrt{(X^2+\wp-e_2)(X^2+\wp-e_3)}
			(16\Lambda_i^2(X))^{3/2}},
	\end{split}
\end{equation}
where
	\begin{equation}\label{Eq-TypeB-right-NK}
		\begin{aligned}
			\mathscr N(X;\wp,\eta)
			:={}&
			2\partial_{\wp}
			\left(
			\frac{H(X)}{3\omega_1X^3}
			\right)
			(16\Lambda_i^2(X))-
			\frac{H(X)}{3\omega_1X^3}
			\partial_{\wp}
			(16\Lambda_i^2(X)).
		\end{aligned}
	\end{equation}

	The denominator in \eqref{Eq-TypeB-right-kernel-derivative} is positive for $0\leq\ell\leq\ell_-$, equivalently $X_-\leq X\leq-2q$. It remains to prove $\mathscr N<0$.

	\begin{lemma}\label{Lem-TypeB-right-NK-eta}
		For $X_-\leq X\leq-2q$, it holds that $X^2+\wp>0$ and
		$\partial_\eta\mathscr N(X;\wp,\eta)<0$.
	\end{lemma}

	\begin{proof}
	For $\wp\geq0$, $X_-^2+\wp>0$ is immediate. If $\wp<0$, \eqref{Eq-discriminant-N} and $\Delta_N<0$ give $-\mathrm i\wp'>2(-\wp)^{3/2}$, while \eqref{Eq-TypeB-eta-wp-positive} gives $\eta+\wp>0$. For $0<X\leq\sqrt{-\wp}$, $X^3\leq(-\wp)^{3/2}<-\mathrm i\wp'/2$, so \eqref{Eq-HX} gives
	\begin{equation*}
		\begin{aligned}
			\frac{H(X)}{3\omega_1}
			&=-X^6-3\wp X^4+\frac{\mathrm i\wp'}2X^3+\frac{\wp'^{\,2}}4
			+(\eta+\wp)X\left(X^3+\frac{\mathrm i\wp'}2\right)\\
			&<-3(-\wp)^{3/2}X^3-3\wp X^4
			=-3(-\wp)X^3(\sqrt{-\wp}-X)\leq0.
		\end{aligned}
	\end{equation*}
	Since $H(X_-)=0$, this implies $X_-^2+\wp>0$.
	Differentiating \eqref{Eq-TypeB-right-NK} in $\eta$ at fixed $X,\wp$, using \eqref{Eq-HX} and \eqref{Eq-diff-1}, gives
	\begin{equation}\label{Eq-TypeB-right-NK-eta-JB}
		\partial_\eta\mathscr N(X;\wp,\eta)
		=-\frac{16X\bigl(X^3-\mathrm i\partial_\wp\wp'X^2-\mathrm i\wp'\bigr)\Lambda_i^2(X)
			+\bigl(X^3+\mathrm i\wp'/2\bigr)
			\bigl(2X^3-\mathrm i\partial_\wp\wp'X^2-\mathrm i\wp'/2\bigr)}{X^5}.
	\end{equation}
	If $X^3\geq-\mathrm i\wp'/2$, the numerator in \eqref{Eq-TypeB-right-NK-eta-JB} is positive: its first term is positive and its second nonnegative. Otherwise, substituting \eqref{Eq-mu-i} rewrites that numerator as
	\begin{equation*}
		\left(\frac{-\mathrm i\wp'}2-X^3\right)
		\left(-\mathrm i\partial_\wp\wp'X^2-\frac{3\mathrm i\wp'}2\right)
		+3X(X^2+\wp)
		\bigl(X^3-\mathrm i\partial_\wp\wp'X^2-\mathrm i\wp'\bigr)>0,
	\end{equation*}
	so $\partial_\eta\mathscr N<0$.
	\end{proof}

	By Lemma~\ref{Lem-TypeB-right-NK-eta}, it suffices to check the sign of
	$\mathscr N$ at the lower bound for $\eta$.

	\Needspace{4\baselineskip}
	\begin{lemma}\label{Lem-TypeB-right-NK-negative}
		For $X_-\leq X\leq-2q$, it is satisfied that $\mathscr N(X;\wp,\eta)<0$.
	\end{lemma}

	\begin{proof}
	The lower bound for $\eta$ is
	\begin{equation}\label{Eq-TypeB-right-eta-boundaries}
		\eta=2\wp\quad(\wp\geq0),\qquad \eta=-\wp\quad(\wp<0).
	\end{equation}
	The Weierstrass equation \eqref{Eq-wp} gives
	$4e_1^3-g_2e_1-g_3=0$ and
	$-\wp'^{\,2}=-4\wp^3+g_2\wp+g_3$.
	Combining these identities with \eqref{Eq-ei-wp} and \eqref{Eq-wp-value-derivative} gives
	\begin{equation}\label{Eq-wp-value-identity}
		-2q^2\wp'\partial_\wp\wp'
		=(-2q)^6+3\wp(-2q)^4+\frac{\wp'^{\,2}}4.
	\end{equation}
	At these boundary values, \eqref{Eq-TypeB-right-NK} gives, in descending powers of $X$,
	\begin{align}
		\mathscr D_+
		&:=-X^6\left.\mathscr N(X;\wp,\eta)\right|_{\eta=2\wp}
		=-X^9+3\wp X^7-\mathrm i\left(\frac{\wp'}2+6\wp\partial_\wp\wp'\right)X^6
		-\frac32\wp'\partial_\wp\wp'X^5\notag\\
		&\quad-\mathrm i\left(3\wp\wp'+9\wp^2\partial_\wp\wp'\right)X^4
		-\left(\wp'^{\,2}+\frac92\wp\wp'\partial_\wp\wp'\right)X^3
		+\mathrm i\left(-9\wp^2\wp'+\frac34\wp'^{\,2}\partial_\wp\wp'\right)X^2\notag\\
		&\quad-\frac92\wp\wp'^{\,2}X+\frac{5\mathrm i}{8}\wp'^{\,3},
		\label{Eq-TypeB-right-DBplus}\\
		\mathscr D_-
		&:=-X^6\left.\mathscr N(X;\wp,\eta)\right|_{\eta=-\wp}
		=-X^9-6\wp X^7-\frac{\mathrm i\wp'}2X^6
		-\left(\frac32\wp'\partial_\wp\wp'+9\wp^2\right)X^5\notag\\
		&\quad+\frac{3\mathrm i}{2}\wp\wp'X^4
		-\left(\wp'^{\,2}+3\wp\wp'\partial_\wp\wp'\right)X^3
		+\frac{3\mathrm i}{4}\wp'^{\,2}\partial_\wp\wp'X^2
		-\frac94\wp\wp'^{\,2}X+\frac{5\mathrm i}{8}\wp'^{\,3}.
		\label{Eq-TypeB-right-DBminus}
	\end{align}
	
	For $\wp\geq0$, every term in \eqref{Eq-TypeB-right-DBplus} except $-X^9$ is nonnegative on $0<X\leq-2q$, since $-\mathrm i\wp',-\mathrm i\partial_\wp\wp'>0$. The estimate $-\mathrm i\wp'X/2-3\wp'\partial_\wp\wp'/2>(-2q)^3X$ is immediate if $-\mathrm i\wp'/2\geq(-2q)^3$; otherwise \eqref{Eq-wp-value-identity} gives
	\begin{equation*}
		\begin{aligned}
			&4q^2\left(\frac{-\mathrm i\wp'}{2}X-\frac32\wp'\partial_\wp\wp'
			-(-2q)^3X\right)=\left((-2q)^3+\frac{\mathrm i\wp'}{2}\right)
			\left(3\left((-2q)^3-\frac{\mathrm i\wp'}{2}\right)-4q^2X\right)
			+144\wp q^4>0.
		\end{aligned}
	\end{equation*}
	Keeping these terms yields
	\begin{equation*}
		\mathscr D_+\geq-X^9-\frac{\mathrm i\wp'}2X^6
		-\frac32\wp'\partial_\wp\wp'X^5
		>X^6\bigl((-2q)^3-X^3\bigr)\geq0.
	\end{equation*}
	
	For $\wp<0$, Lemma~\ref{Lem-TypeB-right-NK-eta} gives $0<-\wp<X^2\leq4q^2$, while $-\mathrm i\wp'>2(-\wp)^{3/2}$. Equations~\eqref{Eq-wp-value-derivative} and \eqref{Eq-wp-value-identity} imply $\wp>-4q^2/3$. Eliminating $\partial_\wp\wp'$ by the latter identity makes $\mathscr D_-$ a polynomial in $-\mathrm i\wp'$, whose derivative is $\mathrm i\partial_{\wp'}\mathscr D_-$. Differentiation gives
	\begin{equation}\label{Eq-TypeB-right-DBminus-derivative}
		\begin{aligned}
			32\mathrm i q^2\partial_{\wp'}\mathscr D_-
			={}&3(20q^2-3X^2)
			\left(-\mathrm i\wp'-\frac{2X^3}{3}\right)^2
			+\frac{4X^4}{3}
			\left(3\left(X^2-\frac{4q^2}{3}\right)^2+\frac{128q^4}{3}\right)\\
			&+24X(6q^2-X^2)(X^2+\wp)(-\mathrm i\wp')
			+16q^2X^2(12q^2-X^2)(4q^2+3\wp).
		\end{aligned}
	\end{equation}
	Since $0<X^2\leq4q^2$, $X^2+\wp>0$,
	$4q^2+3\wp>0$, and $-\mathrm i\wp'>0$,
	the right-hand side is strictly positive. Hence
	\begin{equation}\label{Eq-TypeB-right-DBminus-monotonicity}
		\mathrm i\partial_{\wp'}\mathscr D_->0.
	\end{equation}
	Substituting $-\mathrm i\wp'=2(-\wp)^{3/2}$ after the same elimination
	of $-\mathrm i\partial_\wp\wp'$, and omitting two nonnegative terms, gives
	\begin{equation*}
		\begin{aligned}
			&\left.\mathscr D_-\right|_{-\mathrm i\wp'=2(-\wp)^{3/2}}
			\geq\frac{X^2(X-\sqrt{-\wp})}{4q^2}
			\Bigl(3(X^2+X\sqrt{-\wp}+\wp)(4q^2-X^2)^3\\
			&\quad+(X+2\sqrt{-\wp})(2X^2-\wp)(X+\sqrt{-\wp})^2(X-\sqrt{-\wp})^3\Bigr)>0.
		\end{aligned}
	\end{equation*}
	Here the strict inequality follows from
	\(0<\sqrt{-\wp}<X\leq-2q\).
	Equation~\eqref{Eq-TypeB-right-DBminus-monotonicity} and
	$-\mathrm i\wp'>2(-\wp)^{3/2}$ give $\mathscr D_->0$.
	
	Finally, Lemma~\ref{Lem-TypeB-right-NK-eta} and $\eta>2\wp$ for $\wp\geq0$ give
	$\mathscr N(X;\wp,\eta)<\mathscr N(X;\wp,2\wp)=-\mathscr D_+/X^6<0$.
	For $\wp<0$, \eqref{Eq-TypeB-eta-wp-positive} gives $\eta>-\wp$, so the same monotonicity yields
	$\mathscr N(X;\wp,\eta)<\mathscr N(X;\wp,-\wp)=-\mathscr D_-/X^6<0$.
	\end{proof}

	By Lemma~\ref{Lem-TypeB-right-NK-negative} and
	\eqref{Eq-TypeB-right-kernel-derivative}, the integrand in
	\eqref{Eq-TypeB-right-mB-Leibniz} is negative. Therefore we obtain
	\begin{equation}\label{Eq-TypeB-right-mB-increasing}
		\partial_\wp \mathrm{Re}(I(\Lambda(X_-)))>0.
	\end{equation}
To prove positivity, we compare the local minimum with its limiting value along a family of Type~B solutions.
	\Needspace{5\baselineskip}
	\begin{prop}\label{Prop-TypeB-no-right-intersection}
		For a Type~B solution in the special parameter regime, assume that
		\(H(X)\) has two distinct positive zeros $0<X_-<X_+<-2q$. Then
		\(\operatorname{Re}(I(\Lambda(X_-)))>0\).
	\end{prop}
\begin{proof}
Fix the elliptic lattice and $s_1$. Starting at $\wp_0$, vary $\wp$ over $(\wp_b,\wp_0]$, where $\wp_b=\max\{e_2,-g_3/g_2\}$, using the positive square roots
\[
 -2q(\wp)=\sqrt{e_1-\wp},\qquad
 -\mathrm i\wp'=\sqrt{-4\wp^3+g_2\wp+g_3}>0.
\]
This gives a smooth Type~B family: the real parts are $s_1/4+q/2$ and $s_1/4-q/2$, and
\[
\begin{aligned}
64a^2b^2&=e_1+2\wp-2\sqrt{(\wp-e_2)(\wp-e_3)},\\
64c^2d^2&=e_1+2\wp+2\sqrt{(\wp-e_2)(\wp-e_3)}.
\end{aligned}
\]
Both products are positive, since $e_1+2\wp>0$ and $(e_1+2\wp)^2-4(\wp-e_2)(\wp-e_3)=(e_2-e_3)^2>0$. Thus $a,b,c,d>0$ are uniquely determined and the four branch values remain distinct, including at $\wp_b$. On the open interval, $\Delta_N<0$ and $\eta+\wp>0$ follow from \eqref{Eq-discriminant-N} and \eqref{Eq-TypeB-eta-wp-positive}, while $\eta-2\wp>0$ persists. Also $-e_1/2<\wp<\eta/2<e_1/4$, so \eqref{Eq-wp-value-derivative} keeps $-\mathrm i\partial_\wp\wp'>0$.

Choose $X_0$ between the initial zeros, with $H(X_0;\wp_0)>0$. Then $X_0(\wp)=\sqrt{X_0^2+\wp_0-\wp}$ keeps $\ell$ fixed and stays in the {\it valid region} $(0,-2q(\wp)]$ because $4q(\wp)^2-X_0(\wp)^2=e_1-\wp_0-X_0^2>0$. By \eqref{Eq-diff-1}, $H(X_0(\wp);\wp)/X_0(\wp)^3$ decreases with $\wp$, hence remains positive as $\wp$ decreases. Meanwhile \eqref{Eq-HX} gives
\[
 H(0)<0,\qquad
 \frac{H(-2q)}{3\omega_1}<(-2q)^4(\eta-e_1-\wp)<0.
\]
The intermediate value theorem and Descartes' bound therefore give exactly two simple zeros $0<X_-(\wp)<X_+(\wp)<-2q(\wp)$ throughout the interval; they vary smoothly by the implicit function theorem.

For $X_-\leq X\leq-2q$, we have $\Lambda_i>0$ and $X^2+\wp>0$, the latter by Lemma~\ref{Lem-TypeB-right-NK-eta}. The denominator in \eqref{Eq-TypeB-right-mB-integral} is consequently positive, uniformly on compact parameter subintervals. Thus differentiation under the integral and \eqref{Eq-TypeB-right-mB-increasing} apply throughout the open path. It remains to check the lower endpoint. Since $e_2+g_3/g_2=4e_2^3/g_2$, this endpoint is $-g_3/g_2$ for $e_2<0$ and $e_2$ otherwise.

If $e_2<0$, at $\wp=-g_3/g_2$ we have $-\mathrm i\wp'=2(-\wp)^{3/2}$. Equation~\eqref{Eq-HX} gives $H(\sqrt{-\wp})=0$ and $H'(\sqrt{-\wp})=9\omega_1\eta(-\wp)^{3/2}>0$. Descartes' rule therefore identifies the smaller positive zero, so $X_-\to\sqrt{g_3/g_2}$. Equation~\eqref{Eq-mu-i} gives $\Lambda_i(X_-)\to0$, hence $\Lambda(X_-)\to(s_1+\sqrt{g_3/g_2})/4\in\mathbb R$.

If $e_2\geq0$, then at $\wp=e_2$ we have $H(X)=3\omega_1X^4(\eta-2e_2-X^2)$, with $0<\eta-2e_2<e_1-e_2$ since $\eta+e_3<0$. Thus $X_-\to0$ and $X_+\to\sqrt{\eta-2e_2}$. Moreover, $H(X_-)=0$ gives
\[
 0<\frac{-\mathrm i\wp'}{2X_-}
 <\frac{(\eta-2\wp)X_-^2}{\eta+\wp}\longrightarrow0,
 \qquad
 \Lambda(X_-)\longrightarrow\frac{s_1}{4}+\frac{\mathrm i\sqrt{3e_2}}4.
\]
For $e_2=0$ this limit is real. For $e_2>0$, \eqref{Eq-Omega-square-type B} gives $\Omega_i^2=4(e_1-e_2)(e_2-e_3)>0$ there. Since $\tau=e_2/2-\eta<0$, \eqref{Eq-I-derivative-mui} makes $\operatorname{Re}(I)$ strictly increasing from zero along the vertical half-line $s_1/4+\mathrm i\mathbb R_+$.

All limiting points have finite $\Lambda$ and $\Omega^2<0$ (for the real limits, by \eqref{Eq-Omega-square-type B}). The nonsingular limiting curve and the normalization at branch-point representatives therefore give continuity of $\operatorname{Re}(I)$ at these points. Its limit is zero at the real points by Proposition~\ref{Prop-set-Q-purely-imaginary}, and positive when $e_2>0$. Strict monotonicity in \eqref{Eq-TypeB-right-mB-increasing} proves the claim.
\end{proof}

To complete the count for $\tau\leq0$, we next examine the component ending at $\Lambda^{(2)}$. As shown below, an intersection requires \eqref{Eq-condition-2}; the following lemma excludes this condition when $\eta-2\wp>0$.
\begin{lemma}\label{Lem-TypeB-left-incompatibility}
	For Type~B solutions, the inequality $\eta-2\wp>0$
	is incompatible with \eqref{Eq-condition-2}.
\end{lemma}

\begin{proof}
	Suppose, for a contradiction, that $\eta-2\wp>0$ and
	\eqref{Eq-condition-2} both hold.
	Since $\eta>2\wp$, the upper bound in
	\eqref{Eq-Weierstrass-ineq-TypeB}, together with $\wp\geq e_2$,
	yields
	\begin{equation}\label{Eq-TypeB-left-wp-bounds}
		e_1>4\wp\geq4e_2.
	\end{equation}
	Combining this inequality with \eqref{Eq-ei-conditions} and
	\eqref{Eq-Weierstrass-ineq-TypeB}, we obtain
	\begin{equation}\label{Eq-eta-range}
		0<-e_1+\sqrt{(e_1-e_2)(e_1-e_3)}
		<\eta<e_1/2<-e_3,
		\qquad \eta>-e_2.
	\end{equation}
	Thus
	$g_2-12\eta^2>g_2-3e_1^2=(e_2-e_3)^2>0$.
	Also, $\wp+\eta\geq e_2+\eta>0$ by $\wp\geq e_2$
	and \eqref{Eq-Weierstrass-ineq-TypeB}.
	Substituting \eqref{Eq-C0} and \eqref{Eq-wp}, we find that
	condition \eqref{Eq-condition-2} is equivalent to
	\begin{equation}\label{Eq-TypeB-left-f-inequality}
		\wp>\frac{8\eta^3-g_3}{g_2-12\eta^2}
		=:\phi(\eta).
	\end{equation}
	Moreover,
	$-e_1+\sqrt{(e_1-e_2)(e_1-e_3)}>-e_2$,
	since $e_1-e_3>e_1-e_2>0$.
	Using \eqref{Eq-eta-range}, we have
	\begin{equation*}
		\phi'(\eta)
		=-\frac{
			96\eta(\eta+e_1)(\eta+e_2)(\eta+e_3)
		}{
			(g_2-12\eta^2)^2
		}>0.
	\end{equation*}
	Monotonicity, \eqref{Eq-TypeB-left-f-inequality}, and
	\eqref{Eq-ei-conditions} therefore give
	\begin{equation*}
		\wp>\phi(\eta)
		>\phi\bigl(-e_1+\sqrt{(e_1-e_2)(e_1-e_3)}\bigr)
		=\frac{e_1}{4}
		+\frac{
			\bigl(\sqrt{e_1-e_3}-\sqrt{e_1-e_2}\bigr)^2
		}{4}
		>\frac{e_1}{4},
	\end{equation*}
	contradicting \eqref{Eq-TypeB-left-wp-bounds}.

\end{proof}

We use Proposition~\ref{Prop-TypeB-no-right-intersection} and the preceding
lemma to handle the special regime in the following criterion for all $\tau\leq0$.

\begin{prop}\label{Prop-Type B-tau leq 0-intersection}
	For Type~B solutions with $\tau\leq0$, the set $\mathcal I$ defined in \eqref{Eq-O} has the following properties.
	\begin{itemize}
		\item[] \textbf{Case~1.} If \(\varepsilon=0\), then
		\(\mathcal I = \varnothing\).
		\item[] \textbf{Case~2.} If \(\varepsilon=1\), the set \(\mathcal I\) contains exactly one element if and only if
		\(S(2ab)>0\) and \eqref{Eq-condition-2} hold
		simultaneously. Otherwise, \(\mathcal I\) is empty. In particular, if
		\(\Delta_N<0\) and
		\(\eta-2\wp>0\),
		then \(\mathcal I=\varnothing\).
	\end{itemize}
\end{prop}

\begin{proof}
	Every real $\Lambda$ has a preimage on $\mathrm i\mathbb R\cap\mathcal S$, so
$\operatorname{Re}(I(\Lambda))=0$ on $\overline{\mathcal W}\cap\mathbb R$ by Proposition~\ref{Prop-set-Q-purely-imaginary}.
It also vanishes at $\Lambda^{(2)},\Lambda^{(3)}$ by Proposition~\ref{Prop-Lax-branch}.
	
	\par\noindent\textbf{Case~1.} Suppose that $\varepsilon=0$.
	Here $\tau\leq0$ forces $q<0$. Thus $\varepsilon=0$ gives $ab=cd$, so $\wp=e_2$ and $\wp'=0$.
	On the vertical component $\Lambda_r=s_1/4$, $\Lambda_i>0$, equation \eqref{Eq-I-derivative-mui} gives
	$\mathrm{d}\operatorname{Re}(I(\Lambda))/\mathrm{d}\Lambda_i=-4(\tau-8\Lambda_i^2)/\Omega_i>0$,
	so $\operatorname{Re}(I(\Lambda))>0$ there.
	On each non-vertical portion with $X<0$ or $X>0$, \eqref{Eq-I-derivative-mu-realpart} and \eqref{Eq-HX} give
	$\operatorname{sgn}(\mathrm{d}\operatorname{Re}(I(\Lambda(X)))/\mathrm{d}X)=\operatorname{sgn}(X(\eta-2e_2-X^2))$.
	On each such portion, $\operatorname{Re}(I(\Lambda(X)))$ has at most one critical point, a strict maximum.
Its endpoint limits are nonnegative, with the value at $X=0$, when present, given by the vertical half-line above.
Hence $\operatorname{Re}(I(\Lambda(X)))>0$ on these portions and $\mathcal I=\varnothing$.
	
	\par\noindent\textbf{Case~2.} Suppose that $\varepsilon=1$.
	Here $-\mathrm i\wp'>0$ and $\eta+\wp>0$ by \eqref{Eq-TypeB-eta-wp-positive}. Descartes' rule applied to \eqref{Eq-HX} gives at most two negative and two positive zeros, counted with multiplicity. The unique negative zero $X_1=4\Lambda_{r_1}-s_1$ of $N((X+s_1)/4)$ determines the {\it valid region} $[2q,X_1)$ for $X$ on the component ending at $\Lambda^{(2)}$ in \eqref{Eq-TypeB-W-parameterization}. We count its intersections first, then exclude those with $X>0$.
	
The endpoint values of $\operatorname{Re}(I(\Lambda(X)))$ are zero, with $\Lambda_i\to0$ at $X_1$. An interior zero would force two interior zeros of $H$ by Rolle's theorem. Since $H$ is negative near $-\infty$ and $0$ and has at most two negative zeros, this requires $H(2q)<0$ and $H(X_1)<0$. Conversely, these signs make $\operatorname{Re}(I)$ positive near $2q$ and negative near $X_1$, giving exactly one interior zero. Equality in either endpoint sign gives none. By \eqref{Eq-H-endpoint-left}, the first strict sign is equivalent to $S(2ab)>0$.
	Since $X_1<0$, \eqref{Eq-N-X-Weierstrass} gives
	$X_1^2+3\wp>0$, hence $X_1^2+\wp>0$.
	By \eqref{Eq-TypeB-H-at-N-zero}, $H(X_1)<0$ if and only if $X_1<-\sqrt{-2\tau}$.
	Since $X_1$ is the unique negative zero, evaluating \eqref{Eq-N-X-Weierstrass}
	at $X=-\sqrt{-2\tau}$ gives $X_1<-\sqrt{-2\tau}$ exactly when
	$2(\eta+\wp)\sqrt{-2\tau}<-\mathrm i\wp'$, equivalently \eqref{Eq-condition-2}.
	This proves the criterion on the component ending at $\Lambda^{(2)}$.
	
	It remains to exclude points of $\mathcal I$ on the components of $\mathcal W$ with $X>0$.
	If $\Delta_N\geq0$, then \eqref{Eq-discriminant-N} gives $4\wp^3\leq\wp'^{\,2}<0$, so $\wp<0$. Set
	$X_j=4\Lambda_{r_j}-s_1$ for $j=2,3$. These are the two positive zeros
	of $N((X+s_1)/4)$, counted with multiplicity, and satisfy
	$0<X_2\leq\sqrt{-\wp}\leq X_3<-2q$.
	Indeed, \eqref{Eq-N-X-Weierstrass} gives
	$\mathrm dN((X+s_1)/4)/\mathrm dX=-3(X^2+\wp)/16$,
	so $\sqrt{-\wp}$ lies between the two positive zeros, with equality
	when they coincide.
	By Proposition~\ref{Prop-Re-Omega-B}, the parts of $\mathcal W$
	with $X>0$ are given by \eqref{Eq-TypeB-W-parameterization} with the {\it valid region}
	$(0,X_2)\cup(X_3,-2q]$ for $X$.
	Equation~\eqref{Eq-N-X-Weierstrass} at $X=X_j$ and $\eta+\wp>0$ give
	$X_j^2+2\tau=\mathrm i\wp'/X_j-2(\eta+\wp)<0$, $j=2,3$.
	Thus \eqref{Eq-TypeB-H-at-N-zero} gives
	$H(X_2)\leq0\leq H(X_3)$, yielding a zero of $H$ in $[X_2,X_3]$,
	while Rolle's theorem applied to $\operatorname{Re}(I(\Lambda(X)))$ on $[X_3,-2q]$
	gives another zero of $H$ in $(X_3,-2q)$.
Descartes' rule leaves no further positive zeros of $H$. When $\Delta_N=0$, the coincident endpoint $X_2=X_3$ has $\Lambda_i=0$ and is excluded from $\mathcal I$.
	Since $H(0)<0$, \eqref{Eq-I-derivative-mu-realpart} shows that
	$\operatorname{Re}(I(\Lambda(X)))$ decreases to zero as $X\uparrow X_2$ on $(0,X_2)$ and has
	only a strict maximum on $(X_3,-2q)$, with zero values at $X=X_3$ and $X=-2q$. Hence $\operatorname{Re}(I(\Lambda(X)))>0$ for $X\in(0,X_2)\cup(X_3,-2q)$.
	
	If $\Delta_N<0$, Proposition~\ref{Prop-Re-Omega-B} gives $(0,-2q]$ as the {\it valid region} for $X$ on the right component. For $\eta-2\wp\leq0$, \eqref{Eq-HX} gives $H<0$ on $X>0$. In the special regime, the count of positive zeros and $H(-2q)<0$ give either $H\leq0$ throughout $(0,-2q]$ or two distinct zeros inside. In the first case, \eqref{Eq-I-derivative-mu-realpart} gives $\operatorname{Re}(I)>0$ inside; in the second, its only local minimum is at $X_-$ and is positive by Proposition~\ref{Prop-TypeB-no-right-intersection}. Thus no point of $\mathcal I$ has $X>0$. Finally, Lemma~\ref{Lem-TypeB-left-incompatibility} excludes \eqref{Eq-condition-2} when $\eta-2\wp>0$, giving $\mathcal I=\varnothing$ in the special regime.
\end{proof}
	
	\subsubsection{\texorpdfstring{Estimate on the Floquet phase $F(z)$}{Floquet phase estimates}}
With the intersections determined, we estimate the Floquet
phases needed for the stability criterion.
Using \eqref{Eq-I-definition}, the Type~B normalization \eqref{Eq-Floquet-phase-I}, and quasi-periodicity \eqref{Eq-quasi-periodicity-zeta}, with $2z(\Lambda^{(4)})+\kappa+\rho\in2\omega_3\mathbb Z$, we obtain
\begin{equation}\label{Eq-Floquet-phase-centered}
	F(z)=-2\mathrm i\omega_1
	\bigl(
	\zeta(z+\kappa)
	+\zeta\bigl(z-2z(\Lambda^{(4)})-\kappa\bigr)
	-2\eta\bigl(z-z(\Lambda^{(4)})\bigr)
	\bigr).
\end{equation}
For the branch-point representatives in \eqref{Eq-S}, \eqref{Eq-I-branch-value-1} and the normalization \eqref{Eq-Floquet-phase-I} give
\begin{equation}\label{Eq-Floquet-phase-B}
	F(z(\Lambda^{(j)}))=
	\begin{cases}
		-2\pi, & j=1,2,\\
		0,     & j=3,4.
	\end{cases}
\end{equation}
To estimate the remaining endpoint and intersection phases, we first fix the Abel representatives. For $q<0$ and $\varepsilon=1$, we claim
\begin{equation}\label{Eq-TypeB-kappa-rho-range}
	z(\Lambda^{(4)})=-\frac{\kappa+\rho}{2},\quad
	0<\operatorname{Im}(\kappa-\rho)<-\operatorname{Im}(\omega_3).
\end{equation}
To prove this, set
$\beta_0:=\operatorname{Im}(2(z(\Lambda^{(4)})+\kappa))$.
The defining condition for branch-point representatives, \eqref{Eq-S}, and \eqref{Eq-ei-wp} give
\[
2(z(\Lambda^{(4)})+\kappa)=\kappa-\rho+2n\omega_3,
\quad n\in\mathbb Z,\qquad
|\beta_0|<-2\operatorname{Im}(\omega_3).
\]
For $|\beta|<-2\operatorname{Im}(\omega_3)$, define
\[
J(\beta):=\operatorname{Re}\left(\mathrm i\left(
2\zeta\left(\frac{\omega_1+\mathrm i\beta}{2}\right)
-\zeta(\omega_1+\mathrm i\beta)\right)\right).
\]
The parameterization, \eqref{Eq-wp-zeta-values}, and the addition formulas \eqref{Eq-addition-wp}--\eqref{Eq-addition-zeta} give
\[
J(\beta_0)=-2q>0,\quad
J^2(\beta)=e_1-\wp(\omega_1+\mathrm i\beta).
\]
By \eqref{Eq-wp-real-value-ranges} and
\eqref{Eq-special-value-wp}, $J$ vanishes only at $\beta=0$.
Since $J'(0)=\wp(\omega_1/2)-e_1>0$, $J(\beta)$ has the sign of $\beta$,
so $\beta_0>0$.
Moreover, \eqref{Eq-TypeB-wp-branch-data} and
\eqref{Eq-wp-periodicity} give
$\wp'(\omega_1+\mathrm i\beta_0)=\wp'\in\mathrm i\mathbb R_+$.
The half-period zeros of $\wp'$ and $\wp''(\omega_1)=2(e_1-e_2)(e_1-e_3)>0$ therefore imply $0<\beta_0<-\operatorname{Im}(\omega_3)$.

Finally, $\Lambda(0)=\mu(0)>0=\Lambda(\kappa)$.
Since $\kappa\in\mathcal S_0\cap\mathrm i\mathbb R$ and the
imaginary-axis poles of $\Lambda$ are $-\kappa+2m\omega_3$,
the segment joining $0$ to $\kappa$ contains no pole;
the possible endpoint case $\kappa=\omega_3$ is excluded by
$\Lambda(\kappa)=0$.
Lemma~\ref{Lemma-TypeB-vertical-intersection} thus gives
$0<\operatorname{Im}(\kappa)<-\operatorname{Im}(\omega_3)$.
Together with $\rho\in\mathcal S_0$, this yields $\operatorname{Im}(\omega_3)<\operatorname{Im}(\kappa-\rho)<-2\operatorname{Im}(\omega_3)$. The bounds on $\beta_0$ then force $n=0$, proving \eqref{Eq-TypeB-kappa-rho-range}.

These representatives allow us to compare the phase at the unique intersection with $-\pi$ when $\tau>0$.

\Needspace{8\baselineskip}
\begin{lemma}\label{Lem-TypeB-positive-intersection-phase}
	Assume that \(\tau>0\), \(q<0\), and
	\(\mathcal I\neq\varnothing\). Let \(z_*\in\mathcal Q\cap\{\operatorname{Re}(z)>0\}\) satisfy
	\(\mathcal I=\{\Lambda(z_*)\}\). Then
	\begin{equation}\label{Eq-TypeB-positive-intersection-phase}
		\begin{dcases}
			F(z_*)=-\pi,
			& \varepsilon=0,\\
			-2\pi<F(z_*)<-\pi,
			& \varepsilon=1.
		\end{dcases}
	\end{equation}
\end{lemma}

\begin{proof}
	
	First suppose that $\varepsilon=1$. Then \eqref{Eq-TypeB-kappa-rho-range} holds.
	By Proposition~\ref{Prop-Re-Omega-B}, the component of
	$\mathcal W$ issuing from $\Lambda^{(2)}$ is parameterized by
	$a^2-b^2\leq\Lambda_r<\Lambda_{r_1}$, where
	$2q\leq X<4\Lambda_{r_1}-s_1<0$ and $\Lambda_i>0$.
Let $z=z(\Lambda_r)$ parameterize the inverse image entering $\mathcal S$ from $z(\Lambda^{(2)})$, oriented by increasing $\Lambda_r$. Since $\mathrm i\wp'<0$, \eqref{Eq-mu-i} and $\Lambda'(z)=-\Omega(z)/4$ give
\[
 \frac{\mathrm d\Lambda_i}{\mathrm d\Lambda_r}
 =\frac{2X+\mathrm i\wp'/X^2}{8\Lambda_i}<0,
 \qquad
 \frac{\mathrm dz}{\mathrm d\Lambda_r}
 =-\frac4{\Omega_i}\frac{\mathrm d\Lambda_i}{\mathrm d\Lambda_r}
   +\frac{4\mathrm i}{\Omega_i}.
\]
Here $\Omega_i$ has constant sign, since it never vanishes in the interior. The curve enters from $z_r=\omega_1/2$, so the displayed formulas force $\Omega_i<0$; both $z_r$ and $z_i$ decrease along it.
	This inverse-image curve cannot meet 
	$z_i=\operatorname{Im}(z(\Lambda^{(4)}))$ for
	$0<z_r<\omega_1/2$, since
	$\operatorname{Re}(\Omega(z))
	=-\operatorname{Im}(\wp(z+\kappa)+\wp(z+\kappa+\omega_1))>0$ there.
	Indeed, $\wp(z+\kappa)+\wp(z+\kappa+\omega_1)-e_1$ is a
	function with periods $\omega_1,2\omega_3$, which is real on the boundary of
	$0<\operatorname{Re}(z+\kappa)<\omega_1/2$,
	$0<\operatorname{Im}(z+\kappa)<-\operatorname{Im}(\omega_3)$,
	and its only pole on this boundary is $z=-\kappa$, with principal part
	$(z+\kappa)^{-2}$. The principal part and reflection across the sides give
	negative imaginary part on small quarter-circles about the pole. The strong
	maximum principle gives the same sign throughout the open rectangle.
	Let
	$z_0=\lim_{\Lambda_r\to\Lambda_{r_1}^-}z(\Lambda_r)
	\in\mathrm i\mathbb R\cap\mathcal S$. Then
	$\Lambda(z_0)=\Lambda_{r_1}$, $\Omega_i(z_0)<0$, and
	$0\leq\operatorname{Im}(2z_0+\kappa+\rho)<-2\operatorname{Im}(\omega_3)$.
	
	Differentiating \eqref{Eq-Omega-square-type B} with respect to $z$ and using
	\eqref{Eq-N-definition} and $\Lambda'(z)=-\Omega(z)/4$ gives
	$\Omega'(z_0)=-32N(\Lambda_{r_1})=0$.
	Hence \eqref{Eq-parameterization-lambda-y} gives
	$\wp'(\kappa+z_0)=\wp'(\rho+z_0)$.
	Using \eqref{Eq-wp-zeta-values}, \eqref{Eq-addition-wp}, and
	\eqref{Eq-addition-zeta}, we obtain
	\begin{equation*}
		\wp'(2z_0+\kappa+\rho)
		=-\mathrm i(4\Lambda_{r_1}-s_1)\Omega_i(z_0)
		\in-\mathrm i\mathbb R_+.
	\end{equation*}
	Since $\operatorname{Re}(2z_0+\kappa+\rho)=\omega_1$,
	the bounds on $\operatorname{Im}(2z_0+\kappa+\rho)$,
	\eqref{Eq-wp}, and \eqref{Eq-wp-real-value-ranges} give
	$-\operatorname{Im}(\omega_3)<\operatorname{Im}(2z_0+\kappa+\rho)
	<-2\operatorname{Im}(\omega_3)$.
	Equation~\eqref{Eq-Floquet-phase-centered} and the zeta addition formula give
	$F(z_0)=-2\mathrm i\omega_1(\zeta(2z_0+\kappa+\rho)
	-\eta(2z_0+\kappa+\rho))$.
	Consider the real-valued function
	\begin{equation*}
		\beta\longmapsto-2\mathrm i\omega_1
		\bigl(\zeta(\omega_1+\mathrm i \beta)-\eta(\omega_1+\mathrm i \beta)\bigr),
		\quad -\operatorname{Im}(\omega_3)\leq \beta\leq-2\operatorname{Im}(\omega_3).
	\end{equation*}
	Its derivative with respect to $\beta$ is
	$-2\omega_1(\wp(\omega_1+\mathrm i \beta)+\eta)<0$ by
	\eqref{Eq-wp-real-value-ranges} and \eqref{Eq-Weierstrass-ineq-TypeA}.
	At $\beta=-\operatorname{Im}(\omega_3)$ and
	$\beta=-2\operatorname{Im}(\omega_3)$, its values are $-\pi$ and $-2\pi$,
	respectively, by \eqref{Eq-quasi-periodicity-zeta} and
	\eqref{Eq-Legendre-relation}.
	Taking $\beta=\operatorname{Im}(2z_0+\kappa+\rho)$ therefore gives
	\begin{equation}\label{Eq-TypeB-positive-axis-phase-bound}
		-2\pi<F(z_0)<-\pi.
	\end{equation}
	
	To compare this endpoint phase with $F(z_*)$, differentiate \eqref{Eq-Floquet-phase-I} along the curve, using \eqref{Eq-TypeB-minimum} and \eqref{Eq-mu-i}:
	\begin{equation}\label{Eq-TypeB-W-phase-derivative}
		\frac{\mathrm d\operatorname{Re}(F(z(\Lambda_r)))}{\mathrm d\Lambda_r}
		=-\frac{16\omega_1}{\Omega_i(z(\Lambda_r))}(X^2+\wp+\eta).
	\end{equation}
	Since $\Omega_i<0$ and $\eta+\wp>0$ by \eqref{Eq-TypeB-eta-wp-positive}, $\operatorname{Re}(F)$ increases strictly along this curve. Since $\Lambda(z_*)$ lies in the interior of this component of $\mathcal W$, \eqref{Eq-Floquet-phase-B} and \eqref{Eq-TypeB-positive-axis-phase-bound} give
	$-2\pi=F(z(\Lambda^{(2)}))<F(z_*)<F(z_0)<-\pi$.
	
	If $\varepsilon=0$, then $ab=cd$ and the reflection $(\Lambda,\Omega)\mapsto(s_1/2-\Lambda^*,-\Omega^*)$ preserves \eqref{Eq-Omega-square-type B}. By \eqref{Eq-TypeB-minimum}, it conjugates $\mathrm dI=-4I'\,\mathrm d\Lambda/\Omega$, hence also $m$, since $m=1$ at the branch-point representatives by \eqref{Eq-Floquet-phase-B}. The unique intersection is fixed, so its multiplier is real.
	Since $m=e^{\mathrm iF(z_*)}$ and $-2\pi<F(z_*)<0$ by Proposition~\ref{Prop-TypeB-Q} and Lemma~\ref{lem-monotonicity}, we obtain $F(z_*)=-\pi$.
\end{proof}
For $\tau\leq0$, the stability criterion instead requires the endpoint phases $F(w_1)$ and $F(w_2)$, which we estimate next.

\Needspace{5\baselineskip}
\begin{lemma}\label{Lem-TypeB-half-phase-separation}
	Assume that \(\tau\leq0\), \(\varepsilon=1\), and
	\eqref{Eq-condition-2} holds. With the labeling convention in
	Proposition~\ref{Prop-TypeB-Q},
	\begin{equation}\label{Eq-TypeB-half-phase-separation}
		F(w_2)\leq F(w_1)<-\pi.
	\end{equation}
	where the equality holds if and only if
	\(\tau=0\).
\end{lemma}

\begin{proof}
	On each pole-free subinterval of $\mathrm i\mathbb R\cap\mathcal S$,
	$X(z)$ is a strictly decreasing function of $\operatorname{Im}(z)$.
	Equation~\eqref{Eq-TypeB-minimum} gives
	\(X(w_1)=\sqrt{-2\tau}\) and
	\(X(w_2)=-\sqrt{-2\tau}\).
	By Lemma~\ref{Lem-TypeB-left-incompatibility}, condition
	\eqref{Eq-condition-2} implies \(\eta-2\wp\leq0\). Together with
	\(\tau\leq0\) and \eqref{Eq-C0}, this gives
	\(\wp\geq0\) and \(\eta\geq0\).
	Since \(0\leq\eta<e_1/2\),
	\(g_2-12\eta^2>g_2-3e_1^2=(e_2-e_3)^2>0\).
	Also, \(\eta+\wp\geq\eta+e_2>0\) by
	\eqref{Eq-Weierstrass-ineq-TypeA}.
	The algebraic reduction
	\eqref{Eq-TypeB-left-f-inequality} gives \(\wp>\phi(\eta)\). Moreover,
	\begin{equation*}
		\phi(\eta)-\frac{e_1-\eta}{2}
		=
		\frac{2(\eta+e_1)
			\bigl((\eta+e_1)^2-(e_1-e_2)(e_1-e_3)\bigr)}
		{g_2-12\eta^2}>0,
	\end{equation*}
	where the sign follows from
	\eqref{Eq-Weierstrass-ineq-TypeB}. Consequently,
	$
	\eta+\wp>e_1-\wp,
	-\wp'^{\,2}/4>(\eta+\wp)^2(2\eta-\wp),
	$
	where the second inequality follows from
	\eqref{Eq-condition-2} and \eqref{Eq-C0}.
	
	We use \eqref{Eq-TypeB-kappa-rho-range} for the Abel representatives.
	Equations~\eqref{Eq-parameterization-lambda-y}, \eqref{Eq-wp-zeta-values},
	and \eqref{Eq-addition-zeta} give
	\begin{equation*}
		X(\omega_1-\rho)=\frac{-\mathrm i\wp'}{2(e_1-\wp)}
		>\frac{-\mathrm i\wp'}{2(\eta+\wp)}>\sqrt{-2\tau},
		\quad X(-\kappa-\omega_3)=\frac{\mathrm i\wp'}{2(\wp-e_3)}<0.
	\end{equation*}
	The points $\omega_1-\rho$ and $-\kappa-\omega_3$ lie above $-\kappa$ in the same pole-free interval, since $-\operatorname{Im}(\kappa)<-\operatorname{Im}(\rho)<-\operatorname{Im}(\kappa)-\operatorname{Im}(\omega_3)$. Monotonicity of $X$ therefore gives
	$0<\operatorname{Im}(w_1+\rho)<\operatorname{Im}(w_1+\kappa)<-\operatorname{Im}(\omega_3)$.
	For \(z\in\mathrm{i}\mathbb R\) with
	$0<\operatorname{Im}(z)<-\operatorname{Im}(\omega_3)$,
	\eqref{Eq-wp-real-value-ranges}, \eqref{Eq-Legendre-relation}, and
	\eqref{Eq-Weierstrass-ineq-TypeA} yield
	\begin{equation*}
		-\mathrm{i}\bigl(\zeta(z)-\eta z\bigr)
		<-\frac{\pi}{2\omega_1},
		\quad
		-\mathrm{i}\bigl(\zeta(\omega_1+z)
		-\eta(\omega_1+z)\bigr)<0.
	\end{equation*}
	Applying the first inequality at $z=w_1+\kappa$
	and the second at $z=w_1+\rho-\omega_1$ in
	\eqref{Eq-Floquet-phase-centered} gives $F(w_1)<-\pi$.
	
	For $\tau<0$, \eqref{Eq-TypeB-minimum} gives $I'(z)<0$ on the open
	imaginary-axis segment from $w_1$ to $w_2$, so \eqref{Eq-Floquet-phase-I} gives
	$F(w_2)<F(w_1)<-\pi$. For $\tau=0$, $w_1=w_2$.
	This proves \eqref{Eq-TypeB-half-phase-separation} and the equality criterion.
\end{proof}

\subsubsection{\texorpdfstring{The $P$-subharmonic stability criterion}{The P-subharmonic stability criterion}}
We combine the intersection counts and Floquet phase
estimates to prove Theorem~\ref{thm:B}.
Since $m=e^{\mathrm iF}$ by \eqref{Eq-Floquet-phase-I}, for a positive integer $P$ define
\begin{equation}\label{Eq-QP}
	\mathcal Q_P
	:=\left\{z\in\mathcal Q\,\middle|\,
	F(z)\in\frac{2\pi}{P}\mathbb Z\right\}.
\end{equation}
By Theorem~\ref{Thm-exact-Floquet}, $\Sigma_P=\{\pm\Omega(z):z\in\mathcal Q_P\}$. Thus $P$-subharmonic stability is equivalent to $\Omega(z)\in\mathrm i\mathbb R$ for every $z\in\mathcal Q_P$. We split $\mathcal Q_P=\mathcal Q_P^{(1)}\cup\mathcal Q_P^{(2)}$, where
$
\mathcal Q_P^{(1)}
=\mathcal Q_P\cap\mathrm i\mathbb R\cap\mathcal S,
\mathcal Q_P^{(2)}
=\mathcal Q_P\setminus\mathcal Q_P^{(1)}.
$

\begin{delayedproof}{thm:B}
	We work under the Type~B parameter ordering fixed in the introduction.
	Equation~\eqref{Eq-Omega-symmetry} gives
	$\Omega(z)\in\mathrm{i}\mathbb R$ for $z\in\mathcal Q_P^{(1)}$.
	Thus it remains to consider $\mathcal Q_P^{(2)}$.
	By the symmetries \eqref{Eq-I-symmetry} and \eqref{Eq-Omega-symmetry}, it suffices to consider points
	$z\in\mathcal Q_P^{(2)}$ with $\operatorname{Re}(z)>0$. Their images under
	$\Lambda$ lie in the upper half-plane. For $z\notin\mathfrak Z$,
	$\Omega(z)\in\mathrm{i}\mathbb R$ precisely when
	$\Lambda(z)\in\mathcal I$.
	By \eqref{Eq-parameterization-lambda-y}, the other preimage
	$-z-\kappa-\rho$ modulo periods lies outside $\mathcal S$ for
	$0<\operatorname{Re}z<\omega_1/2$, so $\Lambda$ is injective there.
	
	\par\noindent\textbf{Case~1.} Suppose that $\tau>0$.
	If $q=0$,
	Proposition~\ref{Prop-TypeB-Q} places the {\it additional component} of $\mathcal Q$ in $\mathcal S\cap\{\operatorname{Re}(z)>0\}$
	on $(\omega_1/2+\mathrm{i}\mathbb R)\cap\mathcal S$.
	On this vertical component, equation \eqref{Eq-Floquet-phase-B} gives
	$F(z(\Lambda^{(2)}))=-2\pi$ at the upper endpoint and $F(z(\Lambda^{(3)}))=0$ at the midpoint.
	By \eqref{Eq-Floquet-phase-I} and \eqref{Eq-I-period},
	$F(z+2\omega_3)=F(z)+4\pi$, so $F(z)\to2\pi$ as $z$ approaches
	the excluded lower endpoint $z(\Lambda^{(2)})+2\omega_3$ along this component.
	By Lemma~\ref{lem-monotonicity}, $F(z)\in2\pi\mathbb Z$ only at $z(\Lambda^{(2)})$ and $z(\Lambda^{(3)})$. Since $\rho\equiv\kappa+\omega_1$ modulo periods, the two $\wp$ terms in
	\eqref{Eq-parameterization-lambda-y} are conjugates on this component.
	Thus $\Omega(z)$ is real and vanishes only at the branch-point representatives. Equation~\eqref{Eq-QP} therefore gives co-periodic stability and instability for every $P\geq2$.
	
	If $q<0$,
	Proposition~\ref{Prop-TypeB-Q} gives one {\it additional component} of $\mathcal Q$ in $\mathcal S\cap\{\operatorname{Re}(z)>0\}$
	joining $z(\Lambda^{(2)})$ to $z(\Lambda^{(3)})$. By
	\eqref{Eq-Floquet-phase-B} and Lemma~\ref{lem-monotonicity},
	$F(z)$ increases strictly from $-2\pi$ to $0$ as $z$ moves
	from $z(\Lambda^{(2)})$ to $z(\Lambda^{(3)})$ along this component.
	Thus the solutions are co-periodic stable, and the only point in the
	interior of this component satisfying \eqref{Eq-QP} for $P=2$ has $F(z)=-\pi$.
	Proposition~\ref{Prop-Type B-tau geq 0-intersection} and
	Lemma~\ref{Lem-TypeB-positive-intersection-phase} show that the point $z$ with $F(z)=-\pi$ satisfies
	$\Lambda(z)\in\mathcal I$ if and only if $\varepsilon=0$,
	which proves the assertion for $P=2$.
	For $P\geq3$, the interior contains at least two distinct points of $\mathcal Q_P^{(2)}$, but at most one can map into $\mathcal I$ by Proposition~\ref{Prop-Type B-tau geq 0-intersection}. Thus at least one has $\operatorname{Re}(\Omega)\neq0$, proving instability.
	
	For Cases~2 and~3, suppose that $\tau\leq0$.
	By Proposition~\ref{Prop-TypeB-Q}, the part of $\mathcal Q$ with
	$\mathrm{Re}(z)>0$ consists of two {\it additional components}: one joins $z(\Lambda^{(3)})$ to $w_1$,
	and the other joins $w_2$ to $z(\Lambda^{(2)})$. By the Cauchy--Riemann equations and
	\eqref{Eq-Floquet-phase-I}, $F$ increases along the tangent
	$\nabla\operatorname{Im}(I(z))=(\operatorname{Im}(I'(z)),\operatorname{Re}(I'(z)))$.
	By \eqref{Eq-TypeB-Iprime-endpoint-signs}, this tangent points toward the imaginary axis
	at $z(\Lambda^{(2)})$ and away from it at $z(\Lambda^{(3)})$. Thus $F$ decreases strictly
	from $z(\Lambda^{(3)})$ to $w_1$ and from $w_2$ to $z(\Lambda^{(2)})$.
	Equation~\eqref{Eq-Floquet-phase-B} gives $F(z(\Lambda^{(3)}))=0$ and $F(z(\Lambda^{(2)}))=-2\pi$. The interiors therefore contain no point of $\mathcal Q_P^{(2)}$ precisely when
	$F(w_1)\geq-2\pi/P$ and $F(w_2)+2\pi\leq2\pi/P$.
	Since $F(w_1)<0$ and $F(w_2)>-2\pi$, this is equivalent to \eqref{Eq-P}.
	Since $I'>0$ at the axis endpoints and near the pole, the two simple zeros for $\tau<0$ lie
	in the same pole-free interval of $\mathrm i\mathbb R\cap\mathcal S$. Equations
	\eqref{Eq-Floquet-phase-I} and \eqref{Eq-TypeB-minimum} give
	$\mathrm{d}F/\mathrm{d}z_i=4\omega_1I'(z)<0$ between the distinct
	zeros $w_1,w_2$ of $I'(z)$ on this interval, so $-2\pi<F(w_2)\leq F(w_1)<0$, with equality between
	the two phases exactly when $\tau=0$.
	Equality in either bound of \eqref{Eq-P} is allowed: it places the corresponding admissible point at $w_1$ or $w_2$ in $\mathcal Q_P^{(1)}$.
	\par\noindent\textbf{Case~2.} If $\varepsilon=0$ or either intersection condition fails, Proposition~\ref{Prop-Type B-tau leq 0-intersection} gives $\mathcal I=\varnothing$.
	Hence stability is equivalent to the absence of admissible points from the interiors of the two components, or equivalently to \eqref{Eq-P}.
	
	\par\noindent\textbf{Case~3.} Suppose that $\mathcal I\neq\varnothing$.
	By Proposition~\ref{Prop-Type B-tau leq 0-intersection}, this occurs precisely when $\varepsilon=1$, $S(2ab)>0$, and \eqref{Eq-condition-2} hold. Its unique element lies on the component with {\it valid region} $[2q,X_1)$ for $X$ in \eqref{Eq-TypeB-W-parameterization}. Write it as $\Lambda(z_*)$, with $z_*\in\mathcal Q\cap\{\operatorname{Re}(z)>0\}$.
	The endpoint bound \eqref{Eq-TypeB-positive-axis-phase-bound} for $F(z_0)$ applies
	on this component whenever $q<0$ and $\varepsilon=1$.
	Applying \eqref{Eq-TypeB-W-phase-derivative} along the curve in $\mathcal S$
	mapped by $z\mapsto\Lambda(z)$ onto this component of $\mathcal W$, with
	$F(z(\Lambda^{(2)}))=-2\pi$, therefore gives $-2\pi<F(z_*)<F(z_0)<-\pi$.
	Lemma~\ref{Lem-TypeB-half-phase-separation}
	gives $F(w_1)<-\pi$. Thus the interior of the {\it additional component} of $\mathcal Q$ joining $z(\Lambda^{(3)})$ to $w_1$
	contains a point $z\in\mathcal Q_P^{(2)}$ with $F(z)=-2\pi/P$ for every $P\geq2$.
	Since $F(z)=-2\pi/P\geq-\pi>F(z_*)$, we have $\Lambda(z)\notin\mathcal I$
	and $\operatorname{Re}(\Omega(z))\neq0$,
	proving instability for every $P\geq2$. Every $z\in\mathcal Q_1^{(2)}$ belongs to $\mathfrak Z$, so co-periodic stability is preserved.\hfill $\square$
\end{delayedproof}

	\subsection{Type C solutions: separation of the level sets and stability}
For Type~C, we prove $\mathcal I=\varnothing$ by separating the upper-half-plane arcs of $\Lambda(\mathcal Q)$ from $\mathcal W$ with a vertical line when $q\neq0$, and by monotonicity on $\mathcal W$ when $q=0$. The endpoint phases then determine the admissible perturbation periods.

		\subsubsection{Analysis of the level sets}
We first give a separation criterion for the line $\Lambda_r=a^2-b^2$, then compute the derivatives and initial directions needed to apply it.
	\begin{lemma}\label{Lem-TypeC-separation}
		Assume that \(q\neq0\) and that the portion of
		\(\Lambda(\mathcal Q\setminus\mathrm{i}\mathbb R)\) in the upper half $\Lambda$-plane satisfies
		\(q(\Lambda_r-a^2+b^2)\geq0\).
		Then \(\mathcal I=\varnothing\).
	\end{lemma}
	
	\begin{proof}
		On the imaginary axis, \eqref{Eq-Omega-symmetry} gives real $\Lambda$ and purely imaginary $\Omega$.
		Equation~\eqref{Eq-Omega-square-type C} excludes $\Lambda\in(-c^2,-d^2)$ there, so
		$\Lambda(\mathcal Q\cap\mathrm{i}\mathbb R)\subsetneq\mathbb R$.
		By Proposition~\ref{Prop-Wc}, every point of $\mathcal W$ satisfies
		$q(\Lambda_r-a^2+b^2)\leq0$. Together with the hypothesis, this
		places every point of $\Lambda(\mathcal Q)\cap\mathcal W$ on
		$\Lambda_r=a^2-b^2$. Since $q\neq0$, $\mathcal W$ is given
		by the $\Lambda_r$-parameterization in Proposition~\ref{Prop-Wc}.
		At $\Lambda_r=a^2-b^2$, differentiation of \eqref{Eq-Omega-square-type C}
gives $N(\Lambda_r)=-8a^2b^2q$; since $X=2q$, we have $\Lambda_i^2=-N(\Lambda_r)/X=4a^2b^2$.
		Thus the only point of $\Lambda(\mathcal Q)\cap\mathcal W$ is $\Lambda^{(1)}$, where $\Omega=0$,
		and hence $\mathcal I=\varnothing$.
	\end{proof}
	
	\Needspace{5\baselineskip}
	
	For $q\neq0$, the following identities apply for every $I_-$. Lemma~\ref{Lemma-inequality} gives $\eta>e_1/2$. The identity $\Omega=-4\Lambda'$ and \eqref{Eq-Omega-square-type C} give, for $\Lambda_i>0$,
	\begin{equation}\label{Eq-ratio}
		\frac{\operatorname{Re}^2(\Lambda'(z))-\operatorname{Im}^2(\Lambda'(z))}
		{2\operatorname{Re}(\Lambda'(z))\operatorname{Im}(\Lambda'(z))}\Bigg|_{\Lambda=a^2-b^2+\mathrm{i}\Lambda_i}
		=\frac{(a^2-b^2+c^2)(a^2-b^2+d^2)-\Lambda_i^2}
		{2\Lambda_iq}
		=:m_0(\Lambda_i).
	\end{equation}
	On $\Lambda=a^2-b^2+\mathrm i\Lambda_i$ with $\Lambda_i>0$, we have
	\begin{equation}\label{Eq-Re-Im-same-sign}
		32\operatorname{Re}(\Lambda'(z))\operatorname{Im}(\Lambda'(z))
		=-512\Lambda_i(4a^2b^2-\Lambda_i^2)q.
	\end{equation}
	A local inverse of the map $z\mapsto\Lambda(z)$ satisfies
	\begin{equation}\label{Eq-inverse-function-derivative}
		\frac{\mathrm{d}z}{\mathrm{d}\Lambda}=\frac{1}{\Lambda'(z)}=\frac{\mathrm{Re}(\Lambda'(z))-\mathrm{i}\mathrm{Im}(\Lambda'(z))}{|\Lambda'(z)|^2}.
	\end{equation}
	On each interval $0<\Lambda_i<2ab$ and $\Lambda_i>2ab$,
	we write $I(\Lambda)=I(z(\Lambda))$ using either continuous inverse branch
	along $\Lambda=a^2-b^2+\mathrm i\Lambda_i$, since changing sheets
	only reverses $\operatorname{Re}(I(\Lambda))$.
	Define
	\begin{equation*}
		m_\pm:=m_0\pm\operatorname{sgn}(q)\sqrt{1+m_0^2}.
	\end{equation*}
	Equations~\eqref{Eq-ratio}--\eqref{Eq-inverse-function-derivative}
	then give
	\begin{equation}
		\frac{\operatorname{Im}(\mathrm{d}z/\mathrm{d}\Lambda)}
		{\operatorname{Re}(\mathrm{d}z/\mathrm{d}\Lambda)}
		=
		\begin{cases}
			m_+(\Lambda_i),&0<\Lambda_i<2ab,\\
			m_-(\Lambda_i),&\Lambda_i>2ab.
		\end{cases}
	\end{equation}
	On $\Lambda=a^2-b^2+\mathrm i\Lambda_i$,
	\eqref{Eq-TypeC-Iprime-centered} gives $I'(z)=g_0+\mathrm ih_0$, where
	\begin{equation}\label{Eq-gh}
		g_0(\Lambda_i):=-\eta+\frac{e_1}{2}-8\Lambda_i^2<0,
		\quad h_0(\Lambda_i):=8\Lambda_iq.
	\end{equation}
	For $0<\Lambda_i<2ab$, the chain rule gives
	\begin{equation}\label{Eq-Re-Im}
		\begin{aligned}
			&\operatorname{Re}\Bigl(\frac{\mathrm{d}I(\Lambda)}{\mathrm{d}\Lambda}\Bigr)
			=(g_0-h_0m_+)
			\operatorname{Re}\Bigl(\frac{\mathrm{d}z}{\mathrm{d}\Lambda}\Bigr),\\
			&\operatorname{Im}\Bigl(\frac{\mathrm{d}I(\Lambda)}{\mathrm{d}\Lambda}\Bigr)
			=(h_0+g_0m_+)
			\operatorname{Re}\Bigl(\frac{\mathrm{d}z}{\mathrm{d}\Lambda}\Bigr).
		\end{aligned}
	\end{equation}
	For $\Lambda_i>2ab$, the same identities hold with $m_+$ replaced
	by $m_-$. Since $h_0$ and $g_0m_-$ both have
	the sign of $q$, $\operatorname{Re}(I(a^2-b^2+\mathrm i\Lambda_i))$
	is strictly monotone as a function of $\Lambda_i$ for $\Lambda_i>2ab$
	and has $\Lambda_i=2ab$ as its only zero for $\Lambda_i\geq2ab$.
	
	Define the polynomial
	\begin{equation}\label{Eq-A-short}
		\begin{split}
			A(\Lambda_i):={}
			8\bigl(I_-+4(c^2-d^2)|q|\bigr)\Lambda_i^2+\Bigl(\eta-\frac{e_1}{2}\Bigr)
			\bigl(I_-+4|q|(c^2-d^2-2|q|)\bigr).
		\end{split}
	\end{equation}
	At $z(\Lambda^{(j)})$, $j=1,2$, Lemma~\ref{lem-TypeC-lambda} gives $I'\neq0$, while $\Lambda'=0$ and $\Lambda''=8\tilde{\mathscr P}'(\Lambda^{(j)})$. Expanding $\operatorname{Re}(I)$ to first order along $\mathcal Q$ and $\Lambda$ to second order gives
	\begin{equation}\label{Eq-initial-slope}
		\lm{\lim_{\substack{z\to z(\Lambda^{(j)})\\z\in\mathcal Q}}
			\frac{2q\bigl(\operatorname{Re}(\Lambda(z))-a^2+b^2\bigr)}
			{|z-z(\Lambda^{(j)})|^2}
			=\frac{128a^2b^2q^2A(2ab)}
			{g_0(2ab)^2+h_0(2ab)^2},\quad j=1,2.}
	\end{equation}

	\subsubsection{Separation of the level sets for $I_->0$}

	For $I_->0$ and $q\neq0$, the preceding derivative identities give monotonicity on the separating line, so Lemma~\ref{Lem-TypeC-separation} applies. The case $q=0$ follows directly from monotonicity on $\mathcal W$.
	
	\begin{prop}\label{Prop-Type-C-tauC-positive}
		For the Type~C solutions with $I_->0$, the set $\mathcal I$ is empty.
	\end{prop}
	
	\begin{proof}
		Suppose first that $q=0$.
		By Proposition~\ref{Prop-Wc},
		$\mathcal W=\{s_1/4+\mathrm{i}\Lambda_i:\Lambda_i\geq2ab\}$,
		where $s_1/4=a^2-b^2$.
		Choose $\Omega=\mathrm{i}\Omega_i$ with $\Omega_i>0$ for $\Lambda_i>2ab$.
		Using $\mathrm dI/\mathrm d\Lambda=-4I'/\Omega$, \eqref{Eq-TypeC-Iprime-centered}, and $\eta>e_1/2$, we obtain
		\begin{equation*}
			\frac{\partial\operatorname{Re}(I(\Lambda))}{\partial\Lambda_i}
			=\frac{4}{\Omega_i}
			\Bigl(\eta-\frac{e_1}{2}+8\Lambda_i^2\Bigr)>0,
		\end{equation*}
		along $\mathcal{W}$ for $\Lambda_i>2ab$.
		Thus $\Lambda^{(1)}$ is the only intersection between $\mathcal{W}$ and $\Lambda(\mathcal{Q})$ by
		Proposition~\ref{Prop-Lax-branch}, so $\mathcal I=\varnothing$.
		
		Now suppose that $q\neq0$.
		By Lemma~\ref{Lem-TypeC-separation},
		it suffices to prove $q(\Lambda_r-a^2+b^2)\geq0$ on the upper-half-plane
		part of $\Lambda(\mathcal Q\setminus\mathrm i\mathbb R)$.
		Equation~\eqref{Eq-I-plus-minus} and $\eta>e_1/2$ give $2|q|<c^2-d^2$. Hence $A(\Lambda_i)>0$ for all $\Lambda_i\geq0$.
		Using $m_++m_-=2m_0$ and $m_+m_-=-1$, equations~\eqref{Eq-ratio} and \eqref{Eq-gh} give
		$(h_0+g_0m_+)(h_0+g_0m_-)=A(\Lambda_i)>0$.
		Thus \eqref{Eq-inverse-function-derivative} and \eqref{Eq-Re-Im} give
		$\mathrm d\operatorname{Re}(I(a^2-b^2+\mathrm i\Lambda_i))/\mathrm d\Lambda_i=-\operatorname{Im}(\mathrm dI/\mathrm d\Lambda)\neq0$.
		Strict monotonicity on $0<\Lambda_i<2ab$ and $\Lambda_i>2ab$, with zero value at $\Lambda^{(1)}$, makes this the only upper-half-plane intersection of $\Lambda(\mathcal Q)$ with the separating line.
		
		By \eqref{Eq-initial-slope} and Proposition~\ref{Prop-Type C-Q},
		the upper-half-plane arc starts at $\Lambda^{(1)}$ in
		$q(\Lambda_r-a^2+b^2)>0$ and ends on the real axis.
		It cannot cross $\Lambda_r=a^2-b^2$, which it meets only at $\Lambda^{(1)}$.
		Lemma~\ref{Lem-TypeC-separation} therefore gives $\mathcal I=\varnothing$.
	\end{proof}

	\subsubsection{Separation of the level sets for $I_-\leq0$}
	For $I_-\leq0$, equation~\eqref{Eq-TypeC-equal-tau-positive} gives $q\neq0$. To prove separation in this case, we also need the real endpoint of the {\it additional component}.
	By Proposition~\ref{Prop-Type C-Q}, the {\it additional component} of $\mathcal Q$ joining $z(\Lambda^{(1)})$ to $z(\Lambda^{(2)})$ meets
	$\mathrm i\mathbb R\cap\mathcal S$ only at $w_C$, where
	$I'(w_C)=0$ by Lemma~\ref{Lemma-TypeC-Iprime-imaginary}.
	We first locate $\Lambda(w_C)$ relative to $a^2-b^2$. Combining
	\eqref{Eq-wp-zeta-values} with \eqref{Eq-I-prime-in-mu} gives
	\begin{equation}\label{Eq-TypeC-w1-quadratic}
		\bigl(4\Lambda(w_C)-s_1\bigr)^2
		=
		2\eta
		-\wp.
	\end{equation}
	Equations~\eqref{Eq-kappa-minus-rho} and
	\eqref{Eq-inequality-1} imply that
	\begin{equation}\label{Eq-TypeC-w1-radical}
		2\eta
		-\wp
		>
		e_1-\wp
		=4q^2.
	\end{equation}
	If $I_-<0$, the quadratic \eqref{Eq-TypeC-Iprime-centered} is negative at
	$\Lambda(z_\star)$ and positive at the other real branch value. Its exterior root
	$\Lambda(w_C)$ therefore lies beyond $\Lambda(z_\star)$.
	If $I_-=0$, then $w_C=z_\star$.
	By the choice of $z_\star$, we obtain
	\begin{equation*}
		\Lambda(w_C)\geq-d^2\quad(q>0),\qquad
		\Lambda(w_C)\leq-c^2\quad(q<0).
	\end{equation*}
	The inequalities are strict when $I_-<0$. By the choice of $z_\star$, equations~\eqref{Eq-TypeC-w1-quadratic} and
	\eqref{Eq-TypeC-w1-radical} therefore give
	\begin{equation}\label{Eq-TypeC-w1-location}
		\Lambda(w_C)
		=
		\frac14\left(
		s_1+\operatorname{sgn}(q)
		\sqrt{2\eta
			-\wp}
		\right).
	\end{equation}
	Indeed, the other solution of \eqref{Eq-TypeC-w1-quadratic} is smaller than \(-d^2\) when \(q>0\)
	and larger than \(-c^2\) when \(q<0\). Since
	\(s_1+2q=4(a^2-b^2)\), equation
	\eqref{Eq-TypeC-w1-location} gives
	\begin{equation}\label{Eq-TypeC-w1-side}
		2q\bigl(\Lambda(w_C)-a^2+b^2\bigr)
		=
		\frac{|q|}{2}
		\left(
		\sqrt{2\eta
			-\wp}-2|q|
		\right)>0.
	\end{equation}
	We use this endpoint location and the initial-direction formula to prove separation.
	\begin{prop}\label{Prop-Type-C-tauC-nonpositive}
		For the Type~C solutions with \(I_-\leq0\), the set
		\(\mathcal I\) is empty.
	\end{prop}
	
	\begin{proof}
	Substituting \eqref{Eq-C-lambda} into \eqref{Eq-connection-P-R-} and \eqref{Eq-ei} gives
		\begin{equation*}
			(e_1-e_2)(e_1-e_3)
			=\frac94e_1^2+64a^2b^2(c^2-d^2)^2>\frac94e_1^2.
		\end{equation*}
		Together with \eqref{Eq-inequality-1}, this yields
		$-\sqrt{(e_1-e_2)(e_1-e_3)}<3e_1/2<\eta+e_1
		<\sqrt{(e_1-e_2)(e_1-e_3)}$.
		Using \eqref{Eq-wp-zeta-values}, \eqref{Eq-kappa-minus-rho}, and \eqref{Eq-I-plus-minus}
		in $A(2ab)$, we therefore obtain
		\begin{equation}\label{Eq-TypeC-A-positive}
			A(2ab)=(e_1-e_2)(e_1-e_3)-(\eta+e_1)^2>0.
		\end{equation}

		By \eqref{Eq-initial-slope} and \eqref{Eq-TypeC-A-positive},
		the upper-half-plane arc starts at $\Lambda^{(1)}$ in
		$q(\Lambda_r-a^2+b^2)>0$; its real endpoint lies on the same side by
		\eqref{Eq-TypeC-w1-side}. Entering the opposite half-plane would therefore
		require two additional crossings of $\Lambda_r=a^2-b^2$.
		These crossings are distinct because \eqref{Eq-parameterization-lambda-y}
		and \eqref{Eq-S} make $\Lambda$ injective on $\operatorname{int}\mathcal S$.
		The monotonicity above places both crossings in $0<\Lambda_i<2ab$.
		This interval contains no branch value, so choose a continuous inverse branch
		ending at $z(\Lambda^{(1)})$ at $2ab$. Sheet changes and period translations
		preserve $\operatorname{Re}(I)=0$, so both crossings and this endpoint
		are zeros on that branch.
		Rolle's theorem gives two distinct zeros of its derivative in $(0,2ab)$.
		By \eqref{Eq-Re-Im} and
		$(h_0+g_0m_+)(h_0+g_0m_-)=A(\Lambda_i)$, these are zeros of $A$.
		This contradicts \eqref{Eq-A-short} and \eqref{Eq-TypeC-A-positive}:
		$A$ is nonzero and has degree at most one in $\Lambda_i^2$.
	Thus $q(\Lambda_r-a^2+b^2)\geq0$ on the upper-half-plane
	part of $\Lambda(\mathcal Q\setminus\mathrm i\mathbb R)$.
	Lemma~\ref{Lem-TypeC-separation} then gives
	$\mathcal I=\varnothing$.
	\end{proof}
	
	Propositions~\ref{Prop-Type-C-tauC-positive} and
	\ref{Prop-Type-C-tauC-nonpositive} give $\mathcal I=\varnothing$.
	If $z\in\mathcal Q\setminus(\mathrm i\mathbb R\cup\mathfrak Z)$ and $\Lambda(z)$ is real,
	then $z$ lies on a horizontal boundary, where $-c^2<\Lambda(z)<-d^2$ away from the branch points.
	Equation~\eqref{Eq-Omega-square-type C} thus gives
	$\Omega^2(z)>0$.
	Together with \eqref{Eq-Omega-symmetry}, this proves
	$\operatorname{Re}(\Omega(z))\neq0$ for
	$z\in\mathcal Q\setminus(\mathrm i\mathbb R\cup\mathfrak Z)$.

	\subsubsection{The $P$-subharmonic stability criterion}
	It remains to compare the Floquet phases with $2\pi\mathbb Z/P$: for $I_->0$ a horizontal-boundary point gives a co-periodic growing mode, while for $I_-\leq0$ the endpoint phase $F(w_C)$ determines the criterion.
	We first compute the boundary phases needed for this comparison.
	For Type~C solutions, the midpoint of the lower boundary of
	$\mathcal S$ satisfies $2z+\kappa+\rho=0$.
	The midpoints of the two vertical boundaries differ from it
	by $-\omega_3$ and $\omega_1-\omega_3$, respectively,
	while the midpoint of the upper boundary differs by
	$\omega_1-2\omega_3$.
	By \eqref{Eq-I-branch-value-1} and
	\eqref{Eq-Floquet-phase-I}, the corresponding values of
	$F(z)$ are $0$ at the lower midpoint, $-2\pi$ at both vertical midpoints,
	and $-4\pi$ at the upper midpoint.

	\begin{delayedproof}{thm:C}
		Equation~\eqref{Eq-Omega-symmetry} gives $\Omega(z)\in\mathrm i\mathbb R$
for $z\in\mathcal Q_P^{(1)}$. By \eqref{Eq-I-symmetry}
		and \eqref{Eq-Omega-symmetry}, it suffices to consider $z\in\mathcal Q_P^{(2)}$ with $\operatorname{Re}(z)>0$.

\par\noindent\textbf{Case~1.} Suppose $I_->0$.
		By Proposition~\ref{Prop-Type C-Q}, the {\it additional component} through the right-edge midpoint has an endpoint $z_{\mathrm h}$ on a horizontal boundary, with $\operatorname{Re}(z_{\mathrm h})>0$; for $q=0$, choose the lower right vertex.
		Since $I'$ is real along each horizontal boundary, $\operatorname{Im}I$ is constant there.
		At $z_{\mathrm h}\in\mathcal Q$, the phase therefore equals its value at the branch-point representative on that boundary.
		Since $\Lambda$ maps the horizontal boundaries into $[-c^2,-d^2]$ and attains the endpoints
		only at their midpoints, $-c^2<\Lambda(z_{\mathrm h})<-d^2$.
		Equation~\eqref{Eq-Omega-square-type C} then gives
		$\Omega^2(z_{\mathrm h})>0$. Since $m(z_{\mathrm h})=1$,
		Theorem~\ref{Thm-exact-Floquet} gives a nonzero co-periodic mode
    with a nonzero real eigenvalue. The same mode is $2P\omega_1$-periodic for every
    $P\geq1$, proving instability for all these periods.

\par\noindent\textbf{Case~2.} Suppose $I_-\leq0$.
        Let $j\in\{1,2\}$ be the index for which $\operatorname{Re}z(\Lambda^{(j)})>0$.
By Proposition~\ref{Prop-Type C-Q}, the component in the right half of $\mathcal S$ runs from $z(\Lambda^{(j)})$ to $w_C$.
The phase starts at $F(z(\Lambda^{(j)}))=-2\pi$, the value at the right midpoint computed above, and is strictly monotone by Lemma~\ref{lem-monotonicity}.
		In particular, $|F(w_C)+2\pi|>0$.
		The adjacent admissible phases are $-2\pi\pm2\pi/P$. Since $\Omega(z(\Lambda^{(j)}))=0$ and $\Omega(w_C)\in\mathrm i\mathbb R$ by \eqref{Eq-Omega-symmetry}, the interior contains no point of $\mathcal Q_P$ exactly when
		$-2\pi/P-2\pi\leq F(w_C)\leq2\pi/P-2\pi$,
		equivalently \eqref{Eq-P-C}. Equality is included because the adjacent admissible phase is then attained only at $w_C$.
		In the critical case $I_-=0$, $w_C=z_\star\in\mathfrak Z$ and $\Omega(w_C)=0$.
		The separation argument gives $\operatorname{Re}(\Omega)\neq0$ at every interior point of this portion. The same holds on its reflection $z\mapsto-z^*$ by \eqref{Eq-Omega-symmetry}. Thus \eqref{Eq-P-C} is necessary and sufficient for $P$-subharmonic stability. \hfill $\square$
	\end{delayedproof}

Two examples illustrate the criteria. In Figure~\ref{fig:Lax-TypeB-rr}(C), both $\Sigma_3$ and $\Sigma_4$ contain eigenvalues with nonzero real parts, so the Type~B solution is unstable for $P=3,4$. For the Type~C solution in Figure~\ref{fig:Lax-TypeC-inner}, the upper bound in \eqref{Eq-P-C} is approximately $3.1403$, giving stability for $P=3$ and instability for $P=4$. In panel~(D), the mode with $F(z)/\pi=-5/2$ satisfies $m^4(z)=1$ and $\operatorname{Re}(\Omega(z))\approx0.01095>0$.

Figures~\ref{fig:W-TypeB}--\ref{fig:W-TypeC} display the sets
$\Lambda(\mathcal Q)$ and $\mathcal W$ in the upper half of the
$\Lambda$-plane. The gold diamonds mark the points of $\mathcal I$
defined in \eqref{Eq-O}. For the parameters in
Figures~\ref{fig:W-TypeB}(C) and \ref{fig:W-TypeB-general}(D),
$\mathcal I$ consists of a single point, whereas $\mathcal I=\varnothing$
for the parameters in all remaining panels.
	\appendix
	\setcounter{prop}{0}
	\setcounter{lemma}{0}
	\renewcommand{\theprop}{A.\arabic{prop}}
	\renewcommand{\thelemma}{A.\arabic{lemma}}
	
	\section{Properties of elliptic functions and integrals}

This appendix fixes the elliptic notation and collects the identities used in the spectral calculations.
We first record the basic identities and shift formulas, then derive the bounds on $\eta$ needed for the level-set sign estimates.
The formulas are based on \cite{Fay1973,ByrdFriedman1954,ArmitageEberlein2006}.

	\subsection{Notation and basic identities}\label{appendix-A1}

	We use the standard Weierstrass functions \(\wp,\zeta,\sigma\) associated
	with the lattice \(2\omega_1\mathbb Z+2\omega_3\mathbb Z\), where \(\omega_1>0\),
	\(\operatorname{Im}(\omega_3)<0\), and
	\(\omega_2=-\omega_1-\omega_3\). Put
	\(e_i:=\wp(\omega_i)\), \(i=1,2,3\), and
	\(\eta:=\zeta(\omega_1)/\omega_1\). Then
	\begin{equation}\label{Eq-wp}
		(\wp'(z))^2
		=4\wp^3(z)-g_2\wp(z)-g_3
		=4(\wp(z)-e_1)(\wp(z)-e_2)(\wp(z)-e_3),
	\end{equation}
where $g_2,g_3$ are the lattice invariants and the distinct roots $e_1,e_2,e_3$ satisfy
	\begin{equation}\label{Eq-ei-conditions}
		e_1+e_2+e_3=0.
	\end{equation}
	Throughout this paper, \(g_2,g_3\in\mathbb R\). For Type~A and Type~B solutions,
	\(e_1>e_2>e_3\) are real and \(\omega_3\in\mathrm{i}\mathbb R\).
	For Type~C solutions, \(e_1\in\mathbb R\), \(e_2=e_3^*\notin\mathbb R\), and
	\(\operatorname{Re}(\omega_3)=\omega_1/2\). The corresponding real
	value ranges, with poles excluded, are
	\begin{equation}\label{Eq-wp-real-value-ranges}
		\begin{aligned}
			&\wp(\mathrm{i}\mathbb R)=(-\infty,e_3],\quad
			\wp(\omega_1+\mathrm{i}\mathbb R)=[e_2,e_1],
			\quad \text{for Type A and Type B solutions},\\
			&\wp(\mathrm{i}\mathbb R)=(-\infty,e_1],
			\quad \text{for Type C solutions}.
		\end{aligned}
	\end{equation}
The derivative relations between these functions read
	\begin{equation}\label{Eq-Weierstrass-derivatives}
		\zeta'(z)=-\wp(z),\quad
		\frac{\sigma'(z)}{\sigma(z)}=\zeta(z).
	\end{equation}
	For real invariants $g_2$ and $g_3$, all three functions respect complex conjugation:
	\begin{equation}\label{Eq-Weierstrass-conjugation}
		\wp(z^*)=\wp^*(z),\quad
		\zeta(z^*)=\zeta^*(z),\quad
		\sigma(z^*)=\sigma^*(z).
	\end{equation}

	\subsection{Periodicity and addition formulas}

To evaluate period shifts and reflected arguments, we use, for $i=1,2,3$,
	\begin{align}
		&\wp(z+2\omega_i)=\wp(z),\quad
		\wp(-z)=\wp(z),\label{Eq-wp-periodicity}\\
		&\zeta(z+2\omega_i)=\zeta(z)+2\zeta(\omega_i),\quad
		\zeta(-z)=-\zeta(z),\label{Eq-quasi-periodicity-zeta}\\
		&\sigma(z+2\omega_i)
		=-\sigma(z)\exp(2\zeta(\omega_i)(z+\omega_i)),\quad
		\sigma(-z)=-\sigma(z).\label{Eq-quasi-periodicity-sigma}
	\end{align}
	With \(\operatorname{Im}(\omega_3)<0\), Legendre's relation reads
	\begin{equation}\label{Eq-Legendre-relation}
		\omega_1\bigl(\eta\omega_3-\zeta(\omega_3)\bigr)
		=-\frac{\mathrm{i}\pi}{2}.
	\end{equation}
Products and shifted arguments are simplified by the addition formulas
	\begin{align}
		&\wp(z_1)-\wp(z_2)
		=-\frac{\sigma(z_1+z_2)\sigma(z_1-z_2)}
		{\sigma^2(z_1)\sigma^2(z_2)},
		\label{Eq-wp-sigma-diff}\\
		&\wp(z_1)+\wp(z_2)+\wp(z_1+z_2)
		=\frac14\left(
		\frac{\wp'(z_1)-\wp'(z_2)}
		{\wp(z_1)-\wp(z_2)}
		\right)^2,
		\label{Eq-addition-wp}\\
		&\zeta(z_1+z_2)-\zeta(z_1)-\zeta(z_2)
		=\frac12
		\frac{\wp'(z_1)-\wp'(z_2)}
		{\wp(z_1)-\wp(z_2)},
		\label{Eq-addition-zeta}\\
		&\zeta(z_1)+\zeta(z_2)+\zeta(z_3)-\zeta(z_1+z_2+z_3)
		=\frac{\sigma(z_1+z_2)\sigma(z_1+z_3)\sigma(z_2+z_3)}
		{\sigma(z_1)\sigma(z_2)\sigma(z_3)\sigma(z_1+z_2+z_3)}.
		\label{Eq-addition-zeta-sigma}
	\end{align}
	The half-period translation formula is
	\begin{equation}\label{Eq-special-value-wp}
		\wp(z+\omega_i)
		=e_i+\frac{(e_i-e_j)(e_i-e_n)}{\wp(z)-e_i},
		\quad \{i,j,n\}=\{1,2,3\}.
	\end{equation}

	\subsection{Elliptic integrals and inequalities}

To obtain bounds on $\eta$, we express $\wp$ in terms of the Jacobi snoidal function:
	\begin{equation}\label{Eq-relation-wp-sn}
		\wp(z)=e_3+\frac{e_1-e_3}{\operatorname{sn}^2(\alpha z,k)},
		\quad k:=\sqrt{\frac{e_2-e_3}{e_1-e_3}},
		\quad k':=\sqrt{1-k^2},\quad \alpha:=\sqrt{e_1-e_3}.
	\end{equation}
	Here $k\in(0,1)$ for Type~A and Type~B solutions.
	Let $K(k)$ and $E(k)$ denote the complete elliptic integrals of the
	first and second kinds. For Type~A and Type~B solutions, and for Type~C solutions with $e_1>0$,
	\begin{equation}\label{Eq-omega1-K-alpha}
		\omega_1=\frac{K(k)}{\alpha},
	\end{equation}
	and
	\begin{equation}\label{Eq-zeta-omega-relation}
		\begin{aligned}
			&\omega_1(\eta+e_1)-\alpha E(k)=0,\\
			&\omega_1(\eta+e_2)+\alpha((k')^2K(k)-E(k))=0,\\
			&\omega_1(\eta+e_3)+\alpha(K(k)-E(k))=0.
		\end{aligned}
	\end{equation}
	For \(k\in(0,1)\), $E(k)$ and $K(k)$ satisfy the following inequalities
	\begin{equation}\label{Eq-elliptic-inequality}
		\begin{aligned}
			&E(k)-(k')^2K(k)>0,\quad K(k)-E(k)>0,\\
			&E(k)-k'K(k)>0,\quad (1+(k')^2)K(k)-2E(k)>0,
		\end{aligned}
	\end{equation}
	which give the following estimates used in the analysis of Type~A and Type~B solutions.

	\begin{lemma}
		Assume that \(e_1>e_2>e_3\). Then
		\begin{equation}\label{Eq-Weierstrass-ineq-TypeA}
			\eta+e_3<0,\quad \eta+e_2>0,\quad
			\eta-\frac12e_3>0.
		\end{equation}
	\end{lemma}

	\begin{proof}
		The first two inequalities follow from
		\eqref{Eq-zeta-omega-relation} and \eqref{Eq-elliptic-inequality}.
		By \eqref{Eq-ei-conditions} and $e_1>e_2$,
		\(\eta-e_3/2=\eta+e_2+(e_1-e_2)/2>0\).
	\end{proof}

	\begin{lemma}\label{Lemma-Weierstrass-inequalities-TypeB}
		Assume that \(e_1>e_2>e_3\). Then
		\begin{equation}\label{Eq-Weierstrass-ineq-TypeB}
			-e_1+\sqrt{(e_1-e_2)(e_1-e_3)}
			<\eta<\frac{e_1}{2}.
		\end{equation}
	\end{lemma}

	\begin{proof}
By \eqref{Eq-omega1-K-alpha} and \eqref{Eq-zeta-omega-relation},
$\eta+e_1=(e_1-e_3)E(k)/K(k)$.
Since $e_1=(1+(k')^2)(e_1-e_3)/3$ and
$\sqrt{(e_1-e_2)(e_1-e_3)}=k'(e_1-e_3)$,
the two bounds follow from \eqref{Eq-elliptic-inequality}.
\end{proof}

	For Type~C solutions, the following estimate is obtained by transforming
the modulus in \eqref{Eq-relation-wp-sn} to a real modulus.

	\begin{lemma}\label{Lemma-inequality}
		Assume that \({e_1\in\mathbb R}\) and \(e_2=e_3^*\notin\mathbb R\).
		Then
		\begin{equation}\label{Eq-inequality-1}
			\frac{e_1}{2}
			<\eta<-e_1+\sqrt{(e_1-e_2)(e_1-e_3)}.
		\end{equation}
	\end{lemma}

	\begin{proof}
Suppose first that \(e_1>0\).
It follows from \eqref{Eq-relation-wp-sn} that \(|k'|=1\) and therefore $	k_1:=(1-k')/(1+k')\in\mathrm{i}\mathbb{R}$. Then we have the Landen
		transformation
		\begin{equation}\label{Eq-Landen1}
			K(k)=(1+k_1)K(k_1),\quad
			E(k)=(1+k')E(k_1)-k'(1+k_1)K(k_1).
		\end{equation}
	 Define
		\begin{equation}\label{Eq-k1-tilde}
			\begin{aligned}
				&\tilde{k}=-\mathrm{i}k_1
				=-\frac{2\operatorname{Im}(e_3)}
				{3e_1+\sqrt{9e_1^2+4\operatorname{Im}^2(e_3)}},
				\quad\tilde{k}_1:=\frac{\tilde{k}}{\sqrt{1+\tilde{k}^2}}.
			\end{aligned}
		\end{equation}
The imaginary-modulus identities
$K(k_1)=K(	ilde k_1)/\sqrt{1+	ilde k^2}$ and
$E(k_1)=\sqrt{1+	ilde k^2}E(	ilde k_1)$, combined with
\eqref{Eq-Landen1}, \eqref{Eq-omega1-K-alpha}, and
\eqref{Eq-zeta-omega-relation}, give
		\begin{equation}\label{Eq-TypeC-zeta-Landen}
			\eta+e_1
			=\sqrt{(e_1-e_2)(e_1-e_3)}
			\Big(\frac{2E(\tilde{k}_1)}{K(\tilde{k}_1)}-1\Big).
		\end{equation}
		For arbitrary real $e_1$, define $\tilde{k}$ and $\tilde{k}_1$
		by the explicit expressions in \eqref{Eq-k1-tilde}. They satisfy
		\begin{equation*}
			\tilde{k}_1^2
			=\frac12-\frac{3e_1}{4\sqrt{(e_1-e_2)(e_1-e_3)}}\in(0,1).
		\end{equation*}
		Fix $\operatorname{Im}(e_3)\neq0$ and set
		$\operatorname{Re}(e_3)=-e_1/2$ as required by \eqref{Eq-ei-conditions}.
		The cubic roots remain distinct for real $e_1$, and the real period integral
		fixes $\omega_1>0$ continuously. Both sides of \eqref{Eq-TypeC-zeta-Landen} are therefore real-analytic
		in $e_1$, with $K(\tilde{k}_1)>0$, so the identity extends to all real $e_1$.
Since $0<|	ilde k_1|<1$, the evenness of $K,E$ and
\eqref{Eq-elliptic-inequality} give
$(1-	ilde k_1^2)K(	ilde k_1)<E(	ilde k_1)<K(	ilde k_1)$.
Substitution into \eqref{Eq-TypeC-zeta-Landen}, using the expression for
$	ilde k_1^2$ above, yields $e_1/2<\eta<-e_1+\sqrt{(e_1-e_2)(e_1-e_3)}$.
	\end{proof}
\section*{Acknowledgments}

Liming Ling was supported by the National Natural Science Foundation of China (No. 12471236), the Guangzhou Municipal Science and Technology Project (Guangzhou Science and Technology Plan, No. 2024A04J6245), the Guangdong Natural Science Foundation (No. 2025A1515011868), and the Key Project of the Natural Science Foundation of Inner Mongolia Autonomous Region, China (No. 2026ZD036).
Guo-Fu Yu was supported by the National Natural Science
Foundation of China (Grant Nos.~12371251 and 12175155).

\end{document}